\documentclass[a4paper,UKenglish,cleveref, autoref, thm-restate, nolineno]{socg-lipics-v2021}

\hideLIPIcs  

\usepackage{graphicx}
\usepackage{subcaption}
\usepackage{nicematrix}
\usepackage{booktabs}
\usepackage{float} 
\usepackage{placeins} 
\usepackage{longtable}
\usepackage{array}

\newcommand{\CFK}{\mathrm{CFK}}
\newcommand{\GG}{\mathcal{G}}
\newcommand{\MM}{\mathcal{M}}
\newcommand{\NN}{\mathcal{N}}

\title{Thrackle-based Optimization of Simplicial Refinement with the Reduced Coxeter--Freudenthal--Kuhn Decomposition}

\titlerunning{The Reduced CFK Decomposition} 

\author{John I. Parks}{Department of Mechanical Engineering, Pennsylvania State University, University Park, Pennsylvania, 16801, United States of America}{jip5645@psu.edu}{https://orcid.org/0009-0004-8274-4579}{}

\author{Rapha\"{e}l Tinarrage}{Institute of Science and Technology Austria, Klosterneuburg, Austria} {raphael.tinarrage@ist.ac.at}{https://orcid.org/0000-0002-1404-1095}{}

\author{David M. Williams}{Department of Mechanical Engineering and Department of Mathematics, Pennsylvania State University, University Park, Pennsylvania, 16801, United States of America}{david.m.williams@psu.edu}{https://orcid.org/0009-0009-9137-1416}{}

\authorrunning{J. I. Parks, R. Tinarrage, and D. M. Williams} 

\Copyright{Jonh I. Parks, Raphaël Tinarrage, and David M. Williams} 

\ccsdesc{Mathematics of computing $\rightarrow$ Mesh generation}
\ccsdesc{Theory of computation $\rightarrow$ Computational geometry}
\ccsdesc{Mathematics of computing $\rightarrow$ Combinatorial optimization}
\ccsdesc{Mathematics of computing $\rightarrow$ Graph theory}

\keywords{
    Mesh refinement, 
    Coxeter--Freudenthal--Kuhn decomposition,
    Thrackles,
    Edge contraction,
    2-SAT,
    Constraint satisfaction problem,
    Simplex quality
} 

\supplementdetails{Code}{https://github.com/raphaeltinarrage/reduced-cfk}

\EventEditors{John Q. Open and Joan R. Access}
\EventNoEds{2}
\EventLongTitle{43rd International Symposium on Computational Geometry (SoCG 2027)}
\EventShortTitle{SoCG 2027}
\EventAcronym{SoCG}
\EventYear{2027}
\EventDate{June 21, 2027}
\EventLocation{Bengaluru, India}
\EventLogo{socg-logo.pdf}
\SeriesVolume{????}

\begin{document}

\maketitle

\begin{abstract}
    Adaptive refinement refers to locally subdividing a triangulation near an object or region of interest.
    In practice, it is crucial to control both the number of simplices and their shape quality.
    Despite extensive work in two and three dimensions, meeting these requirements remains challenging in higher dimensions, where even a single refinement step can substantially increase the number of elements.
    In this article, we propose a new refinement strategy based on the Coxeter--Freudenthal--Kuhn (CFK) decomposition.
    We encode this decomposition using thrackles, a graph-theoretic formalism previously used to study triangulations of the second hypersimplex.
    This representation allows us to translate geometric questions into purely combinatorial conditions and to address both objectives.
    First, to reduce mesh size, we introduce the reduced CFK decomposition. 
    The construction uses the full CFK decomposition as a template, retains prescribed edge midpoints, and contracts unwanted elements to original vertices.
    We establish a combinatorial criterion for its geometric embeddability.
    Second, to improve simplex quality, we formulate the choice of contractions as a constrained optimization problem.
    For a fixed simplex, the embeddability criterion provides constraints for the optimization and admits a 2-SAT formulation.
    We benchmark our method in dimensions up to six.
\end{abstract}

\setcounter{tocdepth}{1}
\begingroup
    \nolinenumbers
    \fontsize{10}{11}\selectfont
    \setlength{\parskip}{4.25pt}
    \makeatletter
        \renewcommand*\l@section{\@dottedtocline{1}{0em}{2em}}
        \renewcommand*\@dotsep{3}
    \makeatother
    \renewcommand{\contentsname}{{\large Contents}}
    \makeatletter
        \section*{\contentsname}
        \vspace{-0.5em}
        \@starttoc{toc}
    \makeatother
    \linenumbers
\endgroup
\vfill
\newpage

\section{Introduction}

\subsection{Domain refinement in arbitrary dimensions}

\subparagraph{Domain refinement.}

In mesh generation, a domain is represented as a union of simplices meeting along common faces.
Refining the mesh means subdividing certain of its simplices to increase the resolution in regions of interest.
In this context, two requirements are essential: keeping the number of simplices manageable (to limit storage on a computer) and avoiding thin simplices (which affect the accuracy of subsequent computations).
In this article, we propose a new method that addresses both requirements and works in arbitrary~dimension.

\subparagraph{Midpoint insertion.}

We consider refinements that use only the original vertices and the midpoints of certain of edges, called \emph{marked edges}.
Prescribing these edges determines the vertices of the refinement, but not how they should be connected.

\begin{figure}[htbp]
    \centering
    \includegraphics[width=1\linewidth]{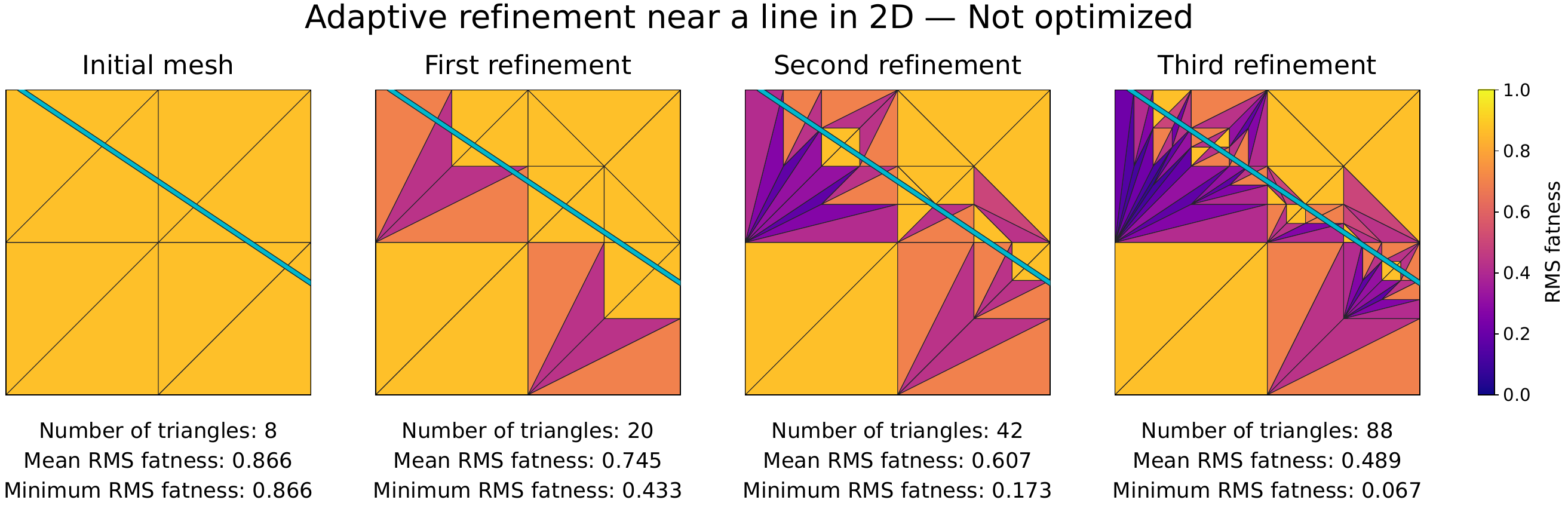}
    \par\bigskip
    \includegraphics[width=1\linewidth]{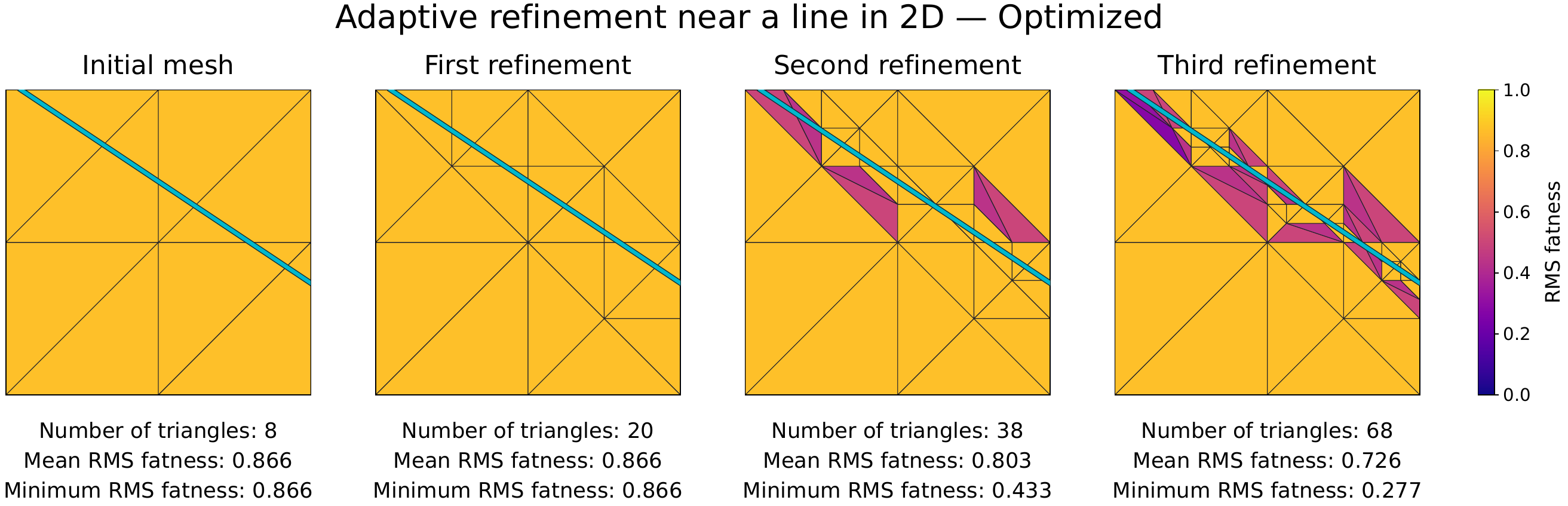}
    \caption{
        Refinement of a planar domain near a line.
        At each stage, the midpoints of the edges crossed by the line are inserted, and compatible subdivisions are chosen.
        In the upper panel, we chose the subdivisions via a fixed rule.
        This produces poorly shaped triangles, with a minimum RMS fatness of $0.067$.
        At the bottom, optimizing these choices improves the minimum quality~to~$0.277$.%
    }
    \label{fig:introduction}
\end{figure}

This ambiguity already appears in dimension 2.
In a triangle with two marked edges, the segment joining their midpoints cuts off a smaller triangle and leaves a quadrilateral.
There are two ways to triangulate this quadrilateral, corresponding to its two diagonals.
Depending on its geometry, one choice can produce much thinner triangles than the other.
As illustrated in \Cref{fig:introduction}, such choices can have a dramatic effect on mesh quality under~iterated~refinement.

When all edges of a simplex are marked, a standard choice is the Coxeter--Freudenthal--Kuhn (CFK) decomposition.
The main idea of this paper is to use this decomposition as a template for partial refinements, contracting unwanted edge midpoints to original vertices.

\vfill

\subsection{Related work}

\subparagraph{Red-green refinement.}

Grande's construction~\cite{Grande2018} is our main point of comparison.
It belongs to the red-green refinement framework: selected simplices receive a uniform refinement (\emph{red} refinement), while their neighbors receive partial refinements to restore conformity (\emph{green} refinement).
Bey's method~\cite{Bey1995} is a classical example in 3D.
Grande extends it to arbitrary dimensions, using \emph{placing triangulations} to allow any prescribed set of edge midpoints~\cite{Grande2018}.

His construction starts locally from the empty complex and inserts the original vertices and prescribed midpoints in a specific order.
At each step, a new point is joined to the faces of the current triangulation that are visible from it.
The insertion order ensures that the resulting triangulation is \emph{conforming}: local subdivisions agree on their intersection.

The construction we propose proceeds in the reverse direction.
Instead of inserting simplices successively, we start from the full CFK subdivision and contract unwanted elements.
As we investigate in \Cref{sec:marked_edges_and_contraction_data}, this construction is less general than Grande's strategy: certain sets of required midpoints are not feasible.
However, the main advantage of our approach is its suitability for optimization.
We formulate the search for an optimal refinement (with respect to a given measure of simplex shape) as a constraint satisfaction problem based on 2-SAT predicates (\Cref{thm:fixed_order_2sat}).
Moreover, in the case of refinement near a hypersurface, our construction recovers Grande's triangulation as a particular case~(\Cref{prop:isomanifold_grande}).

\subparagraph{Template-based refinement.}

To refine a simplex, a common approach is to use predefined subdivisions, called \emph{templates}.
For instance, in 3D, each of the six edges of a tetrahedron may or may not be marked for splitting, giving $2^6$ configurations.
The difficulty is to ensure conformity across simplices.
Solutions to this problem include the local geometric criteria of Ruprecht and M\"uller~\cite{RuprechtMuller1998}, the communication-free schemes of P\'ebay and Thompson~\cite{ThompsonEtAl2004,PebayThompson2005,ThompsonPebay2006}, and the templates of Rodr\'iguez, Navazo, and Vinacua~\cite{RodriguezNavazoVinacua2007}.
The last two methods may require inserting additional vertices (inside the triangular faces or the tetrahedra,~respectively).

Rather than specifying templates individually, we generate them by contracting the CFK decomposition, our ``source template''.
We then ensure conformity by optimization~(\Cref{sec:marked_edges_and_contraction_data}).

\subparagraph{Contraction of a source template.}

The idea of obtaining several refinements from a single template already appears in mesh generation.
In dimension 3, isosurface stuffing~\cite{LabelleShewchuk2007} combines vertex snapping with tetrahedral templates (called \emph{stencils}) to fit an implicit surface.
Similarly, lattice cleaving~\cite{BronsonLevineWhitaker2014,BronsonEtAl2014} generates compatible stencils via collapses of a~maximal~configuration.

We develop a similar procedure, which can be applied in arbitrary dimension.
To describe the family of complexes resulting from our source template, we encode them conveniently as \emph{contraction data} (\Cref{sec:reduced_cfk}).
These data serve as variables in our optimization~problems.

\subparagraph{Edge contraction.}

In computational topology, edge contraction is used to simplify simplicial complexes.
The \emph{link condition} of Dey, Edelsbrunner, Guha, and Nekhayev~\cite{dey1999topology} ensures that this operation preserves the topology (the complexes are homeomorphic) in dimensions 2 and~3.
The link condition was later shown to preserve homotopy type for arbitrary complexes by Attali, Lieutier, and Salinas~\cite{AttaliLieutierSalinas2012}, and homeomorphism type for PL manifolds by Nevo~\cite{Nevo2007}.
Contractions are also used to build multiresolution meshes~\cite{CignoniEtAl2004} and to remove short~edges~\cite{ShephardEtAl2005}.

In our setting, however, preserving topology is not enough: the contracted complex must also be geometrically embedded.
To address this, we encode sets of vertices by graphs and give a combinatorial test for affine independence (\Cref{lem:characterization_affinely_independent_sets}).
One of our main results is a combinatorial criterion to guarantee that the contracted template is admissible (\Cref{cor:admissibility_combinatorial_criterion}).

\subparagraph{CFK decomposition.}

Our source template is the CFK decomposition.
It admits several descriptions.
Freudenthal's geometric construction~\cite{Freudenthal1942,wintraecken2023translationsimplizialzerlegungenvonbeschrankter} is closely related to Kuhn's triangulation of the cube~\cite{Kuhn1960}.
Coxeter's hyperplane arrangements provide another viewpoint~\cite{coxeter1934discrete}.
On the combinatorial side, Edelsbrunner and Grayson~\cite{edelsbrunner1999edgewise} described and generalized the CFK decomposition (which they call the \emph{edgewise subdivision}) through the abacus~model.
In computational geometry, it serves as an ambient meshe for triangulating submanifolds~\cite{DobkinEtAl1990,Min2003,BoissonnatKachanovichWintraecken2021,BoissonnatKachanovichWintraecken2023}.

As explained in \Cref{sec:preliminaries}, the CFK decomposition is closely related to the \emph{second hypersimplex}.
Triangulations of this polytope admit a convenient description in terms of \emph{thrackles}, due to De Loera, Sturmfels, and Thomas~\cite{de1995grobner}, and are related to alcoved~polytopes~\cite{LamPostnikov2007}.

\subsection{Contributions and organization of the paper}

\begin{description}
    \itemsep.2cm
    
    \item[\Cref{sec:preliminaries}: Thrackle formalism for CFK subdivision.]
        We introduce the tools used throughout the paper.
        Building on the work of De Loera, Sturmfels, and Thomas~\cite{de1995grobner} on the second hypersimplex, we describe the CFK subdivision using \emph{thrackles}.
        This viewpoint yields a graph-theoretic characterization of affine independence for sets of~vertices~(\Cref{lem:characterization_affinely_independent_sets}).

    \item[\Cref{sec:reduced_cfk}: Reduced CFK subdivision.]
        We define the \emph{reduced CFK subdivision}, the main novelty of this paper.
        It uses the full CFK subdivision as a template and contracts unwanted edge midpoints to original vertices.
        We encode these choices as \emph{contraction data}.
        We give a purely combinatorial criterion for the resulting complex to be geometrically embedded (\Cref{cor:admissibility_combinatorial_criterion}) and derive bounds on the fatness of its simplices~(\Cref{cor:reduced_CFK_fatness}).

    \item[\Cref{sec:marked_edges_and_contraction_data}: Optimization schemes.]
        We apply our construction to mesh refinement.
        We formulate the selection of local subdivisions as a constraint satisfaction problem.
        This is based on a reduction to 2-SAT for a single simplex with prescribed constraints~(\Cref{thm:fixed_order_2sat}).

    \item[\Cref{sec:experiments}: Numerical experiments.]
        We benchmark our method against Grande's strategy in a concrete setting: refinement of a domain mesh around a geometric object.

    \item[Appendices.]
        We collect additional results in \Cref{sec:additional_results}.
        In particular, for mesh refinement near an isomanifold, we show that our construction recovers Grande's (\Cref{prop:isomanifold_grande}).
        Proofs are gathered in \Cref{sec:proofs} and certain subdivisions are tabulated in \Cref{sec:tabulated}.
\end{description}

\section{Coxeter--Freudenthal--Kuhn decomposition}
\label{sec:preliminaries}

This preliminary section introduces the CFK decomposition.
We describe explicitly its facets (\Cref{subsec:facets}) and explain how to ensure conformity (\Cref{subsec:cyclic_orders}).
We then describe how to encode it through thrackles (\Cref{subsec:thrackles}) and discuss the quality of its simplices~(\Cref{subsec:element_quality}).

\subsection{Explicit description via facets}
\label{subsec:facets}

\subparagraph{Notation.}

Let $\Delta^d$ be a geometric $d$-simplex with vertices $v_0,\dots,v_d$.
Later we may omit the superscript on $\Delta$.
For $i,j\in\{0,\dots,d\}$ with $i\leq j$, denote the midpoint of the edge~$[v_i,v_j]$~by
\[
    v_{ij} = \frac{v_i+v_j}{2}.
\]
We allow $i=j$, in which case $v_{ii}$ is equal to the original vertex $v_i$.
In what follows, we write
\begin{equation}
    \label{eq:vertices_and_midpoints}
    V = \big\{v_i \mid 0\leq i \leq d\big\},
    \qquad
    \widetilde{V} = \big\{v_{ij} \mid 0 \leq i \leq j \leq d\big\}.
\end{equation}

For a simplicial complex $K$, we denote its vertices and edges by $V(K)$ and $E(K)$, respectively.
Its elements $\sigma\in K$ are called \emph{simplices} or \emph{faces}, and its maximal simplices are called \emph{facets}.
The complex $K$ is \emph{pure} of dimension $d$ if all its facets are $d$-dimensional.

\subparagraph{CFK decomposition.}

Let $\prec$ be a total order on the vertices $V$ of $\Delta$.
We write $\preceq$ for the corresponding non-strict order.
In the examples, we will mainly use the \emph{natural order}
\[
    v_0\prec\dots\prec v_d.
\]

\begin{definition}
    \label{def:cfk}
    The \emph{Coxeter--Freudenthal--Kuhn decomposition} (CFK) of $\Delta$, denoted by $\CFK_\prec(\Delta)$, is the simplicial complex with vertex set $\widetilde{V}$ (as in \Cref{eq:vertices_and_midpoints}) and facets
    \begin{equation}
        \label{eq:facets}
        \sigma=[v_{i_0j_0},v_{i_1j_1},\dots,v_{i_dj_d}],
        \qquad
        v_{i_0} \preceq\dots\preceq v_{i_d} \preceq v_{j_0} \preceq\dots\preceq v_{j_d},
    \end{equation}
    where the pairs $(i_k,j_k)$, $k\in\{0,\dots,d\}$, are all distinct.
\end{definition}

\begin{figure}[htbp]
    \centering
    \includegraphics[width=.9\linewidth]{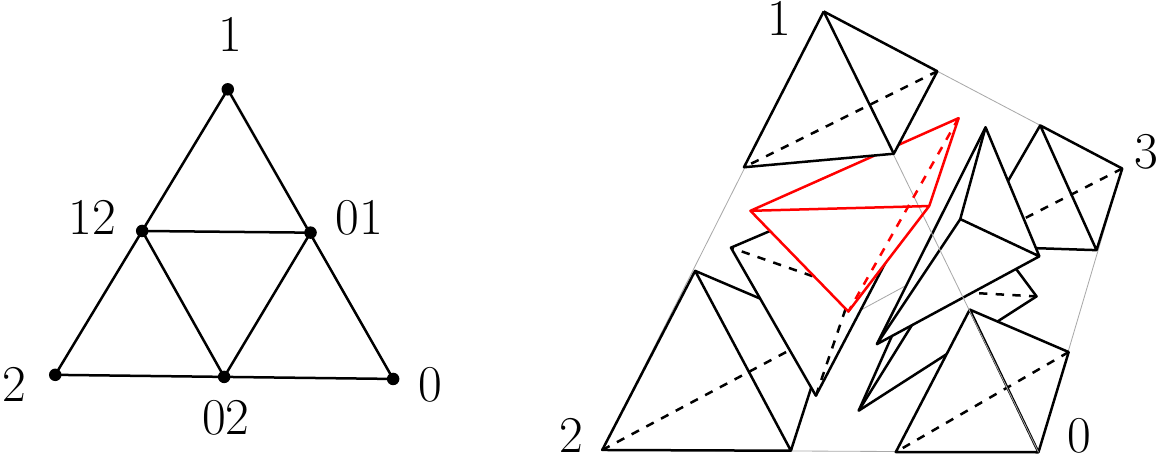}
    \caption{
        The CFK decomposition of a $d$-simplex $\Delta$ is a simplicial complex with $(d+1)(d+2)/2$ vertices---one for each midpoint $v_{ij}$, including the original vertices $v_i$---and $2^d$ facets.
        Each of the $d+1$ original vertices, together with the midpoints of its incident edges, spans a \emph{corner facet}.
        They are homothetic copies of $\Delta$ with ratio $1/2$.
        The central region is known as the second hypersimplex---a triangle for $d=2$ and an octahedron for $d=3$---and is triangulated by the $2^d-d-1$ \emph{inner facets}.
        In dimension $d\geq3$, the CFK subdivision depends on an order $\prec$ of the vertices of $\Delta$.
    }
    \label{fig:CFK}
\end{figure}

The complex $\CFK_\prec(\Delta)$ contains $(d+1)(d+2)/2$ vertices and $2^d$ facets.
We may call it \emph{subdivision} instead of \emph{decomposition}.
\Cref{fig:CFK} represents this complex in~low~dimensions.%

To represent the facets, we will use the color scheme representation of
Edelsbrunner and Grayson \cite{edelsbrunner1999edgewise,edelsbrunner2000edgewise}: the facet
$\sigma = [v_{i_0j_0},\dots,v_{i_dj_d}]$ of \Cref{eq:facets} is encoded by the matrix
\[
    \begin{pmatrix}
        i_0 & i_1 & \cdots & i_d \\
        j_0 & j_1 & \cdots & j_d
    \end{pmatrix},
\]
where the column $\left(\begin{smallmatrix}i_k\\j_k\end{smallmatrix}\right)$ represents the vertex $v_{i_kj_k}$.
In particular, all columns must be distinct.

\begin{example}
    The 2-simplex with vertices $v_0\prec v_1\prec v_2$ has four facets in its CFK~subdivision:
    \[
        \begin{pmatrix} 0 & 0 & 0 \\ 0 & 1 & 2 \end{pmatrix},\qquad
        \begin{pmatrix} 0 & 1 & 1 \\ 1 & 1 & 2 \end{pmatrix},\qquad
        \begin{pmatrix} 0 & 1 & 2 \\ 2 & 2 & 2 \end{pmatrix},\qquad
        \begin{pmatrix} 0 & 0 & 1 \\ 1 & 2 & 2 \end{pmatrix}.
    \]
    Besides, the 3-simplex, with vertices ordered by $v_0\prec v_1\prec v_2\prec v_3$, has eight facets:
    \[
        \begingroup
        \setlength{\arraycolsep}{1.55pt}
        \begin{pmatrix} 0 & 0 & 0 & 0 \\ 0 & 1 & 2 & 3 \end{pmatrix},
        \begin{pmatrix} 0 & 1 & 1 & 1 \\ 1 & 1 & 2 & 3 \end{pmatrix},
        \begin{pmatrix} 0 & 1 & 2 & 2 \\ 2 & 2 & 2 & 3 \end{pmatrix},
        \begin{pmatrix} 0 & 1 & 2 & 3 \\ 3 & 3 & 3 & 3 \end{pmatrix},
        \begin{pmatrix} 0 & 0 & 0 & 1 \\ 1 & 2 & 3 & 3 \end{pmatrix},
        \textcolor{red}{
        \begin{pmatrix} 0 & 0 & 1 & 1 \\ 1 & 2 & 2 & 3 \end{pmatrix}
        },
        \begin{pmatrix} 0 & 0 & 1 & 2 \\ 2 & 3 & 3 & 3 \end{pmatrix},
        \begin{pmatrix} 0 & 1 & 1 & 2 \\ 2 & 2 & 3 & 3 \end{pmatrix}\!.
        \endgroup
    \]
\end{example}

\subparagraph{Corners.}

When $i_k=j_k=\ell$ for some $k$, the facet $\sigma$ of \Cref{eq:facets} contains the original~vertex $v_\ell$.
Its remaining vertices are necessarily the midpoints of edges
incident to~$v_\ell$.~Thus,
\begin{equation*}
    \sigma 
    = 
    \big[ v_{ij}\ \mid 0 \leq i \leq j \leq d,\; i = \ell \text{ or } j = \ell \big].
\end{equation*}
We refer to such facets as \emph{corners}.
There are $d+1$ of them---one for each original vertex---and they are all homothetic to the initial simplex $\Delta$ by a factor $1/2$.
They do not depend on $\prec$.

\subparagraph{Inner facets.}

The remaining $2^d - d -1$ facets are called \emph{inner facets}.
They satisfy $i_k<j_k$ for every $k\in\{0,\dots,d\}$ hence contain no original vertex $v_i$ of $\Delta$.
For these facets, $\prec$ matters.

Let $L$ be the subcomplex induced by the strict midpoints (excluding the original vertices):
\[
    L = \big\{
        \sigma\in\CFK_\prec(\Delta)
        \mid i<j \text{ for every vertex } v_{ij} \text{ of } \sigma
    \big\}.
\]
Its facets are precisely the inner facets.
Moreover, $L$ triangulates its convex hull, denoted by
\[
    \Delta(2,d+1) = \mathrm{conv} \big\{v_{ij} \mid 0\leq i < j\leq d \big\}.
\]
This space is known (up to affine transformation) as the \emph{second hypersimplex} \cite{de1995grobner}.
The combinatorial complexity of the CFK subdivision is concentrated in this triangulation~of~$\Delta(2,d+1)$.
On the other hand, the corners are independent of $\prec$ and do not affect the analysis below.

\subsection{Cyclic orders and conformity}
\label{subsec:cyclic_orders}

\subparagraph{Dependence on the vertex order.}

The construction of $\CFK_\prec(\Delta)$ in \Cref{def:cfk} depends on an order $\prec$ of the vertices of $\Delta$.
Yet, different orders may yield the same subdivision.
For example, in dimension $d=2$, all orders yield the same subdivision of a triangle into four triangles.
The following lemma characterizes exactly when two orders yield the same~complex.

\begin{lemma}[{\cite[Subdivision Counting Lemma]{edelsbrunner2000edgewise}}]
    \label{lem:CFK_depends_only_on_cyclic_order_reversal}
    Let $\prec$ and $\prec'$ be total orders of the vertices of a simplex $\Delta$.
    The subdivisions $\CFK_\prec(\Delta)$ and $\CFK_{\prec'}(\Delta)$ coincide (as simplicial complexes) if and only if the orders $\prec,\prec'$ are equal up to a cyclic shift and reversal.
\end{lemma}

This gives a correspondence between the \textbf{CFK subdivisions} of the (labeled) simplex $\Delta$ and the \textbf{cyclic orders} on $\{0,\dots,d\}$ up to reversal.
Hence there are $d!/2$ CFK subdivisions.%

\subparagraph{Diagonals.}

\begin{figure}[htbp]
    \centering
    \includegraphics[width=1\linewidth]{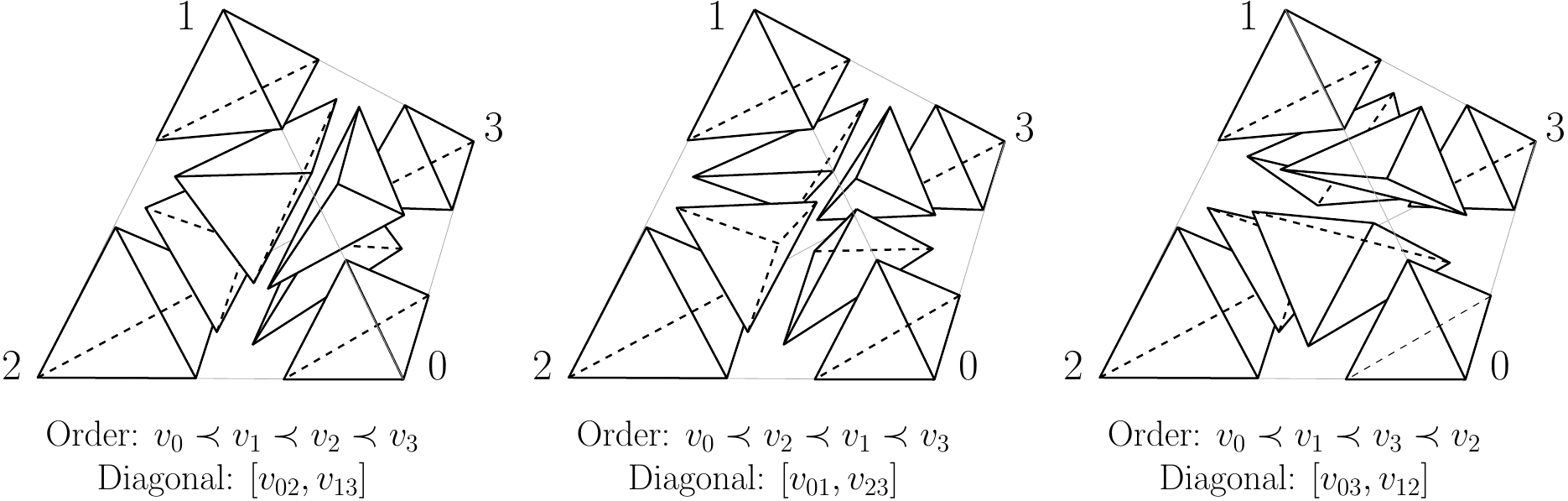}
    \caption{
        The distinct CFK subdivisions of $\Delta^d$ are in bijection with the cyclic orders on $\{0,\dots,d\}$ up to reversal.
        We compare subdivisions for equality as simplicial complexes (with labeled vertices~$v_{ij}$), not for isomorphism (they are all isomorphic).
        In dimension $3$, there are three orders.
        They correspond to the three \emph{diagonals} of the central octahedron, joining the midpoints of two disjoint edges of $\Delta^3$.
    }
    \label{fig:cyclic_order_dim_3}
\end{figure}

In dimension $d=3$, the three cyclic orders are represented, up to reversal,~by
\[
    v_0 \prec v_1 \prec v_2 \prec v_3,
    \qquad
    v_0 \prec v_2 \prec v_1 \prec v_3,
    \qquad
    v_0 \prec v_1 \prec v_3 \prec v_2.
\]
Each subdivision is determined by the unique interior edge used to triangulate the central octahedron, which we call its \emph{diagonal}; see \Cref{fig:cyclic_order_dim_3}.
For the orders above, these diagonals~are
\[
    [v_{02},v_{13}],
    \qquad
    [v_{01},v_{23}],
    \qquad
    [v_{03},v_{12}].
\]

More generally, an edge of $\CFK_\prec(\Delta)$ is called a \emph{diagonal} if it joins the midpoints of two disjoint edges of $\Delta$.
By \Cref{lem:correspondence_facets_thrackles} below, each set of four indices $v_i\prec v_j\prec v_k\prec v_\ell$ determines a diagonal, namely $[v_{ik},v_{j\ell}]$.
Thus every CFK subdivision has $\binom{d+1}{4}$ diagonals.
The diagonal $[v_{ik},v_{j\ell}]$ lies in the tetrahedron $[v_i,v_j,v_k,v_\ell]$, hence lies on the boundary of $\Delta$~when~$d>3$.

\subparagraph{CFK subdivision of a simplicial complex.}

Now, let $K$ be a pure $d$-dimensional simplicial complex.
A total order $\prec$ of its vertices $V(K)$ induces a well-defined subdivision, denoted by
\[
    \CFK_\prec(K)
    =
    \bigcup_{\sigma\in K}
    \CFK_{\prec|_\sigma}(\sigma)
    \qquad\quad
    \text{where } \mid_\sigma \text{denotes the restriction to } \sigma.
\]

More generally, we may assign a cyclic order $\prec_\sigma$ to the vertices of each facet $\sigma$, without requiring these orders to come from a \emph{global} order.
By \Cref{lem:CFK_depends_only_on_cyclic_order_reversal}, the corresponding local CFK subdivisions form a conforming subdivision of $K$ if and only if their cyclic orders agree (up to reversal) on common faces.
Explicitly, every $\sigma$ and $\sigma'$ with intersection~$\tau=\sigma\cap\sigma'$~must~satisfy
\[
    (\prec_\sigma) \mid_\tau \; \sim \; (\prec_{\sigma'}) \mid_\tau.
\]
This condition is automatic for $d\leq3$, since any proper intersection $\tau$ has at most 3 vertices.

\subsection{Description via thrackles}
\label{subsec:thrackles}

The facets of $\CFK_\prec(\Delta)$ can be conveniently encoded in a graph.
This point of view was introduced by De Loera, Sturmfels, and Thomas~\cite{de1995grobner} to describe triangulations of the second hypersimplex $\Delta(2,d+1)$.
Here we extend this formalism to the full CFK subdivision.

\subparagraph{Thrackles.}

\begin{figure}[htbp]
    \centering
    \includegraphics[width=1\linewidth]{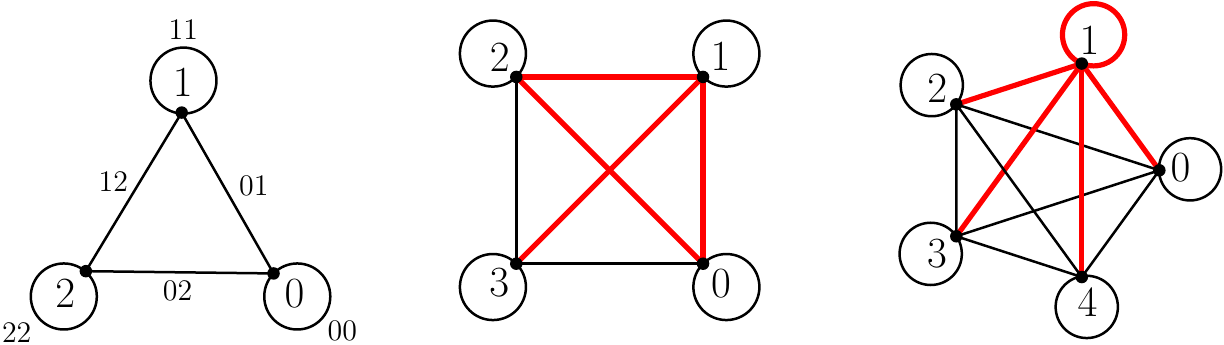}
    \caption{
        The complete graphs $\GG_\prec(\Delta^d)$ for $d\in\{2,3,4\}$ and the order $v_0\prec \cdots \prec v_d$.
        The vertices are drawn around a circle in the order prescribed by $\prec$.
        We represent two maximal thrackles in red.
        The middle one corresponds to the facet $[v_{01},v_{02},v_{12},v_{13}]$, 
        which is represented in red in \Cref{fig:CFK}.
    }
    \label{fig:thrackles}
\end{figure}

Let $\GG_\prec(\Delta)$ be the complete graph on the vertex set $\{0,\dots,d\}$, with one loop at each vertex.
We endow it with the following drawing.
The vertices are placed at equally spaced points on a circle, in the order prescribed by $\prec$.
Moreover, each edge $ij$ with $i\neq j$ is drawn as a straight line segment, and each edge $ii$ as a loop based at $i$; see \Cref{fig:thrackles}.

The next notion will play a crucial role in the combinatorial analysis of CFK~subdivisions.

\begin{definition}
    \label{def:thrackle}
    A \emph{thrackle} is a set of edges of $\GG_\prec(\Delta)$ such that any two distinct edges~intersect.%
\end{definition}

In this definition, we allow intersections at a common endpoint.
In particular, loops $ii$ only intersect the edges incident to $i$.
Note that each vertex $i$ determines the thrackle $\{ij \mid 0\leq j\leq d\}$.
It is \emph{maximal}, in the sense that no further edge can be added while preserving the thrackle property.
Other maximal thrackles exist, as illustrated in red in~\Cref{fig:thrackles}.%

\subparagraph{Faces as thrackles.}

Let $\Delta$ be a $d$-simplex.
The vertices $\widetilde{V}$ of $\CFK_\prec(\Delta)$ (as in \Cref{eq:vertices_and_midpoints}) are in bijection with the edges of $\GG_\prec(\Delta)$ through the correspondence $v_{ij} \longleftrightarrow ij$ for all $0\leq i\leq j\leq d$.
The following lemma identifies all faces of $\CFK_\prec(\Delta)$ under this correspondence.

\begin{lemma}[{\cite[Corollary 2.2]{de1995grobner}}]
    \label{lem:correspondence_facets_thrackles}
    Distinct vertices $v_{i_0j_0},\dots,v_{i_kj_k}\in\widetilde{V}$ form a simplex of $\CFK_\prec(\Delta)$ if and only if the corresponding edges $i_0j_0,\dots,i_kj_k$ form a thrackle in $\GG_\prec(\Delta)$.
\end{lemma}

Thus, the facets of $\CFK_\prec(\Delta)$ correspond to the maximal thrackles.
There are $2^d$ of them.%

\subparagraph{Affine independence.}

Given a subset of midpoints $S\subset\widetilde{V}$, we denote by $\GG_\prec(S)$ the restriction of $\GG_\prec(\Delta)$ to $S$.
More precisely, we introduce all nodes $0,\dots,d$ and the edges
\[
    E(\GG_\prec(S)) = \{ ij\mid v_{ij} \in S\}.
\]

When $\sigma$ is a facet of $\CFK_\prec(\Delta)$, its graph $\GG_\prec(\sigma)$ has a particular structure; see~\Cref{fig:thrackles}.

\begin{lemma}[{\cite[Theorem~2.3]{de1995grobner}}]
    \label{lem:thrackles_facets}
    For the corner facet $\sigma$ at $v_i$, $\GG_\prec(\sigma)$ is the star centered at $i$ with a loop at $i$ (thus it contains every edge emanating from $i$).
    For an inner facet, $\GG_\prec(\sigma)$ is an odd cycle with each remaining vertex attached by a single edge to a vertex of the cycle.
\end{lemma}

More generally, we can characterize the affine independence of subsets $S\subset\widetilde{V}$ in pure graph-theoretic terms.
It follows from the rank formula for incidence matrices \cite[Theorem~3.6]{Zaslavsky2013}.

\begin{lemma}[{Proof p.~\pageref{proof:characterization_affinely_independent_sets}, based on \cite[Lemma 2.4]{de1995grobner}}]
    \label{lem:characterization_affinely_independent_sets}
    A subset $S\subset\widetilde{V}$ is affinely independent if and only if every connected component of $\GG_\prec(S)$ has at most one cycle, and any such cycle has odd length.
    Here, we count a loop as an odd cycle of length 1.
\end{lemma}

\subsection{Element quality}
\label{subsec:element_quality}

We still consider a simplex $\Delta$ endowed with a vertex order $\prec$ and its subdivision $\CFK_\prec(\Delta)$.
We are interested in how simplex quality behaves under iterated CFK subdivision.
Since this quality is central to our optimization problems, we recall below a classical result on their volumes, then introduce an explicit measure of fatness.
\Cref{subsec:additional_cfk} contains~additional~results.

\subparagraph{Volume.}

By the Volume Lemma \cite{edelsbrunner1999edgewise,edelsbrunner2000edgewise}, all $d$-simplices in $\CFK_\prec(\Delta)$ have the same volume:%
\begin{equation*}
    \operatorname{vol}(\sigma)= 2^{-d}\operatorname{vol}(\Delta)
    \qquad
    \text{for every facet }\sigma\in\CFK_\prec(\Delta).
\end{equation*}
Consequently, after $r$ successive CFK subdivisions, every $d$-simplex has volume $2^{-rd}\operatorname{vol}(\Delta)$.

\subparagraph{RMS fatness.}

To quantify simplex shape, we define a measure of fatness.
Let us suppose that a simplex $\sigma$ has edge lengths $\ell_{ij}(\sigma) > 0$ where $0 \leq i < j \leq d$.
Denote its maximum edge length by $\ell_{\max}(\sigma)$.
In the prevailing literature, one often defines the fatness as follows:
\begin{align}
    \label{eq:standard_fatness}
    f(\sigma) = C_d \frac{\mathrm{vol}(\sigma)}{(\ell_{\max}(\sigma))^{d}}
    \qquad\text{where}\qquad
    C_d = d!\, \sqrt{\frac{2^d}{d+1}}.    
\end{align}
The constant $C_d$ has been chosen such that the fatness of a regular simplex is always 1. 

The measure of quality in \Cref{eq:standard_fatness} is somewhat pessimistic, as it only explicitly considers the maximum simplicial edge length, and does not directly account for each edge length  $\ell_{ij}(\sigma)$. 
A more optimistic measure of simplex quality is given by the \emph{RMS fatness}
\begin{align}
    \label{eq:rms_fatness}
    f_{\mathrm{rms}} (\sigma) = C_d  \frac{\mathrm{vol}(\sigma)}{(\ell_{\mathrm{rms}}(\sigma))^d}
    \qquad\text{where}\qquad
    \ell_{\mathrm{rms}}(\sigma) = \sqrt{\frac{2}{d(d+1)}\sum_{i=0}^{d} \sum_{j=0}^{i-1} \ell_{ij}^{2}(\sigma)}.
\end{align}

We point out that different vertex orders $\prec$ may produce facets with different RMS fatness.
In this work, we exploit this dependence to optimize the choice of CFK subdivision.
This approach is motivated by a question raised by Edelsbrunner and Grayson in \cite{edelsbrunner1999edgewise,edelsbrunner2000edgewise}: which vertex order yields the best subdivision for a prescribed measure of simplex shape?

\section{Reduced CFK decomposition}
\label{sec:reduced_cfk}

For practical purposes, the complex $\CFK_\prec(\Delta)$ may contain too many vertices.
We seek a way of discarding certain midpoints.
Our strategy, described in \Cref{subsec:contraction_data}, consists in building $\CFK_\prec(\Delta)$ and contracting undesired midpoints.
We derive criteria under which the result is a geometric simplicial complex (\Cref{subsec:admissibility}) and study the quality of its simplices~(\Cref{subsec:cfk_quality}).

\subsection{Contraction data for customization of reduced CFK}
\label{subsec:contraction_data}

\subparagraph{Reduced CFK.}

Let $\Delta^d$ be a simplex with original vertices and midpoints $\widetilde{V}$, as~\Cref{eq:vertices_and_midpoints}.

\begin{definition}
    \label{def:reduced_cfk}
    \emph{Contraction data} on $\Delta$ is a map
    \[
        c\colon \widetilde{V} \to \widetilde{V}
        \qquad\text{such that}\qquad
        c(v_{ij})\in \{v_{ii},v_{jj},v_{ij}\}
        \;\text{ for all }\;
        0 \leq i \leq j \leq d.
    \]
    In particular, original vertices $v_{ii}$ are sent to themselves: $c(v_{ii})=v_{ii}$.
    Midpoints $v_{ij}$ with $c(v_{ij})\neq v_{ij}$ are called \emph{contracted}.
    Given a vertex order $\prec$ on $\Delta$, the \emph{reduced CFK subdivision} $\CFK_\prec(\Delta,c)$ is the image (as a simplicial complex) by $c$ of the CFK subdivision~$\CFK_\prec(\Delta)$:
    \[
        \CFK_\prec(\Delta,c) = c(\CFK_\prec(\Delta)).
    \]
\end{definition}

\begin{figure}[htbp]
	\centering
	\subcaptionbox{
            Admissible contraction data.
            Under $v_{01}\mapsto v_0$, three triangles survive.
            Under $v_{01},v_{02}\mapsto v_0$, only two.
            \label{fig:contraction_data:admissible_2d}
    	}[1\linewidth]{%
    		\includegraphics[width=.965\linewidth]{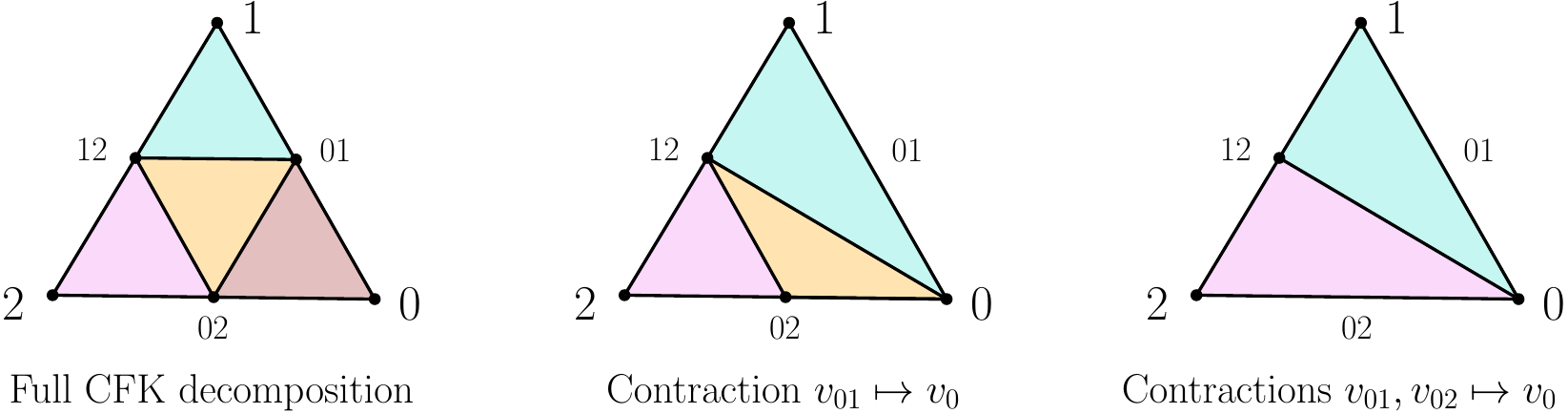}
    	}
    	\\
	\subcaptionbox{
            Admissible contraction data.
            Under $v_{12}\mapsto v_1$, seven facets survive.
            Under $v_{12},v_{13}\mapsto v_1$, only five.
            \label{fig:contraction_data:admissible_3d}
    	}[1\linewidth]{%
    		\includegraphics[width=.975\linewidth]{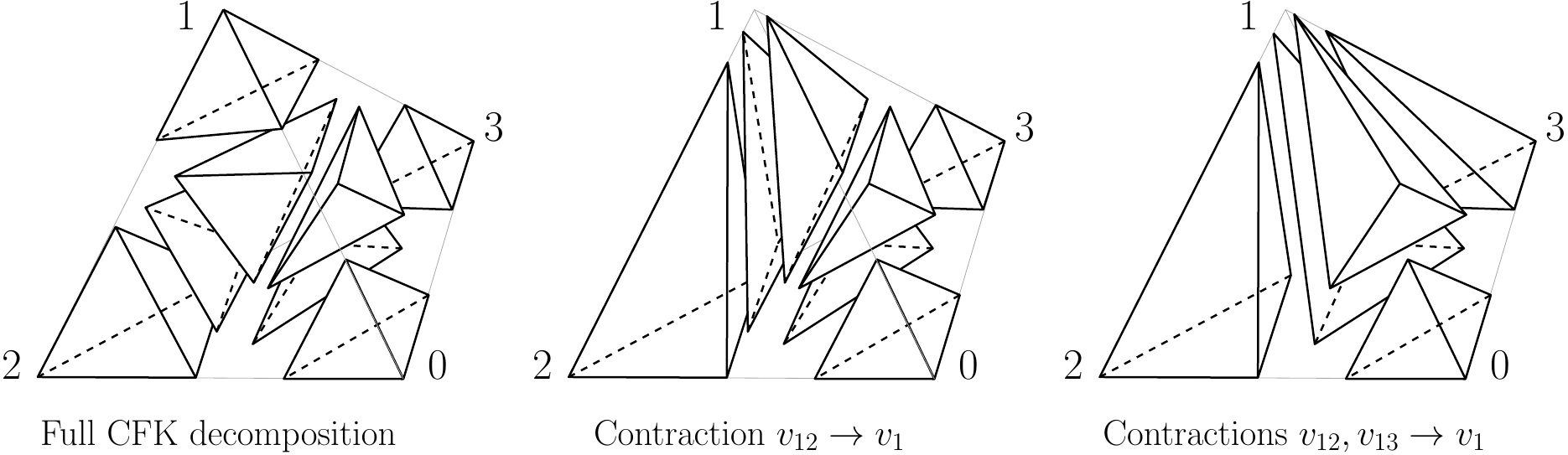}
    	}
    	\\
	\subcaptionbox{
            Non-admissible contraction data.
            \textbf{Left:}
            Under $v_{13}\mapsto v_1$, an inner facet becomes a flat parallelogram: $[v_{01},v_{02},v_{12},v_{13}]\mapsto[v_{01},v_{02},v_{12},v_{1}]$.
            Thus \ref{hyp:1} fails.
            \textbf{Right:} Under $v_{12}\mapsto v_1$ and $v_{23}\mapsto v_3$, we have $[v_2,v_{02},v_{12},v_{23}]\mapsto[v_2,v_{02},v_1,v_3]$ and $[v_{02},v_{03},v_{13},v_{23}]\mapsto[v_{02},v_{03},v_{13},v_3]$.
            These transformed tetrahedra intersect (geometrically) in the triangle $[v_{02},v_{13},v_3]$, which is not a face of the former.
            Thus~\ref{hyp:2}~fails.%
        \label{fig:contraction_data:nonadmissible}
    	}[1\linewidth]{%
    		\includegraphics[width=1\linewidth]{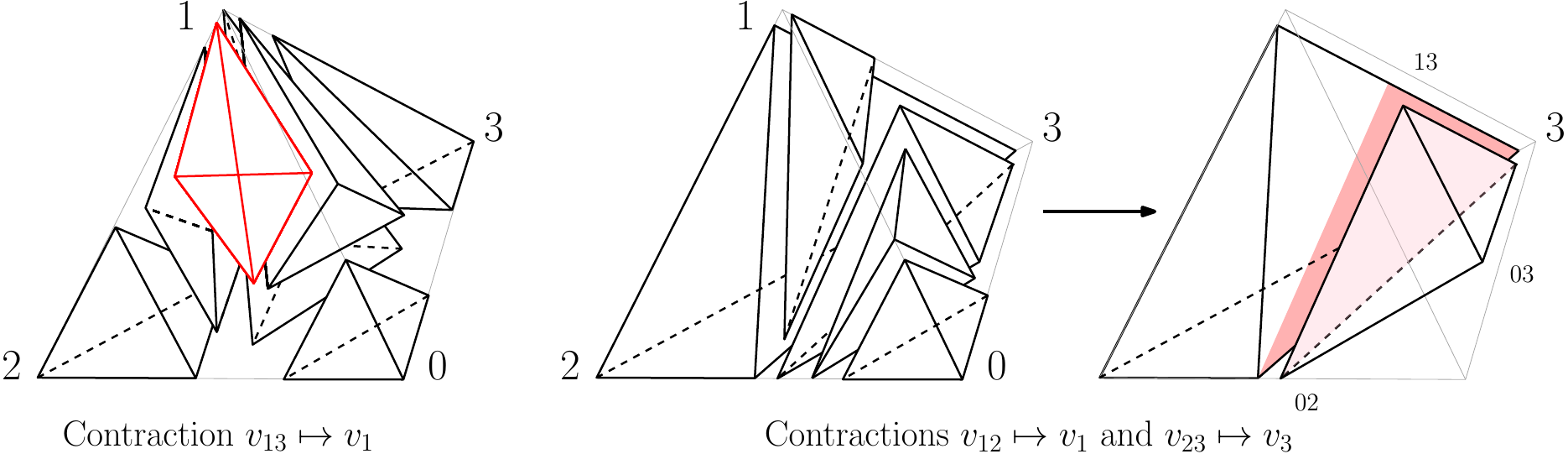}
    }
	\caption{
        The reduced CFK decomposition $\CFK_\prec(\Delta,c)$ is obtained from the full decomposition $\CFK_\prec(\Delta)$ by contracting unwanted edge midpoints $v_{ij}$ onto one of their endpoints, $v_i$ or $v_j$.
    }
	\label{fig:contraction_data}
\end{figure}

Thus, each simplex $\sigma = [w_0,\dots,w_k]$ of the full complex $\CFK_\prec(\Delta)$ yields a simplex $c(\sigma)$ of the reduced complex $\CFK_\prec(\Delta,c)$ by taking the image of its vertices and discarding copies:
\[
    c(\sigma) = \{c(w_0),\dots,c(w_k)\}.
\]
Equivalently, $\CFK_\prec(\Delta,c)$ is obtained by contracting in $\CFK_\prec(\Delta)$ every edge $[v_{ij}, c(v_{ij})]$ onto $c(v_{ij})$ whenever $v_{ij} \neq c(v_{ij})$.
See \Cref{fig:contraction_data} for illustrations in dimensions $d=2$~and~3.

\subparagraph{Admissible contraction data.}

We say that contraction data $c\colon \widetilde{V} \to \widetilde{V}$ is \emph{admissible} if $\CFK_\prec(\Delta,c)$ is a geometric simplicial complex.
This encompasses two conditions:

\begingroup
\renewcommand{\theenumi}{H\arabic{enumi}}
\renewcommand{\labelenumi}{(\theenumi)}
\begin{enumerate}
    \item\label{hyp:1} 
        The vertices of every simplex $\sigma\in\CFK_\prec(\Delta,c)$ are affinely independent.
    \item\label{hyp:2}
        Every two simplices $\sigma,\sigma'\in\CFK_\prec(\Delta,c)$ intersect (geometrically) along their common~face:
        \[
            |\sigma|\cap|\sigma'| = |\sigma\cap \sigma'|
            \qquad\quad \text{where }|\cdot| \text{ denotes the convex hull.}
        \]
\end{enumerate}
\endgroup

\begin{example}
    The contraction data shown in \Cref{fig:contraction_data:admissible_2d,fig:contraction_data:admissible_3d} are all admissible.
    On the left of \Cref{fig:contraction_data:nonadmissible}, \ref{hyp:1} fails because the tetrahedron $[v_{01},v_{02},v_{12},v_{1}]$ is flat (since $v_1+v_{02}=v_{01}+v_{12}$).
    On the right, the image of $[v_{02},v_{1},v_{13},v_{3}]$ is also flat (since $v_{13}=(v_1+v_3)/2$).
    Moreover, two surviving tetrahedra intersect in a triangle that is a face of only one of them, so \ref{hyp:2}~also~fails.
\end{example}

In the next section we derive a combinatorial criterion for admissibility (\Cref{cor:admissibility_combinatorial_criterion}).
Along the way, we show (\Cref{th:admissibility_affine_criterion}) that \ref{hyp:1} implies \ref{hyp:2}.
Thus, only \ref{hyp:1} has to be checked.

\subsection{Two criteria for admissibility}
\label{subsec:admissibility}

\subparagraph{Geometric characterization.}

We start with a geometric criterion.
Our result is based on the following deformation lemma, whose proof relies on Lipman's bijectivity criterion~\cite{Lipman2014}.

\begin{lemma}[Proof p.~\pageref{proof:deformation}]
    \label{lem:deformation}
    For every $d$-dimensional geometric simplex $\Delta$, every contraction data $c\colon \widetilde{V} \to \widetilde{V}$ (see \Cref{def:reduced_cfk}), and every $t\in[0,1)$, the map $c_t\colon |\Delta|\to |\Delta|$ defined by
    \[
        c_t = (1-t)\,\mathrm{id} + tc
        \qquad\quad\text{(where } \mathrm{id} \text{ denotes the identity map)}
    \]    
    is a homeomorphism onto $|\Delta|$.
    Moreover, $c=c_1$ is surjective and has connected fibers.
\end{lemma}

Thus, degeneracies may occur at $t=1$ only.
The lemma also implies that distinct facets $|c(\sigma)|,|c(\sigma')| $ of $\CFK_\prec(\Delta,c)$ cannot overlap in their interior.
Indeed, if it were the case,~then
\[
    c_t(|\sigma|) \;\text{ and }\; c_t(|\sigma'|)
\]
would also overlap in their interior for $t<1$ close to $1$, which is impossible since $c_t$ is a homeomorphism.
Therefore, \ref{hyp:2} may fail only at their common boundary (as in \Cref{fig:contraction_data:nonadmissible}).


\begin{theorem}[Proof p.~\pageref{proof:admissibility_affine_criterion}]
    \label{th:admissibility_affine_criterion}
    Contraction data $c$ is admissible if and only if, for each facet $\sigma\in\CFK_\prec(\Delta)$, the (distinct) vertices of $c(\sigma)$ are affinely independent.
    Thus, \ref{hyp:1} implies \ref{hyp:2}.
\end{theorem}

\subparagraph{Graph characterization.}

We have seen in \Cref{lem:characterization_affinely_independent_sets} that affinely independent sets of $\widetilde{V}$ are characterized in combinatorial terms. 
Combining it with \Cref{th:admissibility_affine_criterion} yields another~criterion.

\begin{corollary}
    \label{cor:admissibility_combinatorial_criterion}
    Contraction data $c$ is admissible if and only if, for each facet $\sigma\in\CFK_\prec(\Delta)$, every connected component of the graph $\GG_\prec(c(\sigma))$ has at most one cycle, which must be~odd.
\end{corollary}

\begin{figure}[htbp]
    \centering
    \includegraphics[width=1\linewidth]{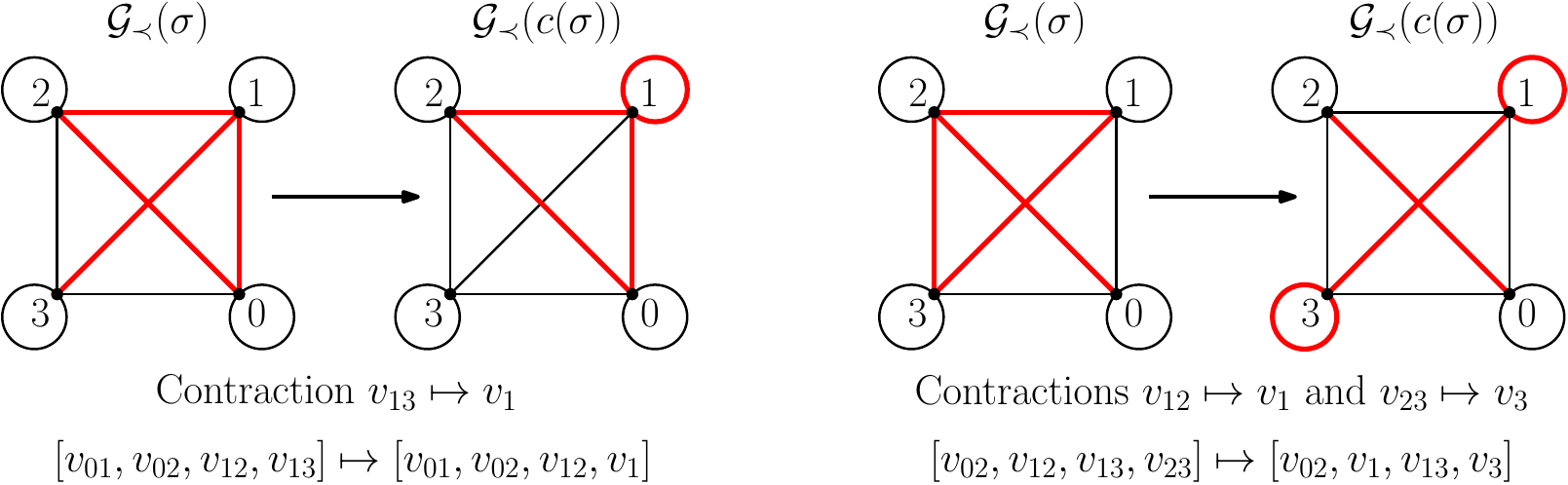}
    \caption{
        \Cref{cor:admissibility_combinatorial_criterion} allows us to check the admissibility of contraction data $c\colon \widetilde{V} \to \widetilde{V}$ on $\Delta$ by inspecting the thrackle graph $\GG_\prec(c(\sigma))$ (see \Cref{subsec:thrackles}) of each facet $\sigma\in\CFK_\prec(\Delta)$.
        We represent in red $\GG_\prec(\sigma)$ and $\GG_\prec(c(\sigma))$ for the two examples of \Cref{fig:contraction_data:nonadmissible} and facets $\sigma$ that become degenerate.%
        }
    \label{fig:combinatorial_criterion_contraction_data}
\end{figure}

\begin{remark}
    \label{rem:admissibility_combinatorial_criterion}
    The graph $\GG_\prec(c(\sigma))$ is obtained by replacing each contracted
    edge $v_{ij}\mapsto c(v_{ij})$ of $\GG_\prec(\sigma)$ by a loop at $c(v_{ij})$ (repeated loops are identified); see \Cref{fig:combinatorial_criterion_contraction_data}.
    Besides, by \Cref{lem:thrackles_facets}, $\GG_\prec(\sigma)$ of an \emph{inner facet} $\sigma$ consists of an odd cycle $Z_\sigma$ with the remaining vertices attached.
    After contraction, the retained cycle edges $Z_\sigma\cap \GG_\prec(c(\sigma))$ form either the entire cycle or a collection of disjoint paths.
    Thus, the criterion in \Cref{cor:admissibility_combinatorial_criterion} fails if and only if \textbf{(1)}~$\GG_\prec(c(\sigma))$ has two loops in such a path or \textbf{(2)} the full cycle $Z_\sigma$ is retained and a loop~is~attached.
\end{remark}

\subsection{Quality of simplices under reduced CFK subdivision}
\label{subsec:cfk_quality}

As recalled in Sections~\ref{subsec:element_quality} and \ref{subsec:additional_cfk}, ordinary CFK subdivision has two important properties: \textbf{(1)} all elements have equal volume, and \textbf{(2)} iterated subdivision produces finitely many similarity classes.
The lemma below provides an equivalent of the first property for reduced CFK subdivision.
The second one, however, need not hold under iterated reduced~CFK~subdivision.%

\begin{lemma}[{Based on \cite[Lemma~2.4]{de1995grobner}, proof p.~\pageref{proof:reduced_CFK_volume}}]
    \label{lem:reduced_CFK_volume}
    Let $\Delta$ be a $d$-simplex, let $c$ be admissible contraction data, and let $\sigma$ be a facet of $\CFK_\prec(\Delta,c)$.
    Then
    \[
        \operatorname{vol}(\sigma) = 2^{k(\sigma)-1-d} \operatorname{vol}(\Delta)
    \]
    where $k(\sigma)$ is the number of connected components of $\GG_\prec(\sigma)$.
\end{lemma}

\begin{figure}[htbp]
    \centering
    \includegraphics[width=1\linewidth]{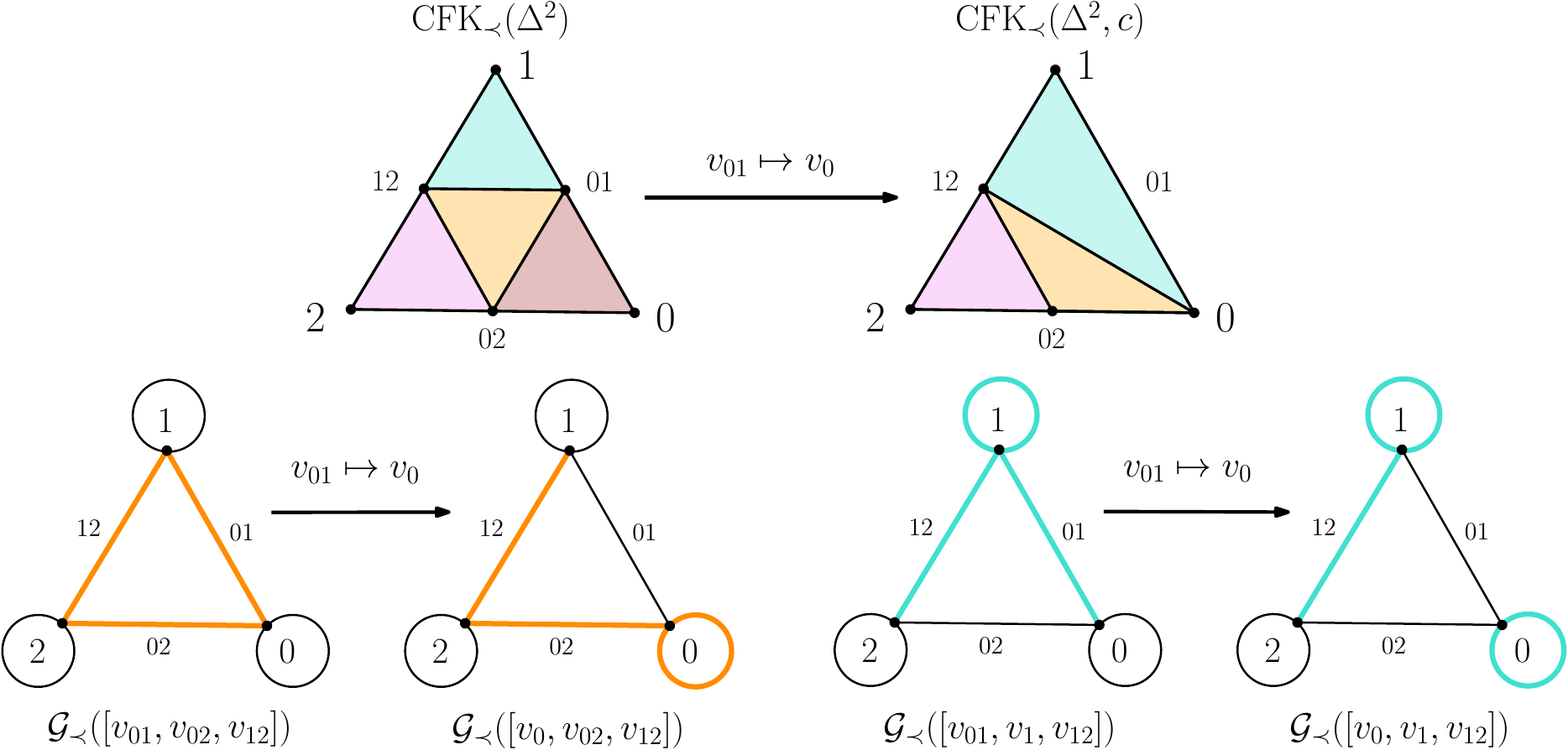}
    \caption{
        \Cref{lem:reduced_CFK_volume} relates the volume of contracted facets to the number of components of~$\GG_\prec(\sigma)$.
        }
    \label{fig:volume_facets}
\end{figure}

In particular, when $c=\mathrm{id}$, every graph $\GG_\prec(\sigma)$ is connected and we recover the usual volume formula; see \Cref{fig:volume_facets}.
We deduce bounds on the fatness and RMS fatness of~facets.

\begin{corollary}[Proof p.~\pageref{proof:reduced_CFK_fatness}]
    \label{cor:reduced_CFK_fatness}
    Under the hypotheses of \Cref{lem:reduced_CFK_volume}, we have
    \[
        f(\sigma)\geq 2^{k(\sigma)-1-d}f(\Delta)
        \qquad\text{ and }\qquad
        f_{\mathrm{rms}}(\sigma)
        \geq
        2^{k(\sigma)-1-d}\beta_d^{-d/2}
        f_{\mathrm{rms}}(\Delta)
    \]
    where $\beta_d = 2\lfloor(d+1)^2/4\rfloor / (d+1)$.
\end{corollary}


\section{Marked edges and compatible contraction data}
\label{sec:marked_edges_and_contraction_data}

The reduced CFK subdivision $\CFK_\prec(\Delta,c)$, introduced in \Cref{sec:reduced_cfk}, provides a framework for \emph{adaptive refinement}.
Starting from the full subdivision $\CFK_\prec(\Delta)$, we contract selected midpoints and retain only those required by the application at hand.

In this section, we encode these requirements by \emph{marking the edges} of $\Delta$.
We seek an admissible subdivision $\CFK_\prec(\Delta,c)$ that retains exactly the midpoints of these edges.
We study three settings of increasing complexity: in \Cref{subsec:marked_edges_fixed_order,subsec:marked_edges_sat}, we are given a fixed vertex order $\prec$ and only the contraction data $c$ must be chosen; in \Cref{subsec:marked_edges_free_order}, both $\prec$ and $c$ must be chosen; and in \Cref{subsec:marked_edges_full_domain}, we optimize over an entire simplicial complex $K$.

\subsection{Compatible contraction with fixed order}
\label{subsec:marked_edges_fixed_order}

Fix a $d$-simplex $\Delta$ and a vertex order $\prec$.
We still denote its vertices by $V$, and its vertices and midpoints by $\widetilde{V}$ (\Cref{eq:vertices_and_midpoints}).
Thus, $\widetilde{V}$ are the vertices of the full decomposition~$\CFK_\prec(\Delta)$.

\subparagraph{Marked edges.}

Rather than prescribing the contraction data $c$ (\Cref{def:reduced_cfk}), we prescribe which midpoints $\widetilde{V}$ must be retained.
By \emph{marked edges}, we refer to any subset of edges of $\Delta$:
\[
    \MM \subset \{ ij \mid 0\leq i<j\leq d\}.
\]
They correspond to midpoints $v_{ij} \in \widetilde{V} \setminus V$ that are not vertices of $\Delta$.
We say that contraction data $c\colon\widetilde{V}\to\widetilde{V}$ is \emph{compatible} with $\MM$, for the order $\prec$, if it is admissible (see \ref{hyp:1}--\ref{hyp:2})~and
\[
    c(v_{ij})=v_{ij}
    \quad\Longleftrightarrow\quad
    ij\in\MM
\]
for all $0\leq i<j\leq d$.
Thus, marked midpoints are retained, and unmarked midpoints are contracted to one of their endpoints.
The resulting reduced CFK subdivision has vertices
\[
    V(\CFK_\prec(\Delta,c)) = V\cup\{v_{ij}\mid ij\in\MM\}.
\]

\subparagraph{Admissibility.}

In this section, we ask whether a prescribed set of marked edges $\MM$ admits compatible contraction data $c$ for a fixed order $\prec$.
In dimension $2$, the answer is always positive: \Cref{fig:contraction_data:admissible_2d} shows compatible choices with three, two, and one marked edges, respectively.

The case of a single marked edge is the only one in which some choices $c$ are inadmissible.
For example, if $\MM=\{01\}$, the contractions $v_{02}\mapsto v_0$ and $v_{12}\mapsto v_1$ yield a flat triangle:
\[
    [v_{01},v_{02},v_{12}]
    \mapsto
    [v_{01},v_0,v_1].
\]
Thus \ref{hyp:1} fails.
On the other hand, the contractions $v_{02}\mapsto v_0$ and $v_{12}\mapsto v_2$ are valid.

In higher dimensions, however, some sets $\MM$ admit no compatible contraction data~at~all.

\subparagraph{Obstructions.}

\begin{figure}[H]
    \centering
    \includegraphics[width=.995\linewidth]{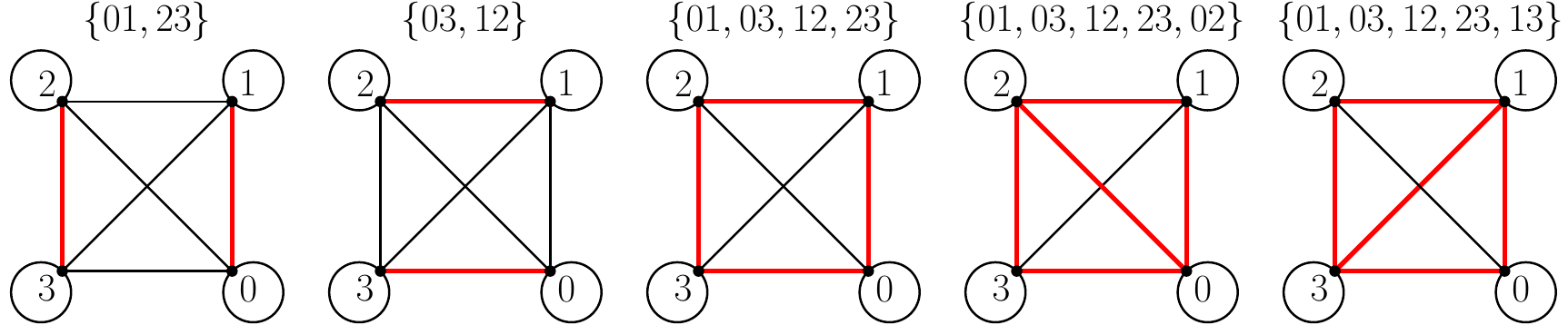}
    \caption{
        Given a subset of edges $\MM$ of $\Delta^d$, we seek admissible contraction data $c\colon \widetilde{V}\to\widetilde{V}$ such that $\CFK_\prec(\Delta,c)$ retains precisely their midpoints.
        For $d=3$, five sets $\MM$ admit no compatible contraction data for the order $v_0\prec v_1\prec v_2\prec v_3$.
        Yet, they are feasible if we allow $\prec$ to~vary~(\Cref{subsec:marked_edges_free_order}).
        }
    \label{fig:obstructions_fixed_order_dim3}
\end{figure}

Consider a tetrahedron $\Delta^3$ with the order $v_0\prec v_1\prec v_2\prec v_3$.
The marked edges $\MM=\{01,23\}$ admits no compatible contraction data.
Indeed, any subdivision with vertex set $V\cup\{v_{01},v_{23}\}$ must contain the diagonal edge $[v_{01},v_{23}]$.
However, $[v_{01},v_{23}]$ is absent from $\CFK_\prec(\Delta)$ as $01$ and $23$ do not form a thrackle, and contractions cannot create an edge between distinct midpoints.
By exhaustive enumeration, we found that five sets~are~infeasible:
\[
    \{01, 23\},\; 
    \{03, 12\},\; 
    \{01, 03, 12, 23\},\; 
    \{01, 03, 12, 23, 02\},\; 
    \{01, 03, 12, 23, 13\},
\]
see \Cref{fig:obstructions_fixed_order_dim3}.
Note that adding or removing edges from $\MM$ can make the problem feasible.

In dimension $4$, we found $391$ infeasible sets among the $2^{10}$ possibilities.
Of these, $320$ restrict to an infeasible set on a 3-dimensional face of $\Delta^4$.
The other $71$ are new to~dimension~$4$.

Although obstructions exist in general, feasibility can be guaranteed under certain conditions, as we will discuss in \Cref{subsec:predetermined_strategies}.
First, we present below an efficient decision~procedure.

\subsection{2-SAT formulation with fixed order}
\label{subsec:marked_edges_sat}

\subparagraph{Graph criterion.}

Fix a vertex order $\prec$ on $\Delta^d$ and fix marked edges $\MM$.
To find compatible contraction data $c$, we encode the graph criterion (\Cref{cor:admissibility_combinatorial_criterion}) as a conjunction of clauses.
Corner facets require no clauses as their images are affinely independent.
For an inner facet $\sigma$ with associated cycle $Z_\sigma$, we encode the violations \textbf{(1)} and \textbf{(2)} of the criterion in \Cref{rem:admissibility_combinatorial_criterion}.

\subparagraph{Clauses.}

For each contracted edge $ij\in E(\Delta)\setminus\MM$, we encode $c$ by Boolean variables $x^{ij}$~via%
\begin{equation}
    \label{eq:variables_contraction_data}
    x^{ij}=1 \Longleftrightarrow c(v_{ij})=v_i,
    \qquad
    x^{ij}=0 \Longleftrightarrow c(v_{ij})=v_j.    
\end{equation}

Next, consider an inner facet $\sigma$ and the cycle $Z_\sigma$ of $\GG_\prec(\sigma)$.
We list its vertices consecutively as $a_\sigma^1,\dots,a_\sigma^k\in\{0,\dots,d\}$ where $k=k_\sigma$.
We read them cyclically, i.e., we put $a^{k+1}_{\sigma}=a^1_{\sigma}$.
Note that the cycle is cut at the edge $a_\sigma^{i}a_\sigma^{i+1}$ if it does not belong to the marked~edges~$\MM$.

To certify admissibility of $c$, we introduce a Boolean variable $y_\sigma^i$
for every cycle vertex $a^i_\sigma$.
We impose that the variables be nondecreasing along retained paths: for every~$i\in\{1,\dots,k\}$,
\[
    a_\sigma^i a_\sigma^{i+1}\in\MM
    \quad\Longrightarrow\quad
    y_\sigma^i\leq y_\sigma^{i+1}.
\]
For each such edge, this condition is expressed by the clause
\begin{equation}
    \label{eq:clause_succ}
    C^{\mathrm{succ}}_{\sigma,i}
    \;:=\;
    \neg y_\sigma^i\lor y_\sigma^{i+1}.
\end{equation}
Moreover, whenever a contraction creates a loop at $a_\sigma^i$, we require $y_\sigma^i=1$.
Explicitly, for every unmarked edge $ab\in E(\GG_\prec(\sigma))\setminus\MM$ and every index $i$ such that $a_\sigma^i\in\{a,b\}$, we~impose%
\begin{equation}
    \label{eq:clause_lopp}
    C^{\mathrm{loop}}_{\sigma,ab,i}
    \;:=\;
    \bigl(c(v_{ab})\neq v_{a_\sigma^i}\bigr) \lor y_\sigma^i.
\end{equation}
Moreover, along a retained path $\dots,a_\sigma^{i-1},a_\sigma^i,a_\sigma^{i+1},\dots$, if a contraction creates a loop at $a_\sigma^i$, then it must be the first vertex such that $y_\sigma^{i}=1$. 
Thus, if the edge $a_\sigma^{i-1}a_\sigma^i$ is marked,~we~require%
\begin{equation}
    \label{eq:clause_prec}
    C^{\mathrm{pred}}_{\sigma,ab,i}
    \;:=\;
    \bigl(c(v_{ab})\neq v_{a_\sigma^i}\bigr) \lor\neg y_\sigma^{i-1}.
\end{equation}
Note that the condition $c(v_{ab})\neq v_{a_\sigma^i}$ is equivalent to $\neg x^{ab}$ when $a_\sigma^i=a$, and $x^{ab}$ when~$a_\sigma^i=b$.

\begin{figure}[htbp]
    \centering
    \includegraphics[width=.85\linewidth]{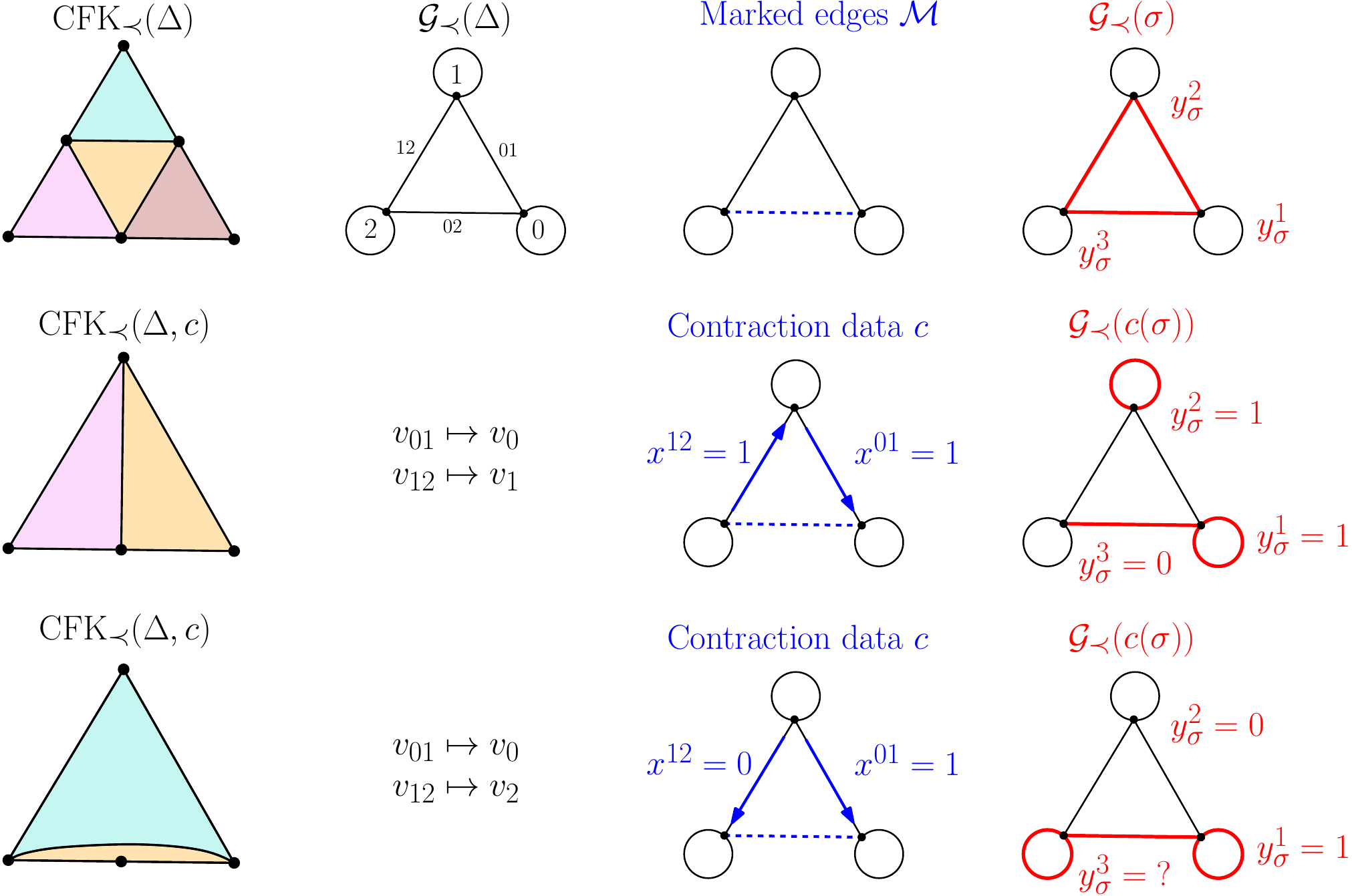}
    \caption{
        \Cref{thm:fixed_order_2sat} encodes the existence of contraction data $c$ compatible with marked edges $\MM$ as a 2-SAT problem.
        The Boolean variables $x^{ij}$, for $ij\notin\MM$, specify the contraction endpoint of each unmarked midpoint.
        For each inner facet $\sigma$ (here, the central triangle $[v_{01},v_{12},v_{02}]$) we orient its cycle $Z_\sigma\subset \GG_\prec(\sigma)$ and associate an auxiliary variable $y_\sigma^i$ with each cycle vertex.
        The clauses encode the fact that $Z_\sigma$ is cut or not after contraction, and whether its connected components contain one cycle at most.
        The middle row shows admissible contraction data together with a satisfying assignment.
        At the bottom, the contraction data are inadmissible ($y_\sigma^3$ should equal both~$0$~and~$1$).
        }
    \label{fig:2sat}
\end{figure}

See \Cref{fig:2sat} for an illustration.
We let $\Phi_{\prec,\MM}(x,y)$ be the conjunction of all these clauses:
\[
    \bigwedge_{\substack{\sigma\in\CFK_\prec(\Delta)\\ \text{inner facet}}}
    \Bigg(
    \Bigg(
        \bigwedge_{\substack{1\leq i\leq k_\sigma\\a_\sigma^i a_\sigma^{i+1}\in\MM}}
        C^{\mathrm{succ}}_{\sigma,i}
    \Bigg)
    \wedge
    \Bigg(
        \bigwedge_{\substack{ab\in E(\GG_\prec(\sigma))\setminus\MM\\1\leq i\leq k_\sigma\\a_\sigma^i\in\{a,b\}}}
        C^{\mathrm{loop}}_{\sigma,ab,i}
    \Bigg)
    \wedge
    \Bigg(
        \bigwedge_{\substack{ab\in E(\GG_\prec(\sigma))\setminus\MM\\1\leq i\leq k_\sigma\\a_\sigma^i\in\{a,b\}\\a_\sigma^{i-1}a_\sigma^i\in\MM}}
        C^{\mathrm{pred}}_{\sigma,ab,i}
    \Bigg)
    \Bigg).
\]

\begin{theorem}[Proof p.~\pageref{proof:fixed_order_2sat}]
    \label{thm:fixed_order_2sat}
    The contraction data $c$ encoded by $x$ in \Cref{eq:variables_contraction_data} is compatible with marked edges $\MM$ if and only if there exists an assignment $y$ satisfying~$\Phi_{\prec,\MM}(x,y)$.
\end{theorem}

\begin{remark}
    \Cref{thm:fixed_order_2sat} reduces the existence of compatible contraction data to a 2-SAT problem.
    Each inner facet corresponds to $O(d)$ clauses and auxiliary variables, hence the formula $\Phi_{\prec,\MM}(x,y)$ has size $O(d2^d)$.
    Our approach avoids listing all the $2^D$ candidate contraction data, where $D$ is the number of non-marked edges, which can be as large as~$O(d^2)$.
\end{remark}

\subsection{Compatible contraction data with free order}
\label{subsec:marked_edges_free_order}

\subparagraph{Relaxation of the problem.}

We now allow the vertex order $\prec$ on $\Delta$ to vary.
Given a set of marked edges $\MM$, we seek both an order $\prec$ and contraction data $c$ compatible with $\MM$.

This additional choice makes all sets of marked edges $\MM$ feasible in dimension 3, as verified computationally.
In dimension 4, we identified exactly two obstructions: marked edges $\MM$ are not feasible when, seen as a subgraph of $\GG_\prec(\Delta)$, they form \textbf{(1)} the disjoint union of complete graphs $K_3\sqcup K_2$, or \textbf{(2)} the bow tie $K_3\vee K_3$ (two triangles sharing one~vertex).

These examples extend to families of obstructions in dimensions $d=2k+2$ and $2k+2\ell$.

\begin{lemma}[Proof p.~\pageref{proof:free_order_odd_cycle_obstructions}]
    \label{lem:free_order_odd_cycle_obstructions}
    Suppose that the subgraph of $\GG_\prec(\Delta)$ induced by $\MM$ is
    \[
        C_{2k+1}\sqcup K_2
        \qquad\text{or}\qquad
        C_{2k+1}\vee C_{2\ell+1}
    \]
    for some $k,\ell\geq1$, where $C_i$ denotes the cyclic graph and $\vee$ denotes the identification of one vertex.
    Then no compatible contraction data exists for any order $\prec$ on the vertices of $\Delta$.
\end{lemma}


\subparagraph{Exhaustive search over orders.}

Given marked edges $\MM$, we can solve the free-order problem by applying the
2-SAT formulation of \Cref{thm:fixed_order_2sat} separately to each order $\prec$.
Compatible contraction data exist if and only if at least one formula $\Phi_{\prec,\MM}(x,y)$ is satisfiable.

As explained in \Cref{subsec:cyclic_orders}, orders $\prec$ are considered up to cyclic shift and reversal, hence there are $d!/2$ orders to consider.
Moreover, each 2-SAT formula has size $O(d2^d)$.
Therefore, since 2-SAT admits a linear-time algorithm \cite{ASPVALL1979121}, the total time required is $O(d \times d! \times  2^d)$.

\subsection{Conformity and optimization on a full domain}
\label{subsec:marked_edges_full_domain}

We now consider a pure $d$-dimensional simplicial complex $K$ and marked edges $\MM\subset E(K)$.

\subparagraph{Conformity.}

On each facet $\Delta\in K$, the exhaustive search of \Cref{subsec:marked_edges_free_order} decides whether there exist an order $\prec_\Delta$ and contraction data $c_\Delta$ compatible with the restricted marked edges $\MM\cap E(\Delta)$.
If feasible, this process yields a local subdivision $\CFK_{\prec_\Delta}(\Delta,c_\Delta)$.

Consider a neighbor facet $\Delta'\in K$.
The same process yields another simplicial complex $\CFK_{\prec_{\Delta'}}(\Delta',c_{\Delta'})$.
To glue these complexes together, we must ensure that they coincide on their common boundary $\Delta\cap\Delta'$.
The following lemma gives a criterion for~this~compatibility.

\begin{lemma}[Proof p.~\pageref{proof:optimization_scheme_conformity}]
    \label{lem:optimization_scheme_conformity}
    Let $\Delta$ be a simplex endowed with an order $\prec$ and admissible contraction data $c$.
    For every simplex $\sigma \in \Delta$, the restriction $c|_\sigma$ is admissible for $\prec|_\sigma$, and
    \[
        \CFK_\prec(\Delta,c) |_\sigma = \CFK_{\prec|_\sigma}(\sigma,c|_\sigma).
    \]
\end{lemma}

Thus, we can glue local subdivisions $\CFK_{\prec_\Delta}(\Delta,c_\Delta)$ and $\CFK_{\prec_{\Delta'}}(\Delta',c_{\Delta'})$ as long as their order and contraction data agree on their intersection.
Explicitly, we require
\begin{equation}
    \label{eq:optimization_scheme_conformity_data}
    \prec_\Delta |_{\Delta\cap\Delta'} =\; \prec_{\Delta'}|_{\Delta\cap\Delta'}
    \qquad\text{and}\qquad
    c_\Delta|_{\Delta\cap\Delta'} = c_{\Delta'}|_{\Delta\cap\Delta'},
\end{equation}
where the orders are compared up to cyclic shift and reversal.
We note that this condition is, in general, stronger than simply requiring the simplicial complexes to agree on their~intersection:%
\begin{equation}
    \label{eq:optimization_scheme_conformity_complex}
    \CFK_{\prec_\Delta}(\Delta,c_\Delta) |_{\Delta\cap\Delta'} = \CFK_{\prec_{\Delta'}}(\Delta',c_{\Delta'}) |_{\Delta\cap\Delta'}.
\end{equation}

\subparagraph{Optimization scheme.}

We apply the local subdivision procedure on the full domain.
For each facet $\Delta$ of $K$, let $\mathcal{S}_\Delta$ be the set of reduced CFK subdivisions compatible with the marked edges $\MM \cap \Delta$.
We encode them as pairs $(\prec_\Delta,c_\Delta)$ of order and contraction data.

The global feasibility problem now reduces to a constraint satisfaction problem: we must choose one subdivision $L_\Delta\in \mathcal{S}_\Delta$ per facet $\Delta\in K$, subject to the conformity conditions in Equations~\eqref{eq:optimization_scheme_conformity_data} or \eqref{eq:optimization_scheme_conformity_complex}.
Their union is a subdivision of $K$ with inserted~midpoints~$\MM$:
\[
    \bigcup_{\substack{\Delta\in K\\ \Delta\text{ is a facet}}} L_\Delta.
\]
Next, to optimize element quality, we associate with each candidate its minimum RMS~fatness:%
\begin{equation}
    \label{eq:minimum_fatness}
    f_{\mathrm{rms}}(L_\Delta)
    = \min_{\substack{\sigma\in L_\Delta\\ \sigma\text{ is a facet}}} f_{\mathrm{rms}}(\sigma).
\end{equation}
We then maximize $\min_{\Delta\in K}f_{\mathrm{rms}}(L_\Delta)$ across all compatible choices of local subdivisions $L_\Delta$.

\section{Numerical experiments}
\label{sec:experiments}

\subparagraph{Objective.}

For $d=2,\dots,6$, we consider a \textbf{sphere}, an (oblique) \textbf{hyperplane}, and the boundary of a (rotated) \textbf{hypercube} $X$ in $\mathbb{R}^d$.
They are represented as zero sets $X=\phi^{-1}(0)$ with $\phi\colon\mathbb{R}^d\to\mathbb{R}$ continuous.
The task is to iteratively refine a mesh around these objects.

We start from the Kuhn triangulation of the cube $[0,1]^d$; it has $3^d$ vertices.
At each iteration, we evaluate $\phi$ at the current vertices and mark the \emph{crossing edges},~defined~as
\[
    \MM = \{vw \in K \text{ edge} \mid \phi(v)\phi(w) < 0 \}.
\]
We insert their midpoints $(v+w)/2$ and build a new triangulation.

We compare our strategy (\emph{reduced CFK}) with Grande's placing construction (\emph{Grande red-green})~\cite{Grande2018}.
Our implementation is detailed below.
For Grande's, which expects a global order of the vertices, we arbitrarily place all negative vertices ($\phi(v)<0$) before the positive vertices.
At iteration $i$, we record the number of facets of the current complex $K_i$, their minimum and (arithmetic) mean RMS fatness, and the maximal crossing-edge length
\[
    \ell_i = \max \big\{ \|v-w\| \mid vw\in E(K_i),\; \phi(v)\phi(w)<0 \big\}.
\]
It measure how fine the mesh is near $X$.
Note that $\ell_i$ may increase at some refinement steps.
We performed $i_\mathrm{max} = 19, 7, 5, 3, 2$ refinements in dimension $d=2,3,4,5,6$,~respectively.

We refer to \Cref{subsec:predetermined_strategies} for additional comments on this problem.
In particular, \Cref{lem:bicoloring_block_order} shows that the set $\MM$ of crossing edges is always feasible, so our approach finds a solution.
We also show in \Cref{prop:isomanifold_grande} that Grande's construction is, here, a particular case of ours.

\subparagraph{Our implementation.}

We implemented the construction in \texttt{Python}, using \texttt{NumPy} for computations and the \texttt{CP-SAT} solver from \texttt{OR-Tools} for constraint satisfaction problems \cite{cpsatlp,ortools}.
The CFK subdivisions are generated from \Cref{eq:facets}.
Given a list of marked edges $\MM\subset E(K)$, we enumerate vertex orders $\prec$ up to cyclic shift and reversal, and deduce admissible contractions by the 2-SAT formulation (\Cref{thm:fixed_order_2sat}).
The global solver then selects one subdivision per facet $\Delta\in K$, enforcing conformity along common faces as in~\Cref{eq:optimization_scheme_conformity_complex}.

The optimization goes in two steps: \textbf{(1)} we maximize the \emph{minimal fatness} $f_{\mathrm{rms}}(L_\Delta)$ across compatible local subdivisions $L_\Delta$, as \Cref{eq:minimum_fatness}; then \textbf{(2)} we maximize the~\emph{average~fatness}.

We capped the runs at $3600$ seconds (see \Cref{fig:experiments_curves} for specific durations).
This includes candidate enumeration, model construction, and optimizations.
In \Cref{fig:experiments_curves}, filled markers indicate that both optimizations were completed with proved optimality.
Hollow markers indicate that optimality is unproved, in which case we retain the best feasible~subdivision~found.

\subparagraph{Results.}

The quantitative results are presented in \Cref{fig:experiments_curves}.
In addition, \Cref{fig:experiments_meshes} compares the first three refinement steps of Grande's method and ours in dimensions $d=2$ and $3$.

As seen in \Cref{fig:experiments_curves}, at each refinement step and across all experiments, reduced CFK produces no more facets and achieves a larger mean RMS fatness than Grande red-green.
At the last refinement, the reduction in facets ranges from $29\%$ to $89\%$, with a median of~$48\%$.
The mean RMS fatness is between $1.22$ and $3.67$ times that of Grande, with a median of~$2.45$.

The minimum fatness and local mesh size $\ell_i$ also improve, except for the line in $\mathbb{R}^2$, where Grande performs better at certain iterations.
Note that this does not contradict \Cref{prop:isomanifold_grande}, which identifies Grande's triangulation as a particular reduced CFK decomposition.
Indeed, each method refines its own mesh, so subsequent optimizations have~different~inputs.

\begin{figure}[!htbp]
	\centering
	\subcaptionbox{
            Results in $\mathbb{R}^2$ (19 refinements).
            The first three refinements took at most $0.03$, $0.03$, and $0.04$ seconds.
    	}[1\linewidth]{
            \includegraphics[width=.975\linewidth]{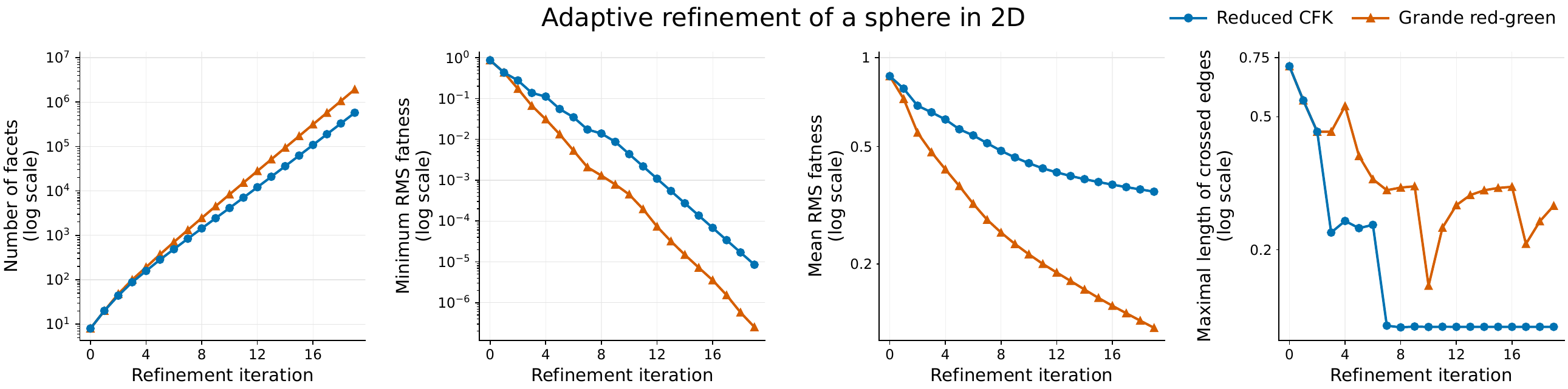}
            \par\vspace{.225em}
            \includegraphics[width=.975\linewidth]{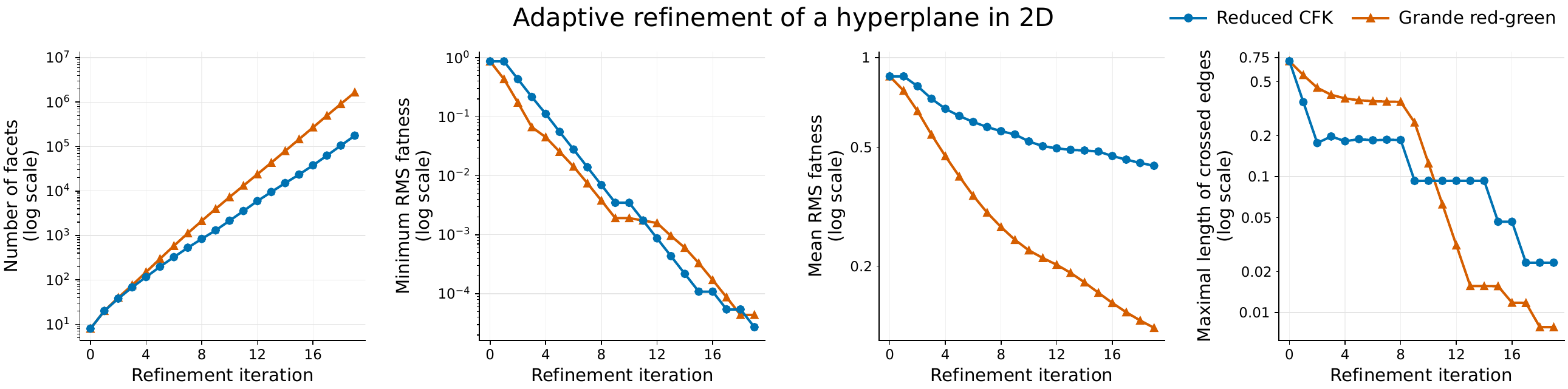}
            \par\vspace{.225em}
            \includegraphics[width=.975\linewidth]{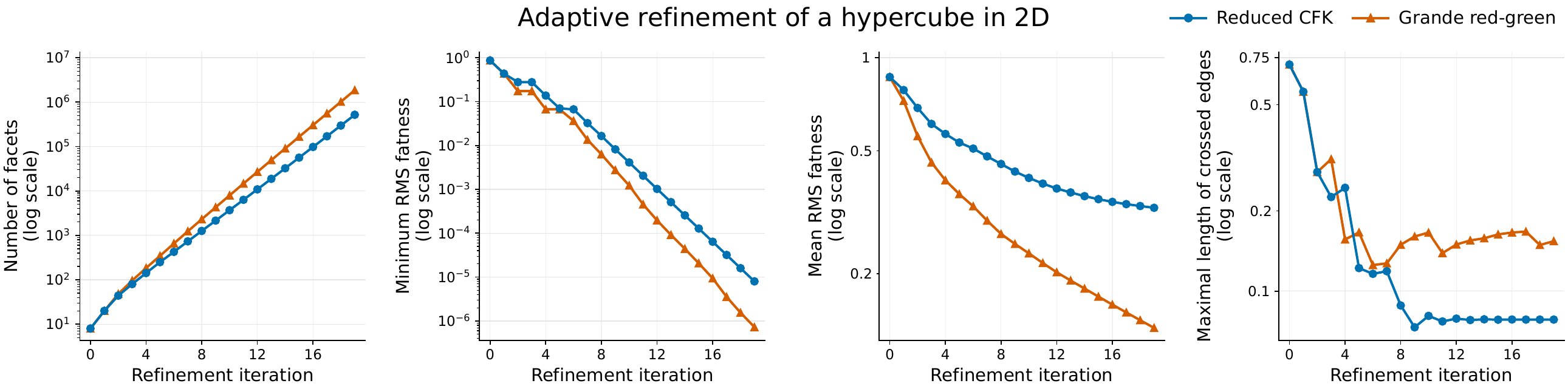}
        }
	\par\medskip
	\subcaptionbox{
            Results in $\mathbb{R}^3$ (7 refinements).
            The first three refinements took at most $0.27$, $0.56$, and $2.62$ seconds.
    	}[1\linewidth]{
            \includegraphics[width=.975\linewidth]{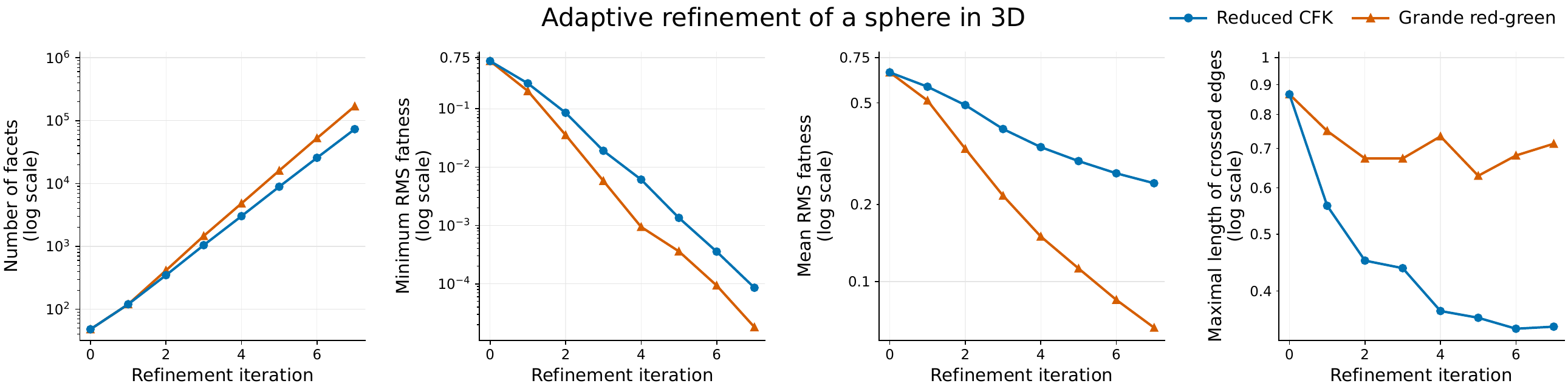}
            \par\vspace{.225em}
            \includegraphics[width=.975\linewidth]{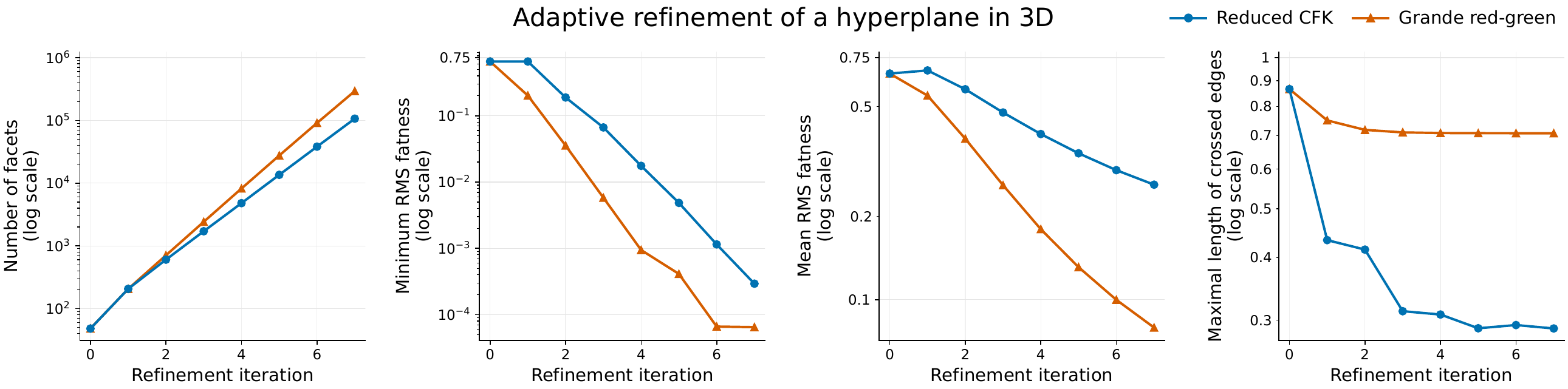}
            \par\vspace{.225em}
            \includegraphics[width=.975\linewidth]{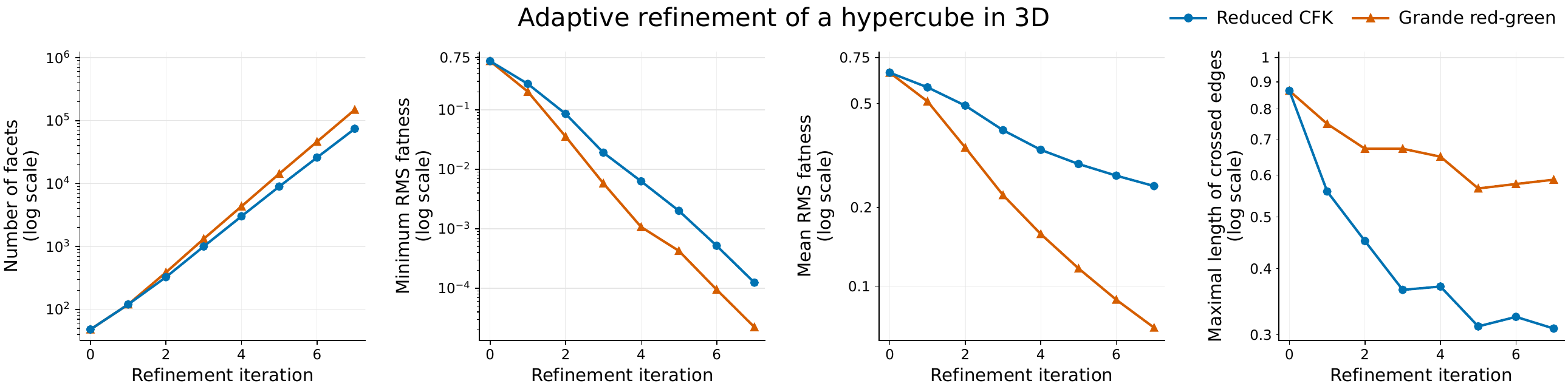}
        }
\end{figure}

\begin{figure}[htbp]
    \ContinuedFloat
    \subcaptionbox{
            Results in $\mathbb{R}^4$ (5 refinements).
            The first three refinements took at most $13$, $98$, and $150$ seconds.
    	}[1\linewidth]{
            \includegraphics[width=.975\linewidth]{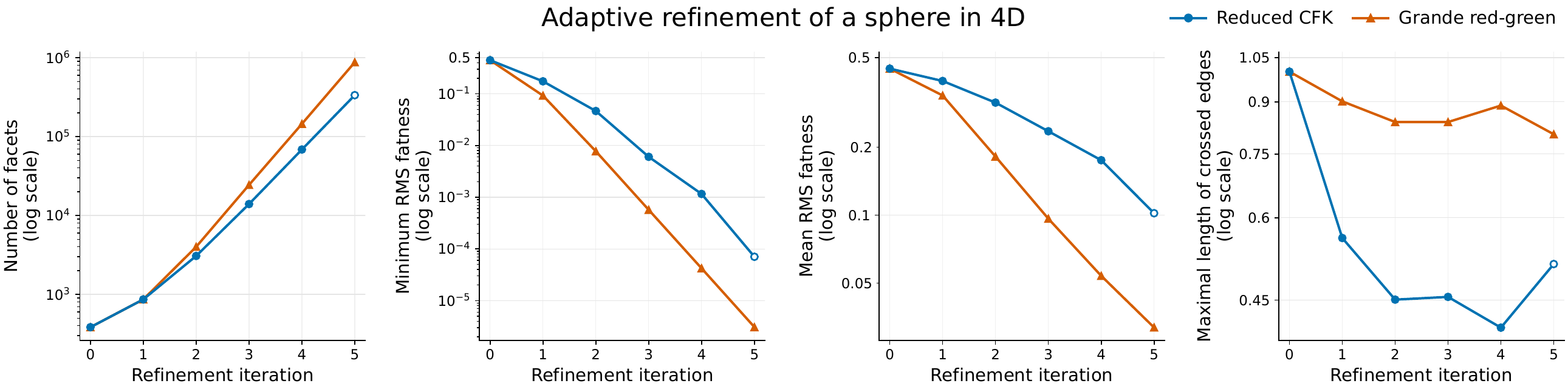}
            \par\vspace{.10em}
            \includegraphics[width=.975\linewidth]{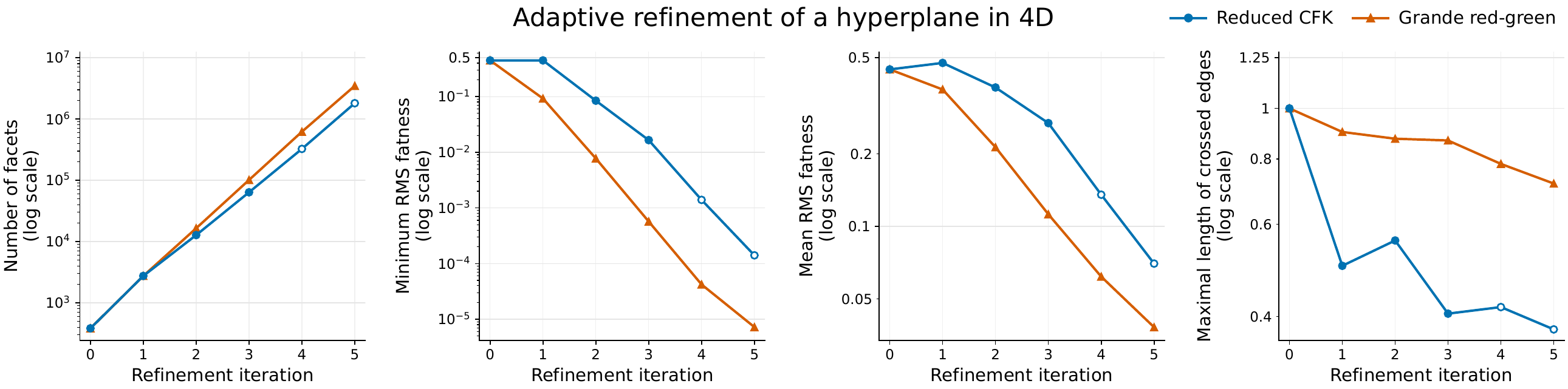}
            \par\vspace{.10em}
            \includegraphics[width=.975\linewidth]{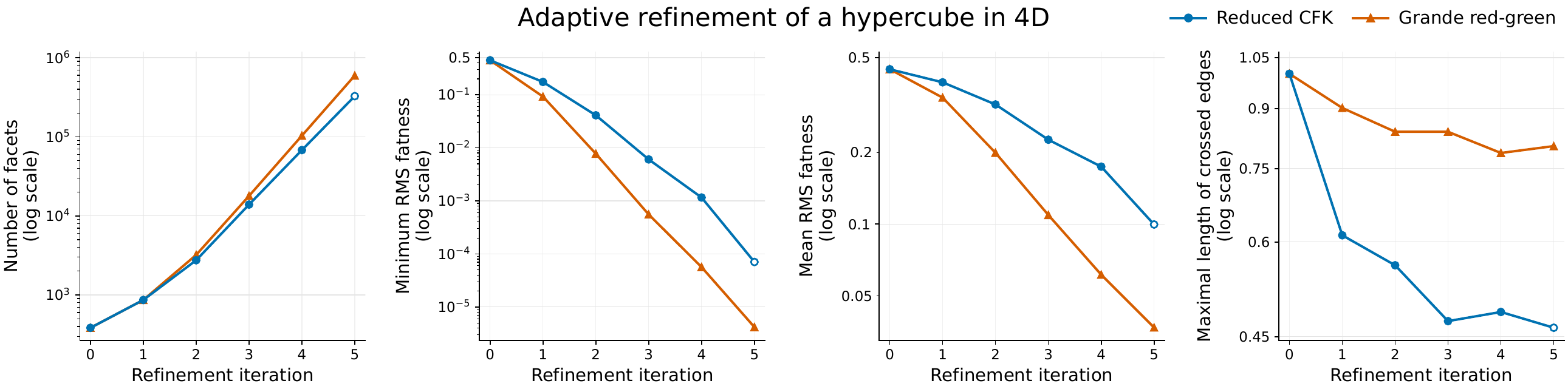}
        }
	\hfill\\[1em]
	\subcaptionbox{
            Results in $\mathbb{R}^5$ (3 refinements).
            The three refinements took at most $164$, $3066$, and $364$ seconds.
    	}[1\linewidth]{
            \includegraphics[width=.975\linewidth]{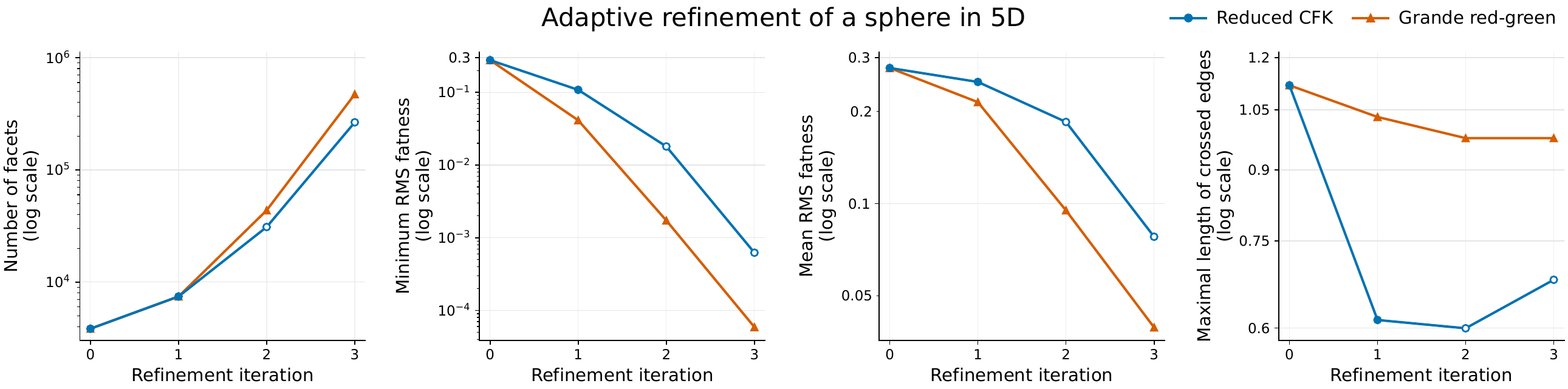}
            \par\vspace{.10em}
            \includegraphics[width=.975\linewidth]{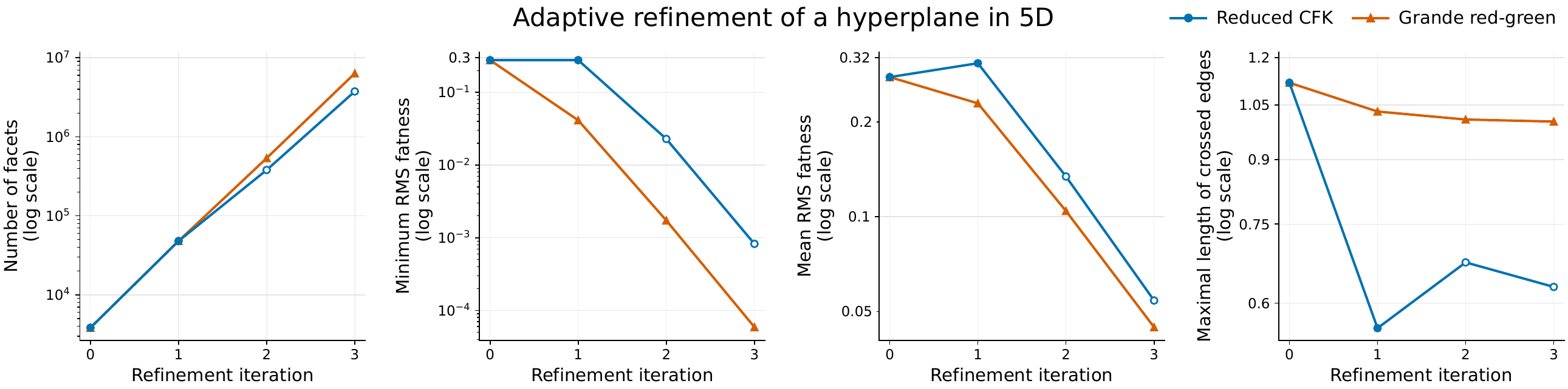}
            \par\vspace{.10em}
            \includegraphics[width=.975\linewidth]{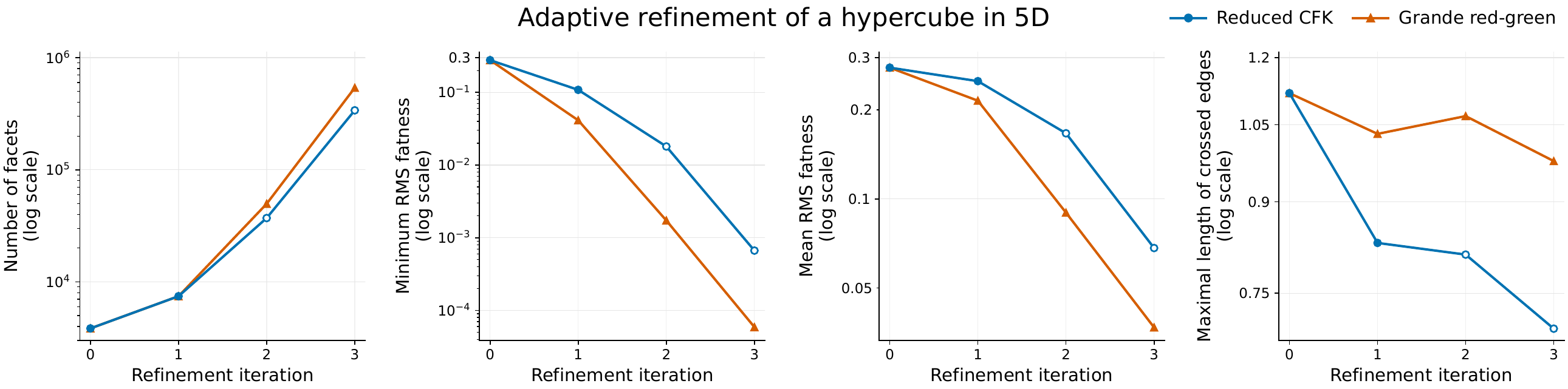}
        }
\end{figure}

\begin{figure}[htbp]
    \ContinuedFloat
	\subcaptionbox{
            Results in $\mathbb{R}^6$ (2 refinements).
            The two refinements took at most $311$ and $1646$ seconds.
    	}[1\linewidth]{
            \includegraphics[width=.975\linewidth]{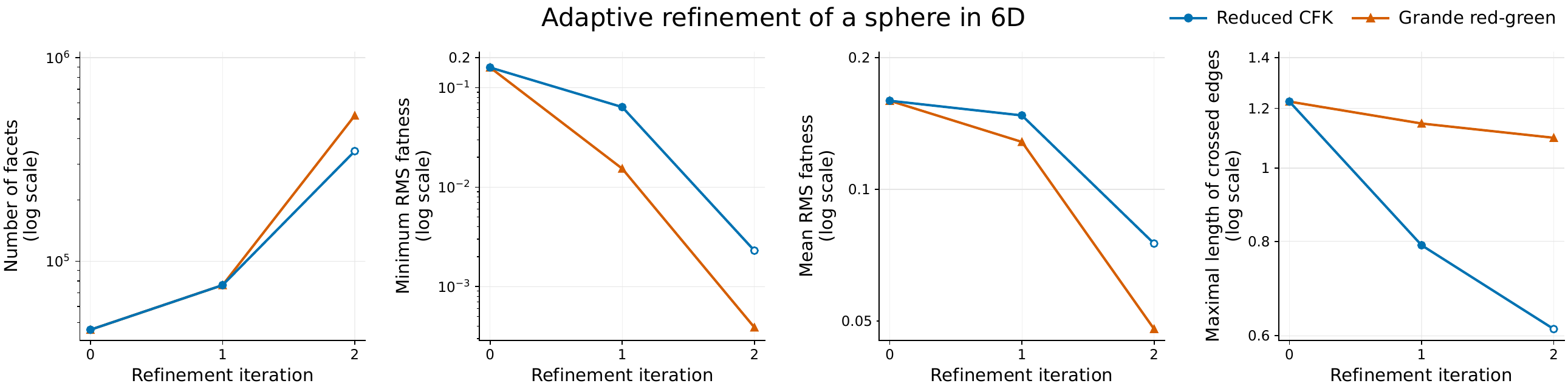}
            \par\vspace{.2em}
            \includegraphics[width=.975\linewidth]{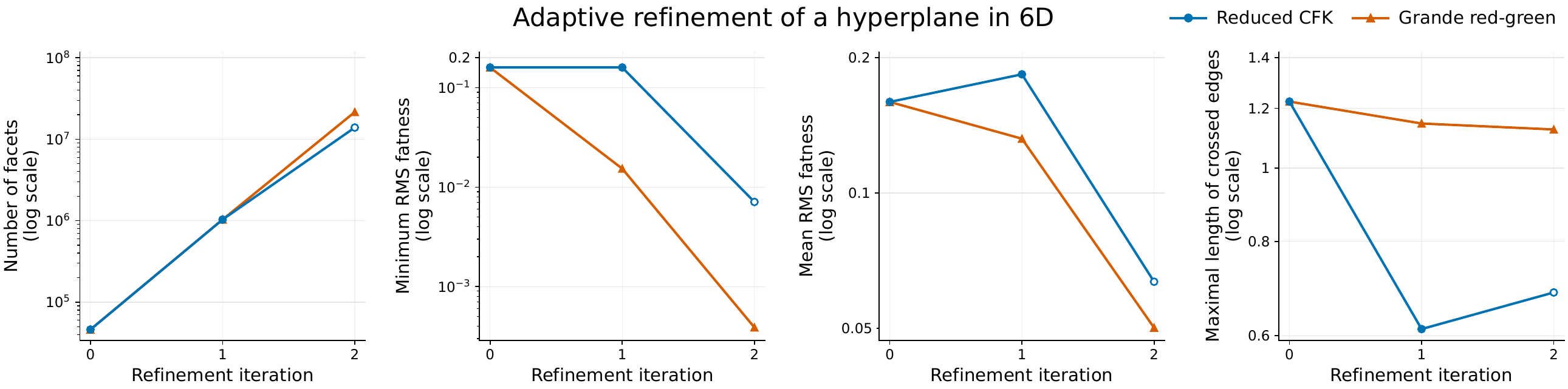}
            \par\vspace{.2em}
            \includegraphics[width=.975\linewidth]{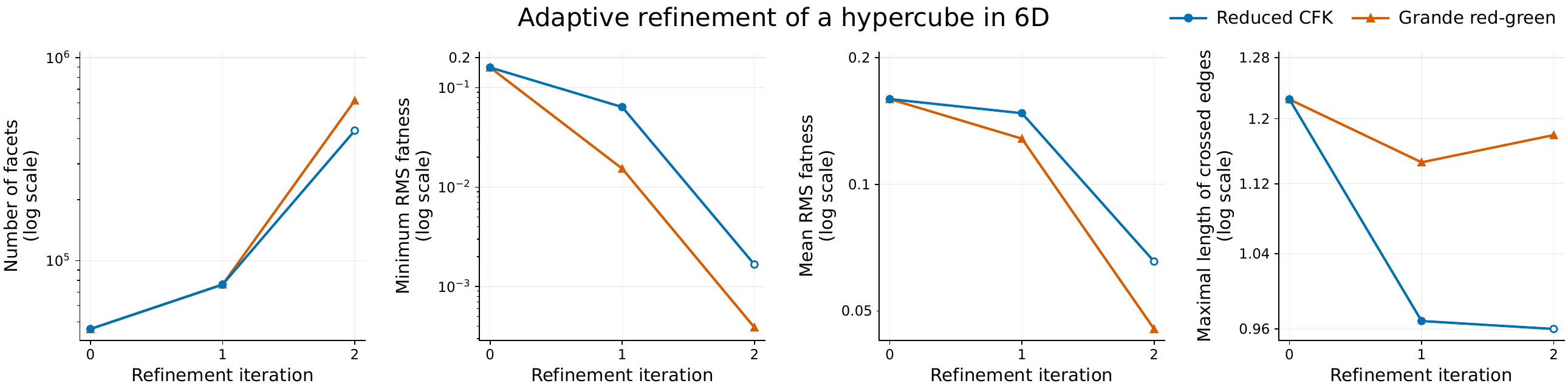}
        }
	\caption{
		Number of facets, minimum quality, mean quality, and local mesh size under iterated adaptive refinement, for both the proposed strategy (\emph{reduced CFK}) and Grande's (\emph{Grande red-green}).
		}
    \label{fig:experiments_curves}
\end{figure}

\begin{figure}[!htbp]
    \centering
    \includegraphics[width=.975\linewidth]{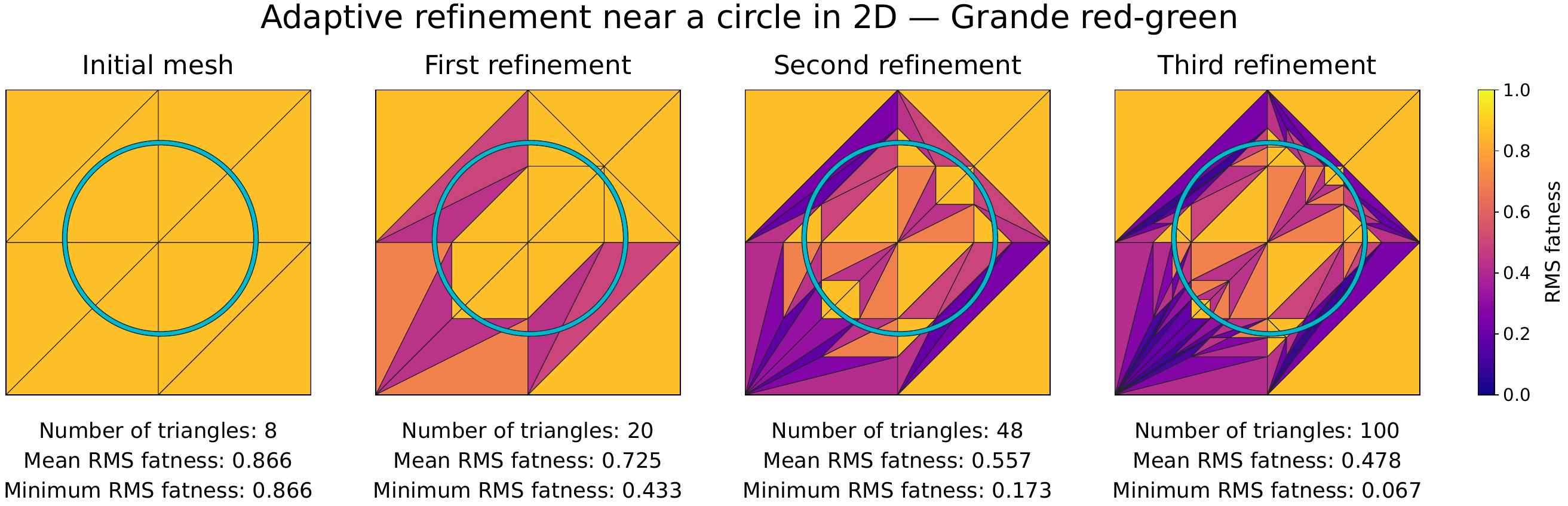}
    \par\bigskip
    \includegraphics[width=.975\linewidth]{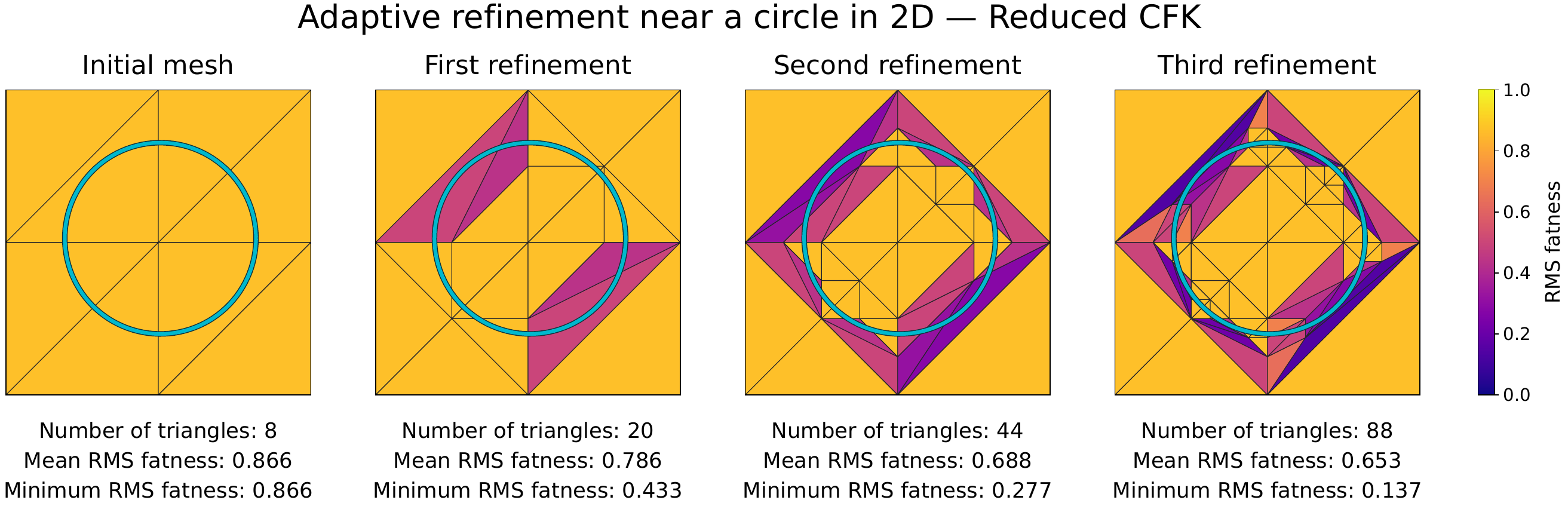}
    \phantomcaption
\end{figure}

\begin{figure}[htbp]
    \ContinuedFloat
    \centering
    \includegraphics[width=1\linewidth]{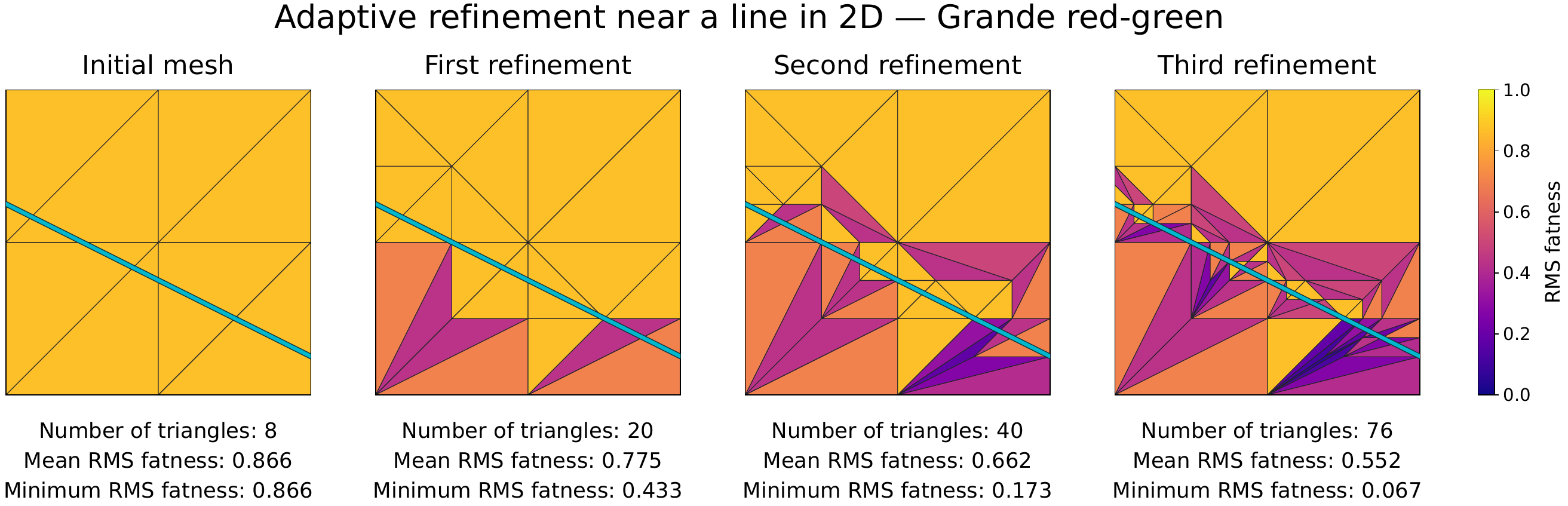}
    \par\bigskip
    \includegraphics[width=1\linewidth]{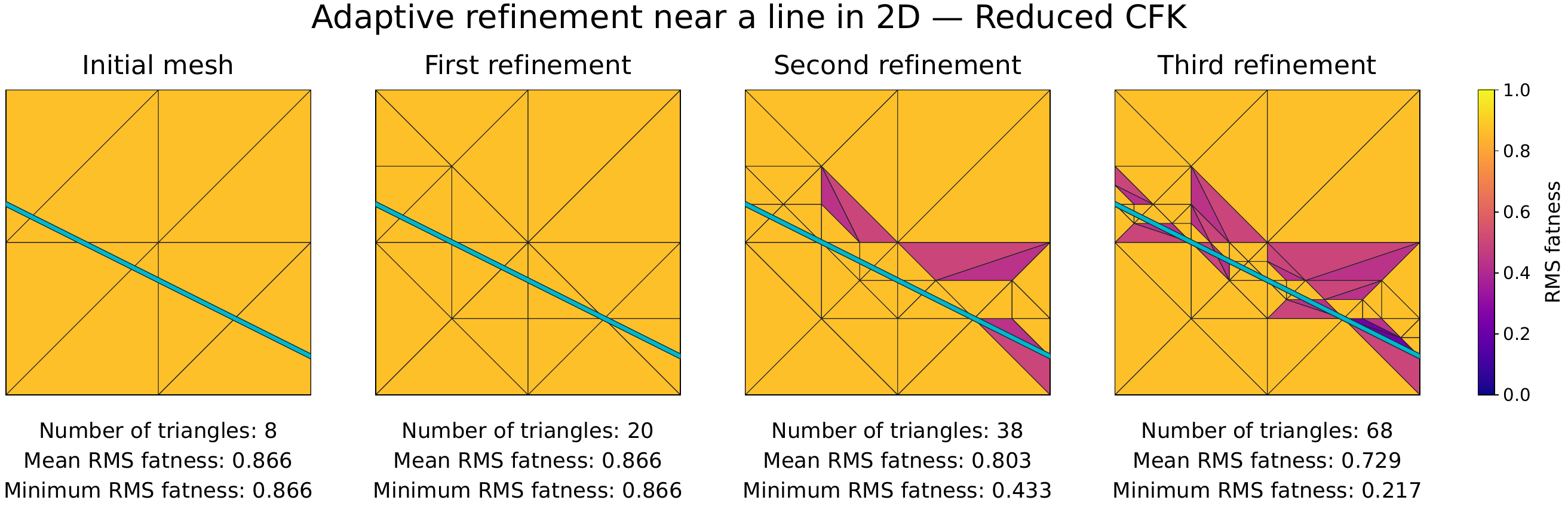}
\end{figure}

\begin{figure}[htbp]
    \ContinuedFloat
    \centering
    \includegraphics[width=1\linewidth]{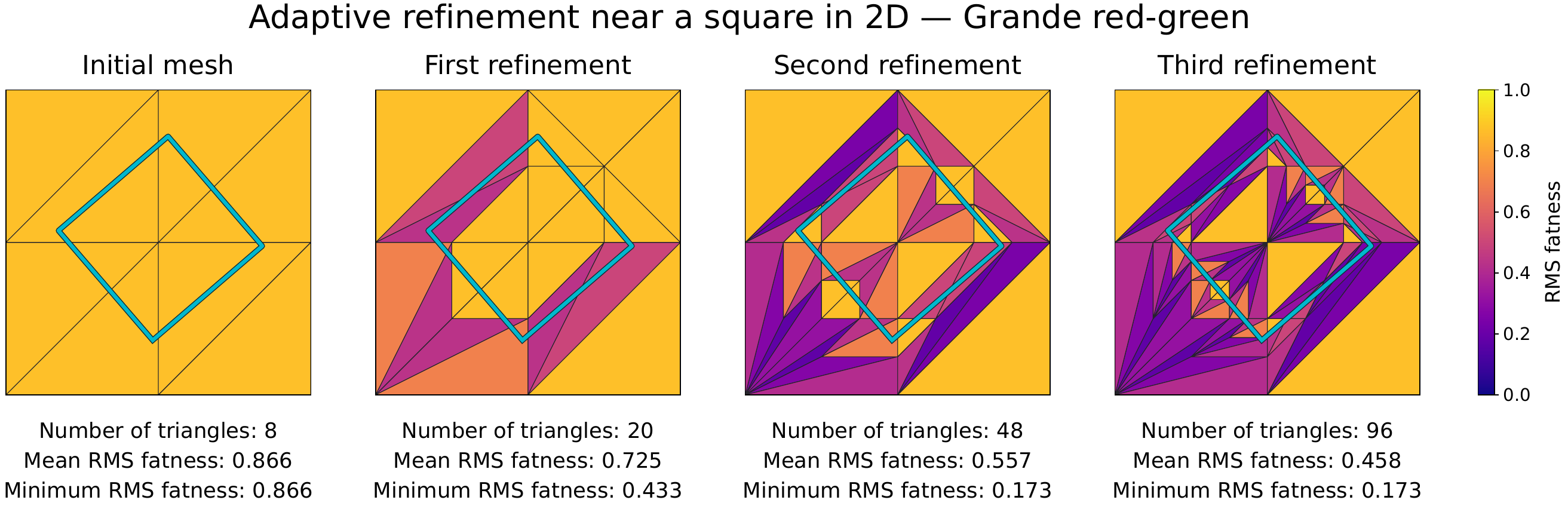}
    \par\bigskip
    \includegraphics[width=1\linewidth]{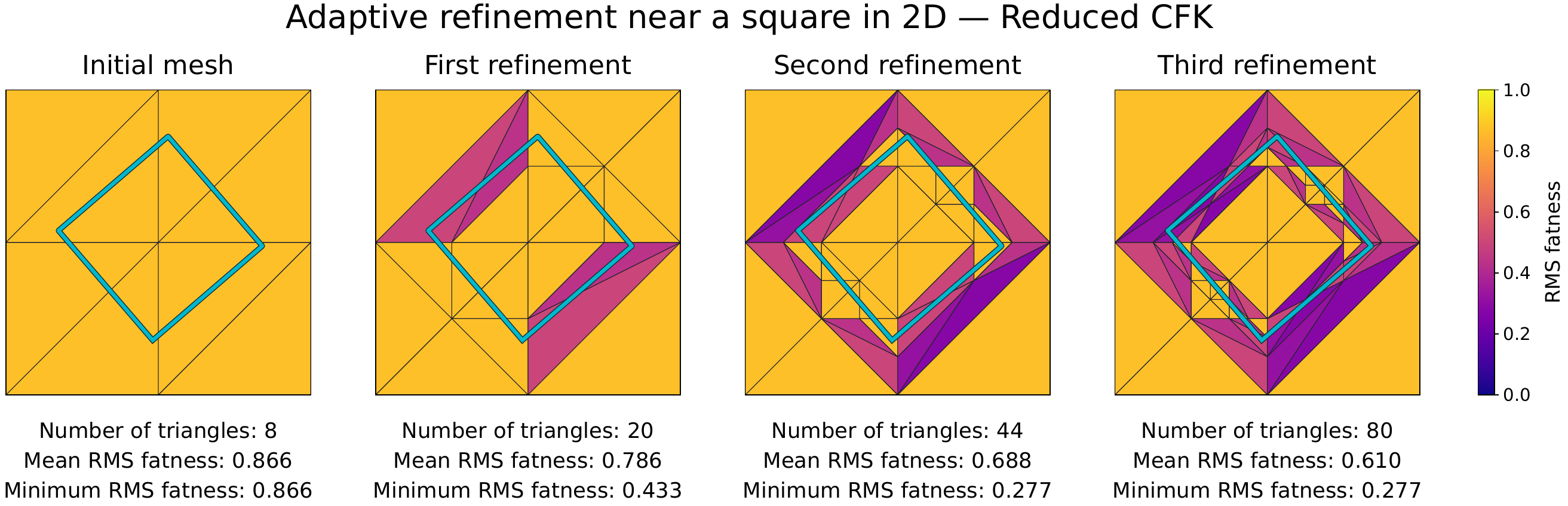}
\end{figure}

\begin{figure}[htbp]
    \ContinuedFloat
    \centering
    \includegraphics[width=1\linewidth]{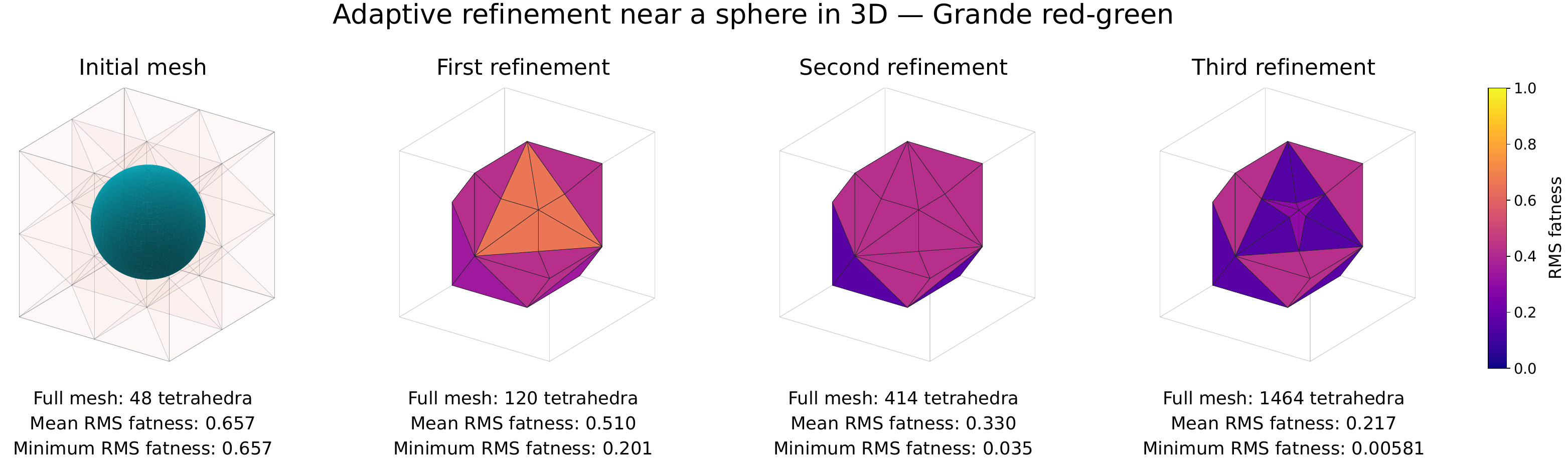}
    \par\bigskip
    \includegraphics[width=1\linewidth]{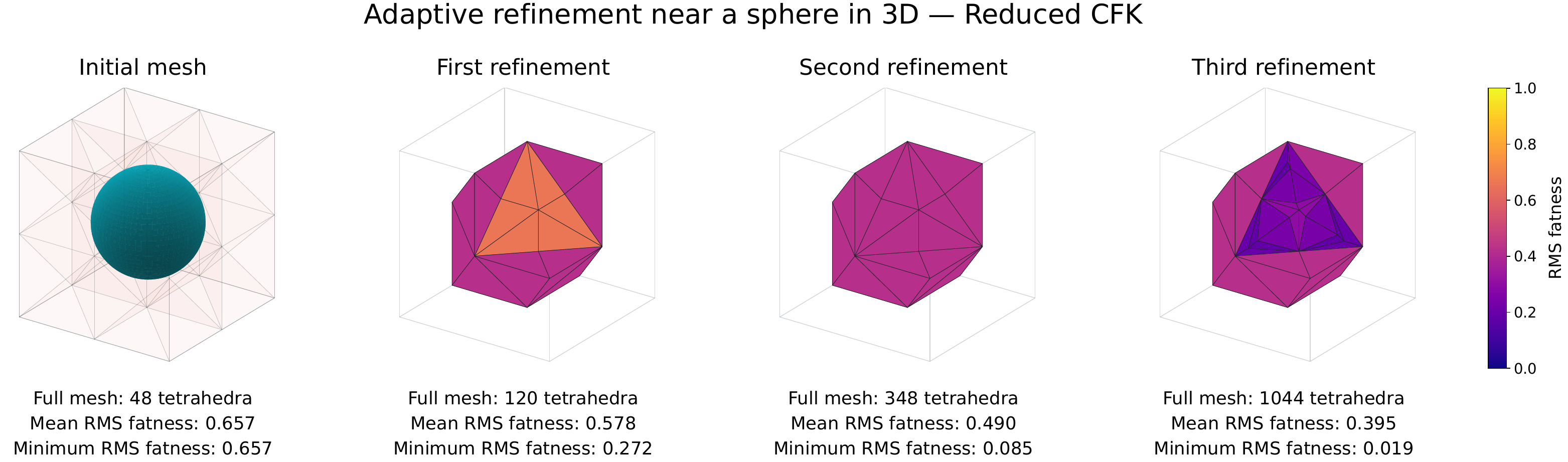}
\end{figure}

\begin{figure}[htbp]
    \ContinuedFloat
    \centering
    \includegraphics[width=1\linewidth]{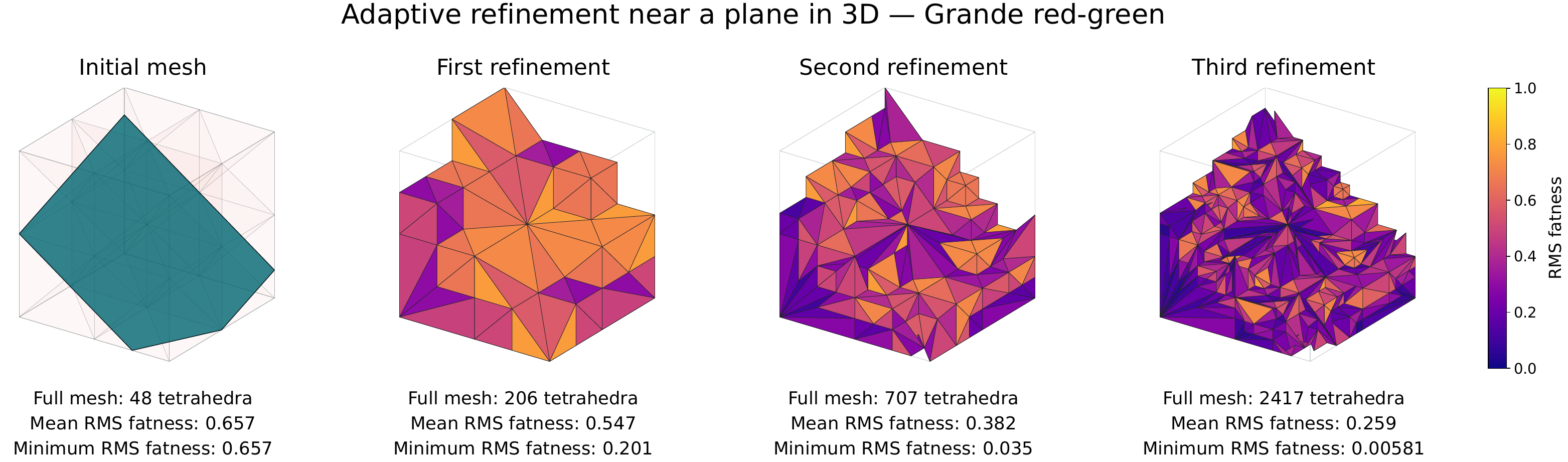}
    \par\bigskip
    \includegraphics[width=1\linewidth]{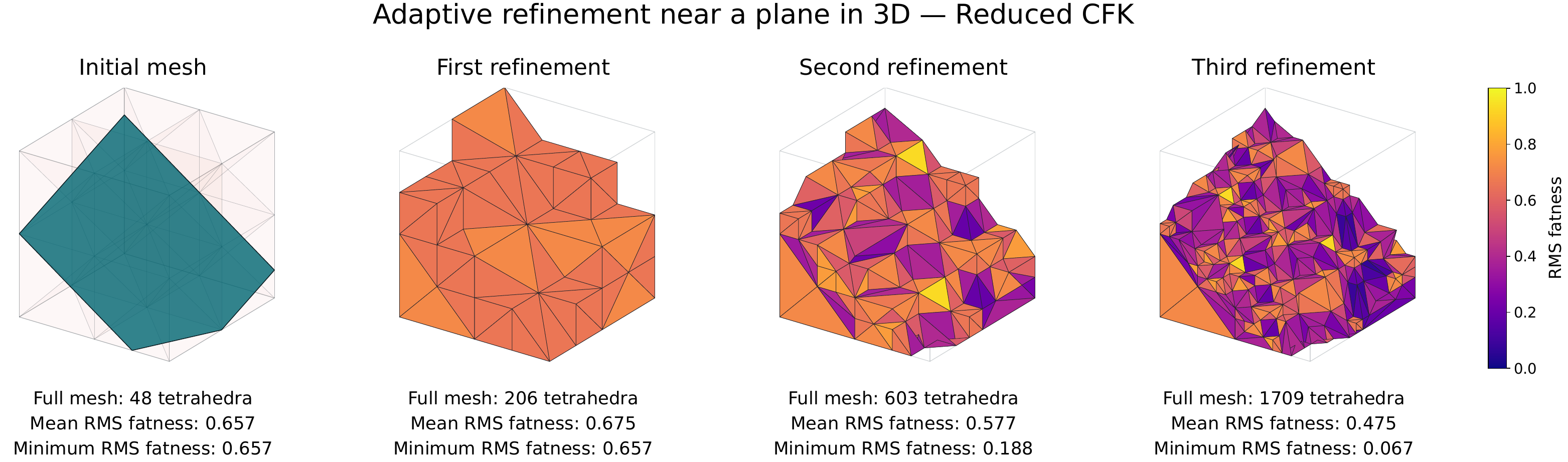}
\end{figure}

\begin{figure}[htbp]
    \ContinuedFloat
    \centering
    \includegraphics[width=1\linewidth]{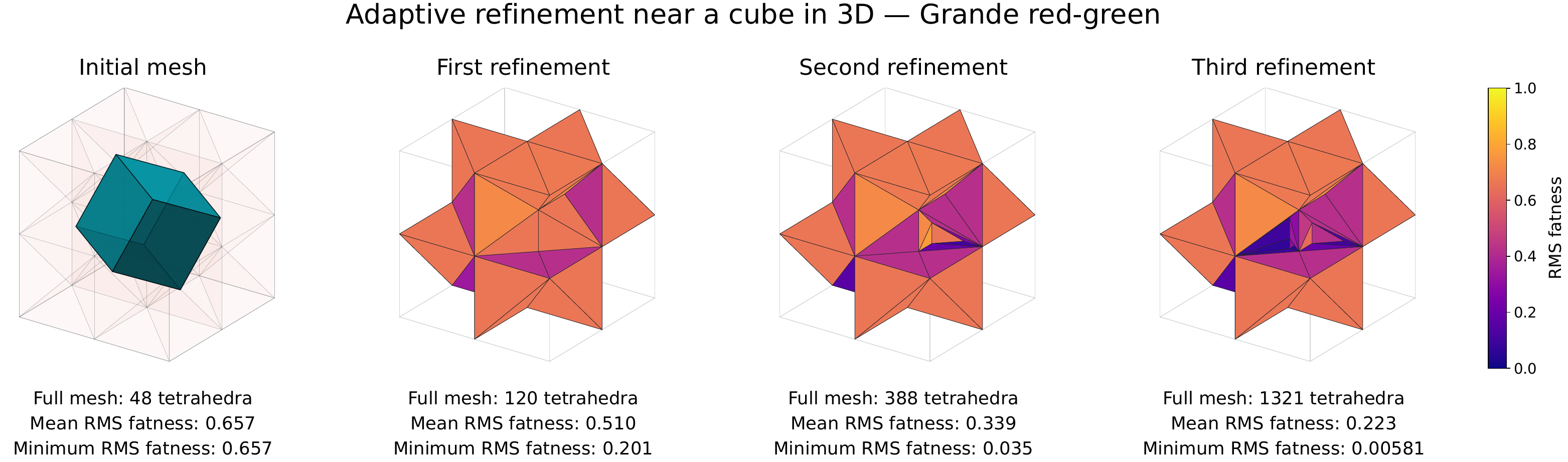}
    \par\bigskip
    \includegraphics[width=1\linewidth]{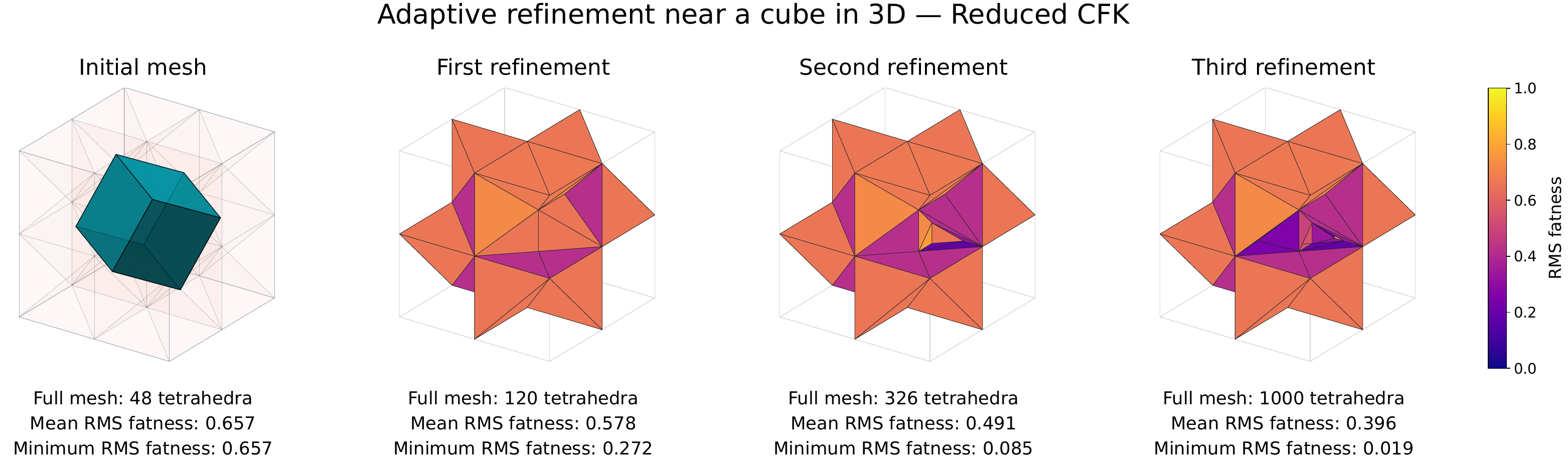}
	\caption{
		The first refinement in dimensions 2 and 3, as in \Cref{fig:experiments_curves}.
        We show the crossing~facets.
		}
    \label{fig:experiments_meshes}
\end{figure}

\FloatBarrier


\bibliography{references}

@article{coxeter1934discrete,
  title={Discrete groups generated by reflections},
  author={Coxeter, H. S. M.},
  journal={Annals of Mathematics},
  volume={35},
  number={3},
  pages={588--621},
  year={1934},
  publisher={JSTOR},
  doi={10.2307/1968753}
}

@article{de1995grobner,
  title={Gr{\"o}bner bases and triangulations of the second hypersimplex},
  author={De Loera, Jes{\'u}s A. and Sturmfels, Bernd and Thomas, Rekha R.},
  journal={Combinatorica},
  volume={15},
  number={3},
  pages={409--424},
  year={1995},
  publisher={Springer},
  doi={10.1007/BF01299745}
}

@inproceedings{edelsbrunner1999edgewise,
    author = {Edelsbrunner, Herbert and Grayson, Daniel R.},
    title = {Edgewise subdivision of a simplex},
    year = {1999},
    isbn = {1581130686},
    publisher = {Association for Computing Machinery},
    address = {New York, NY, USA},
    doi = {10.1145/304893.304897},
    booktitle = {Proceedings of the Fifteenth Annual Symposium on Computational Geometry},
    pages = {24--30},
    numpages = {7},
    location = {Miami Beach, Florida, USA},
    series = {SCG '99}
}

@article{edelsbrunner2000edgewise,
    author  = {Edelsbrunner, Herbert and Grayson, Daniel R.},
    title   = {Edgewise Subdivision of a Simplex},
    journal = {Discrete \& Computational Geometry},
    volume  = {24},
    number  = {4},
    pages   = {707--719},
    year    = {2000},
    doi     = {10.1007/s004540010063}
}

@book{nathan1935modern,
  title={Modern Pure Solid Geometry},
  author={Nathan Altshiller Court},
  year={1935},
  publisher={The MacMillan Company},
  city={New York}
}

@article{LamPostnikov2007, 
    title={Alcoved Polytopes, {I}}, 
    volume={38}, 
    ISSN={1432-0444}, 
    DOI={10.1007/s00454-006-1294-3}, 
    number={3}, 
    journal={Discrete \& Computational Geometry}, 
    publisher={Springer Science and Business Media LLC}, 
    author={Lam, Thomas and Postnikov, Alexander}, 
    year={2007}, 
    pages={453–478} 
}

@article{Grande2018, 
    title={Red–green refinement of simplicial meshes in $d$ dimensions}, 
    volume={88}, 
    ISSN={0025-5718}, 
    DOI={10.1090/mcom/3383}, 
    number={316}, 
    journal={Mathematics of Computation}, 
    publisher={American Mathematical Society (AMS)}, 
    author={Grande, Jörg}, 
    year={2019}, 
    pages={751–782} 
}

@article{Freudenthal1942,
  author  = {Freudenthal, Hans},
  title   = {Simplizialzerlegungen von beschr{\"a}nkter {Flachheit}},
  journal = {Annals of Mathematics},
  volume  = {43},
  number  = {3},
  year    = {1942},
  pages   = {580--582},
  doi     = {10.2307/1968813}
}

@misc{wintraecken2023translationsimplizialzerlegungenvonbeschrankter,
    title={Translation of {"Simplizialzerlegungen von Beschrankter Flachheit'' by Hans Freudenthal, Annals of Mathematics, Second Series, Volume 43, Number 3, July 1942, Pages 580-583}}, 
    author={Mathijs Wintraecken},
    year={2023},
    eprint={2302.11922},
    archivePrefix={arXiv},
    primaryClass={math.CO}
}

@article{Kuhn1960,
    author  = {Kuhn, Harold W.},
    title   = {Some Combinatorial Lemmas in Topology},
    journal = {IBM Journal of Research and Development},
    volume  = {4},
    number  = {5},
    pages   = {518--524},
    year    = {1960},
    doi     = {10.1147/rd.45.0518}
}

@article{LabelleShewchuk2007,
  author = {Labelle, Fran{\c c}ois and Shewchuk, Jonathan Richard},
  title = {Isosurface Stuffing: Fast Tetrahedral Meshes with Good Dihedral Angles},
  journal = {ACM Transactions on Graphics},
  volume = {26},
  number = {3},
  pages = {57:1--57:10},
  year = {2007},
  doi = {10.1145/1239451.1239508}
}

@article{BronsonEtAl2014,
  author = {Bronson, Jonathan R. and Sastry, Shankar P. and Levine, Joshua A. and Whitaker, Ross T.},
  title = {Adaptive and Unstructured Mesh Cleaving},
  journal = {Procedia Engineering},
  volume = {82},
  pages = {266--278},
  year = {2014},
  doi = {10.1016/j.proeng.2014.10.389}
}

@article{CignoniEtAl2004,
  author={Cignoni, P. and De Floriani, L. and Magillo, P. and Puppo, E. and Scopigno, R.},
  journal={IEEE Transactions on Visualization and Computer Graphics}, 
  title={Selective refinement queries for volume visualization of unstructured tetrahedral meshes}, 
  year={2004},
  volume={10},
  number={1},
  pages={29-45},
  doi={10.1109/TVCG.2004.1260756}
}

@article{ShephardEtAl2005,
    title = {Adaptive mesh generation for curved domains},
    journal = {Applied Numerical Mathematics},
    volume = {52},
    number = {2},
    pages = {251-271},
    year = {2005},
    note = {ADAPT '03: Conference on Adaptive Methods for Partial Differential Equations and Large-Scale Computation},
    issn = {0168-9274},
    doi = {10.1016/j.apnum.2004.08.040},
    author = {Mark S. Shephard and Joseph E. Flaherty and Kenneth E. Jansen and Xiangrong Li and Xiaojuan Luo and Nicolas Chevaugeon and Jean-François Remacle and Mark W. Beall and Robert M. O'Bara}
}

@article{dey1999topology,
  author  = {Dey, Tamal K. and Edelsbrunner, Herbert and
             Guha, Sumanta and Nekhayev, Dmitry V.},
  title   = {Topology preserving edge contraction},
  journal = {Publications de l'Institut Math{\'e}matique},
  series  = {Nouvelle S{\'e}rie},
  volume  = {66},
  pages   = {23--45},
  year    = {1999},
  url     = {https://ftp.gwdg.de/pub/EMIS/journals/PIMB/080/3.html}
}

@incollection{RuprechtMuller1998,
  author    = {Ruprecht, Detlef and M{\"u}ller, Heinrich},
  title     = {A Scheme for Edge-based Adaptive Tetrahedron Subdivision},
  booktitle = {Mathematical Visualization: Algorithms, Applications and Numerics},
  editor    = {Hege, Hans-Christian and Polthier, Konrad},
  publisher = {Springer},
  address   = {Berlin, Heidelberg},
  pages     = {61--70},
  year      = {1998},
  doi       = {10.1007/978-3-662-03567-2_5}
}

@article{PebayThompson2005,
  author  = {P{\'e}bay, Philippe P. and Thompson, David C.},
  title   = {Communication-Free Streaming Mesh Refinement},
  journal = {Journal of Computing and Information Science in Engineering},
  volume  = {5},
  number  = {4},
  pages   = {309--316},
  year    = {2005},
  doi     = {10.1115/1.2052806}
}

@article{RodriguezNavazoVinacua2007,
  author  = {Rodr{\'i}guez, Lyudmila and Navazo, Isabel and Vinacua, {\`A}lvar},
  title   = {Data-driven Tetrahedral Mesh Subdivision},
  journal = {Computer Graphics Forum},
  volume  = {26},
  number  = {4},
  pages   = {783--793},
  year    = {2007},
  doi     = {10.1111/j.1467-8659.2007.01033.x}
}

@article{Bey1995,
  author  = {Bey, J{\"u}rgen},
  title   = {Tetrahedral Grid Refinement},
  journal = {Computing},
  volume  = {55},
  number  = {4},
  pages   = {355--378},
  year    = {1995},
  doi     = {10.1007/BF02238487}
}

@article{AttaliLieutierSalinas2012,
  author  = {Attali, Dominique and Lieutier, Andr{\'e} and Salinas, David},
  title   = {Efficient Data Structure for Representing and Simplifying Simplicial Complexes in High Dimensions},
  journal = {International Journal of Computational Geometry \& Applications},
  volume  = {22},
  number  = {4},
  pages   = {279--303},
  year    = {2012},
  doi     = {10.1142/S0218195912600060}
}

@article{Nevo2007,
  author  = {Nevo, Eran},
  title   = {Higher Minors and {van Kampen}'s Obstruction},
  journal = {Mathematica Scandinavica},
  volume  = {101},
  number  = {2},
  pages   = {161--176},
  year    = {2007},
  doi     = {10.7146/math.scand.a-15037}
}

@article{Lipman2014,
    author  = {Lipman, Yaron},
    title   = {Bijective Mappings of Meshes with Boundary and the Degree in Mesh Processing},
    journal = {SIAM Journal on Imaging Sciences},
    volume  = {7},
    number  = {2},
    pages   = {1263--1283},
    year    = {2014},
    doi     = {10.1137/130939754}
}

@article{BronsonLevineWhitaker2014,
  author  = {Bronson, Jonathan and Levine, Joshua A. and Whitaker, Ross},
  title   = {Lattice Cleaving: A Multimaterial Tetrahedral Meshing Algorithm with Guarantees},
  journal = {IEEE Transactions on Visualization and Computer Graphics},
  volume  = {20},
  number  = {2},
  pages   = {223--237},
  year    = {2014},
  doi     = {10.1109/TVCG.2013.115}
}

@article{BoissonnatKachanovichWintraecken2023,
  author  = {Boissonnat, Jean-Daniel and Kachanovich, Siargey and Wintraecken, Mathijs},
  title   = {Tracing Isomanifolds in {$\mathbb{R}^d$} in Time Polynomial in {$d$} using {Coxeter--Freudenthal--Kuhn} Triangulations},
  journal = {SIAM Journal on Computing},
  volume  = {52},
  number  = {2},
  pages   = {452--486},
  year    = {2023},
  doi     = {10.1137/21M1412918}
}

@techreport{ThompsonEtAl2004,
    author      = {Thompson, David C. and Crawford, Richard H. and Khardekar, Rahul Vinay and P{\'e}bay, Philippe P.},
    title       = {Visualization of Higher Order Finite Elements},
    institution = {Sandia National Laboratories},
    number      = {SAND2004-1617},
    year        = {2004},
    month       = apr,
    doi         = {10.2172/919127},
    url         = {https://www.osti.gov/servlets/purl/919127}
}

@article{ThompsonPebay2006,
    author  = {Thompson, David C. and P{\'e}bay, Philippe P.},
    title   = {Embarrassingly Parallel Mesh Refinement by Edge Subdivision},
    journal = {Engineering with Computers},
    volume  = {22},
    number  = {2},
    pages   = {75--93},
    year    = {2006},
    doi     = {10.1007/s00366-006-0020-3}
}

@inproceedings{BoissonnatKachanovichWintraecken2021,
    author    = {Boissonnat, Jean-Daniel and Kachanovich, Siargey and Wintraecken, Mathijs},
    title     = {Tracing Isomanifolds in {$\mathbb{R}^d$} in Time Polynomial in {$d$} Using {Coxeter--Freudenthal--Kuhn} Triangulations},
    booktitle = {37th International Symposium on Computational Geometry ({SoCG} 2021)},
    series    = {Leibniz International Proceedings in Informatics ({LIPIcs})},
    volume    = {189},
    pages     = {17:1--17:16},
    year      = {2021},
    publisher = {Schloss Dagstuhl -- Leibniz-Zentrum f{\"u}r Informatik},
    doi       = {10.4230/LIPIcs.SoCG.2021.17}
}

@article{Zaslavsky2013,
  author  = {Zaslavsky, Thomas},
  title   = {Signed Graphs and Geometry},
  journal = {Journal of Combinatorics, Information and System Sciences},
  volume  = {37},
  number  = {2--4},
  pages   = {95--143},
  year    = {2012},
  url     = {https://arxiv.org/abs/1303.2770}
}

@article{KorotovKrizekKucera2022,
    author  = {Korotov, Sergey and K{\v r}{\'i}{\v z}ek, Michal
             and Ku{\v c}era, V{\'a}clav},
    title   = {On degenerating finite element tetrahedral partitions},
    journal = {Numerische Mathematik},
    volume  = {152},
    pages   = {307--329},
    year    = {2022},
    doi     = {10.1007/s00211-022-01317-9}
}

@inproceedings{VegterYap1991,
    author    = {Gert Vegter and Chee K. Yap},
    title     = {Minimal circumscribing simplices},
    booktitle = {Proceedings of the 3rd Canadian Conference
               on Computational Geometry},
    pages     = {58--61},
    year      = {1991},
    url       = {https://cccg.ca/proceedings/1991/paper15.pdf}
}

@article{KaiblingerSpangl2020,
    author  = {Norbert Kaiblinger and Bernhard Spangl},
    title   = {An inequality for the analysis of variance},
    journal = {Mathematical Inequalities \& Applications},
    volume  = {23},
    number  = {3},
    pages   = {961--969},
    year    = {2020},
    doi     = {10.7153/mia-2020-23-74}
}

@article{ASPVALL1979121,
    title = {A linear-time algorithm for testing the truth of certain quantified boolean formulas},
    journal = {Information Processing Letters},
    volume = {8},
    number = {3},
    pages = {121-123},
    year = {1979},
    issn = {0020-0190},
    doi = {10.1016/0020-0190(79)90002-4},
    author = {Bengt Aspvall and Michael F. Plass and Robert Endre Tarjan}
}

@article{DobkinEtAl1990,
    author  = {Dobkin, David P. and Wilks, Allan R. and Levy, Silvio V. F. and Thurston, William P.},
    title   = {Contour Tracing by Piecewise Linear Approximations},
    journal = {ACM Transactions on Graphics},
    year    = {1990},
    volume  = {9},
    number  = {4},
    pages   = {389--423},
    doi     = {10.1145/88560.88575}
}

@article{Min2003,
    author  = {Min, Chohong},
    title   = {Simplicial isosurfacing in arbitrary dimension and codimension},
    journal = {Journal of Computational Physics},
    year    = {2003},
    volume  = {190},
    number  = {1},
    pages   = {295--310},
    doi     = {10.1016/S0021-9991(03)00275-4}
}

@manual{ortools,
	title  = {{OR-Tools}},
	author = {Laurent Perron and Vincent Furnon},
	organization = {Google},
	year   = {2025},
	month  = feb,
	note   = {Version 9.12},
	url    = {https://developers.google.com/optimization/}
}

@manual{cpsatlp,
	title  = {{CP-SAT}},
	author = {Laurent Perron and Frédéric Didier},
	organization = {Google},
	year   = {2025},
	month  = feb,
	note   = {Version 9.12},
	url    = {https://developers.google.com/optimization/cp/cp_solver/}
}

\section*{AI statement}

Google Gemini was used to search for references.
Moreover, ChatGPT~6 (Chat mode and Codex) was used to assist with the writing (grammar checks and rephrasing), mathematics (proof checking, literature exploration, and suggestions for arguments), and implementation.

\appendix

\section{Additional results}
\label{sec:additional_results}

We collect additional results on the CFK decomposition and its use in refinement.
In \Cref{subsec:additional_cfk}, we give further observations on the full CFK subdivision.
In \Cref{subsec:predetermined_strategies}, we describe explicit contraction data $c$ for certain classes of marked edges $\MM$ arising in~applications.

\subsection{Additional comments on CFK subdivision}
\label{subsec:additional_cfk}

\subparagraph{Flag-complex property (\Cref{subsec:thrackles}).}

The characterization of faces as thrackles in \Cref{lem:correspondence_facets_thrackles} implies that $\CFK_\prec(\Delta)$ is a \emph{flag complex}: a set of vertices forms a simplex if and only if every pair of distinct vertices forms an edge.
Equivalently, its faces are the cliques of its $1$-skeleton.
Thus, the CFK subdivision is completely determined by its $1$-skeleton.
This property was already known to Freudenthal \cite[Section~4]{Freudenthal1942}; see \cite{wintraecken2023translationsimplizialzerlegungenvonbeschrankter} for an English translation.

We point out that the edges of $\CFK_\prec(\Delta)$ admit a simple description in terms of indices.
Two distinct vertices $v_{ij}$ and $v_{k\ell}$, with $v_i\preceq v_j$ and $v_k\preceq v_\ell$, span an edge when the corresponding edges $ij$ and $k\ell$ of $\GG_\prec(\Delta)$ form a thrackle.
Equivalently, the pairs are~\emph{interleaved}:%
\begin{equation}
    \label{eq:interleaved}
    v_i\preceq v_k\preceq v_j\preceq v_\ell
    \qquad\text{or}\qquad
    v_k\preceq v_i\preceq v_\ell\preceq v_j.
\end{equation}

\subparagraph{Similarity classes under iterated CFK subdivision (\Cref{subsec:element_quality}).}

We mention another property of CFK.
Recall that two simplices $\sigma_1$ and $\sigma_2$ belong to the same \emph{similarity class} if one is obtained from the other by a translation, an orthogonal transformation, and a uniform scaling.
In particular, similar simplices have the same angles and proportional~edge~lengths.

A classical result bounds the number of similarity classes generated by iterated CFK subdivision, provided that the vertex orders are inherited consistently.
More precisely, at each refinement step, we order the new vertices $v_{ij}$ lexicographically by their endpoints $(v_i,v_j)$, written with $v_i\preceq v_j$ and compared using the parent order $\prec$.
In particular, for a facet $\sigma=[v_{i_0j_0},v_{i_1j_1},\dots,v_{i_dj_d}]$ written as in \Cref{eq:facets}, the inherited order $\prec_\sigma$ on $\sigma$ is
\[
    v_{i_0j_0}\prec_\sigma v_{i_1j_1}\prec_\sigma\cdots\prec_\sigma v_{i_dj_d}.
\]

With this convention, the Congruence Lemma of~\cite{edelsbrunner2000edgewise} implies that at most $d!/2$ similarity classes occur across all refinement levels.
Consequently, for a fixed initial simplex $\Delta$, any measure of shape remains bounded away from zero throughout the refinement process.

The inherited order above is essential to this result.
If new vertex orders are chosen at each step, infinitely many similarity classes can arise, already for $d=3$~\cite[Corollary~3.2]{KorotovKrizekKucera2022}.

\subparagraph{Fatness of CFK simplices (\Cref{subsec:element_quality}).}

We compute the RMS fatness of the facets $\sigma$ of $\CFK_\prec(\Delta)$.
If $\sigma$ is a corner facet, it is homothetic to $\Delta$, so $f_{\mathrm{rms}}(\sigma)=f_{\mathrm{rms}}(\Delta)$.
For the inner facets, we must also compute the lengths of diagonals joining the midpoints of edges of $\Delta$.
For distinct indices $i,j,p,q$, the standard identity for skew quadrilaterals  \cite[Theorem~143]{nathan1935modern}~gives
\[
    \|v_{ij}-v_{pq}\|
    = \frac12\sqrt{
        \ell_{ip}^2(\Delta)+\ell_{iq}^2(\Delta)
        +\ell_{jp}^2(\Delta)+\ell_{jq}^2(\Delta)
        -\ell_{ij}^2(\Delta)-\ell_{pq}^2(\Delta).
    }
\]
In addition, all other edges of $\sigma$ have half the length of an edge of $\Delta$.
Together with $\mathrm{vol}(\sigma)=2^{-d}\mathrm{vol}(\Delta)$, these lengths determine $f_{\mathrm{rms}}(\sigma)$ (defined in \Cref{eq:rms_fatness}).

\subsection{Predetermined contraction strategies}
\label{subsec:predetermined_strategies}

The choice of marked edges $\MM$ (see \Cref{subsec:marked_edges_fixed_order}) is guided by the refinement problem at hand.
In certain cases, compatible contraction data can be built directly, without using the optimization of \Cref{subsec:marked_edges_full_domain}.
We describe here three such strategies, feasible in arbitrary dimension.
Although compatible contraction data are guaranteed to exist in these cases, optimization remains useful for improving the quality of the subdivision, as we do in~\Cref{sec:experiments}.

\subparagraph{Isomanifolds.}

A natural marking arises when refining a mesh near an isomanifold, i.e., the zero set of a regular function.
Let $K$ be a simplicial complex and let $\phi\colon |K|\to\mathbb{R}$ be a piecewise affine function that does not vanish on vertices.
It partitions the vertex set into
\[
    V^-=\{v\in V(K)\mid \phi(v)<0\},
    \qquad
    V^+=\{v\in V(K)\mid \phi(v)>0\}.
\]
We mark the edges intersecting $\phi^{-1}(\{0\})$, i.e., the edges changing sign:
\begin{equation}
    \label{eq:isomanifold_marked_edges}
    \MM = \{ vw \in K \text{ edge} \mid \phi(v)\phi(w) < 0 \}.
\end{equation}

\begin{lemma}[Proof p.~\pageref{proof:bicoloring_block_order}]
    \label{lem:bicoloring_block_order}
    For a simplex $K=\Delta$ and a cyclic order $\prec$, the marked edges $\MM$ admit compatible contraction data if and only if $V^-$ and $V^+$ form consecutive blocks~in~$\prec$.
\end{lemma}

Thus, on the full complex $K$, we can choose any \emph{global} order of the vertices that places $V^-$ before $V^+$.
The lemma ensures that there exists a CFK subdivision compatible with $\MM$.
Explicitly, one can choose to contract every unmarked midpoint to its~earlier~endpoint:
\begin{equation}
    \label{eq:bicoloring_block_order}
    c(v_{ij})=
    \begin{cases}
        v_{ij}               &\text{if } \phi(v_i)\phi(v_j)<0,\\
        \min_\prec\{v_i,v_j\} &\text{if } \phi(v_i)\phi(v_j)>0.
    \end{cases}
\end{equation}

In this case, the resulting subdivision coincides with Grande's placing triangulation \cite{Grande2018}.

\begin{proposition}[Proof p.~\pageref{proof:isomanifold_grande}]
    \label{prop:isomanifold_grande}
    The reduced CFK subdivision of $K$ obtained via \Cref{eq:bicoloring_block_order} coincides with Grande's placing triangulation for the same vertex order and marked~edges.
\end{proposition}

\subparagraph{Blue strategy.}

Now, we suppose that we are given a set of marked \emph{vertices} $\NN\subset V(K)$.
In the blue strategy, we choose to mark every edge incident to a marked vertex:
\begin{equation}
    \label{eq:blue_marked_edges}
    \MM = \{ vw \in K \text{ edge} \mid v\in \NN\text{ or }w\in \NN \}.
\end{equation}

\begin{proposition}[Proof p.~\pageref{proof:blue_strategy}]
    \label{prop:blue_strategy}
    There exists a conforming reduced CFK subdivision compatible with $\MM$.
    One such subdivision is obtained from a global order $\prec$ of the vertices of~$K$.    
\end{proposition}

We point out that this strategy is motivated by \emph{simplicial approximation}, a technique that allows one to construct simplicial equivalents of continuous maps $f\colon |K|\to |L|$ between simplicial complexes.
During the process, the domain $K$ is refined around selected vertices.

The resulting subdivisions in dimension $3$ and $4$ are tabulated in \Cref{tab:decomp_blue_d3,tab:decomp_blue_d4}.

\subparagraph{Orange strategy.}

Last, we consider refining the edges \emph{avoiding} the marked vertices $\NN$:
\[
    \MM = \{ vw \in K \text{ edge} \mid v\notin \NN\text{ and }w\notin \NN \}.
\]

\begin{proposition}[Proof p.~\pageref{proof:orange_strategy}]
    \label{prop:orange_strategy}
    For every global order $\prec$ of the vertices of $K$, there exist contraction data compatible with $\MM$.
    These choices yield a conforming subdivision.
\end{proposition}

This strategy is useful when the refinement must preserve a prescribed boundary or interface.
Choosing $\NN$ as the vertices of a subcomplex $L\subset K$ protects it, i.e., it is~left~unchanged.

We tabulate the resulting subdivisions in dimensions $3$ and $4$ in \Cref{tab:decomp_orange_d3,tab:decomp_orange_d4}, respectively.

\section{Proofs}
\label{sec:proofs}

\subsection{Proofs for \texorpdfstring{\Cref*{sec:preliminaries}}{Section \ref*{sec:preliminaries}}}

\begin{proof}[Proof of \Cref{lem:characterization_affinely_independent_sets}]
    \phantomsection
    \label{proof:characterization_affinely_independent_sets}

    We adapt the argument of \cite[Lemma 2.4]{de1995grobner} for graphs with loops.
    First, write the elements of $S$ as $S=\{w_0,\dots,w_k\}$, where
    \[
        w_a=v_{i_a j_a} = (v_{i_a}+v_{j_a})/2.
    \]
    Let $B$ be the matrix of barycentric coordinates of $S$ with respect to $v_0,\dots,v_d$:
    \begin{equation}
        \label{eq:matrix_barycentric_coordinates}
        B = 
        \setlength{\arraycolsep}{2pt}
        \begin{pNiceArray}{cccc}[first-row,first-col]
            &
            w_0
            & w_1
            & \cdots
            & w_k
            \\
            \begin{array}{c}
            v_0\\
            v_1\\
            \vdots\\
            v_d
            \end{array}
            &
            \begin{array}{c}\rule{0.4pt}{5em}\end{array}
            &
            \begin{array}{c}\rule{0.4pt}{5em}\end{array}
            &
            \cdots
            &
            \begin{array}{c}\rule{0.4pt}{5em}\end{array}
        \end{pNiceArray}.
    \end{equation}
    Its entries are 0, $1/2$, or 1 (for loops).
    Moreover, define
    \[
        M = 2 B.
    \]
    It is the incidence matrix of the graph $\GG_\prec(S)$: $w_a$ corresponds to the column $v_{i_a}+v_{j_a}$ when $i_a\neq j_a$, and the column $2v_{i_a}$ otherwise.
    In particular, $w_0,\dots,w_k$ are affinely independent if and only if $M$ has full column rank, i.e., $\operatorname{rank} M = k+1$.

    Next, we use the rank formula in \cite[Theorem~3.6]{Zaslavsky2013}:
    \[
        \operatorname{rank} M = d+1 - b(S)
    \]
    where $b(S)$ is the number of connected components of $\GG_\prec(S)$ that are bipartite.
    After potentially permuting rows and columns, $M$ splits into blocks corresponding to the components $C_1,\dots,C_\ell$.
    Consider a component $C_i$ with $n_i$ vertices and $m_i$ edges, and denote its incidence matrix by $M_i$ (it has shape $n_i\times m_i$).
    Since $C_i$ is connected, the rank formula reads
    \[
        \operatorname{rank} M_i =
        \begin{cases}
            n_i-1 & \text{if $C_i$ is bipartite},\\
            n_i   & \text{otherwise}.
        \end{cases}
    \]

    Suppose first that $C_i$ is bipartite.
    Since it is connected and contains a cycle, it satisfies $m_i \geq n_i-1$.
    The rank formula then reads
    \[
        \operatorname{rank}M_i=n_i-1\leq m_i.
    \]
    Hence $M_i$ has full column rank if and only if $m_i=n_i-1$, i.e., when $C_i$ is a tree.

    Next, suppose that $C_i$ is not bipartite.
    Equivalently, it contains an odd cycle.
    Since it is connected, we get that $m_i\geq n_i$. 
    The rank formula now gives
    \[
        \operatorname{rank}M_i=n_i\leq m_i.
    \]
    Hence $M_i$ has full column rank if and only if $m_i=n_i$, i.e., when $C_i$ has exactly~one~cycle.

    In conclusion, $M$ has full column rank if and only if every connected component $C_i$ is a tree or has exactly one cycle, which is odd.
    This is the statement of the lemma.
\end{proof}

\subsection{Proofs for \texorpdfstring{\Cref*{sec:reduced_cfk}}{Section \ref*{sec:reduced_cfk}}}

\begin{proof}[Proof of \Cref{lem:deformation}]
    \phantomsection
    \label{proof:deformation}

    We prove the three statements successively.
    We use the same notation for the vertex map $c\colon\widetilde{V}\to\widetilde{V}$ and its affine extension $c\colon|\Delta|\to|\Delta|$ on each simplex.

    \proofsubparagraph{$c_t$ is a homeomorphism.}

    Fix $t\in[0,1)$ and consider the piecewise-affine map $c_t\colon|\Delta|\to|\Delta|$.
    We show that it is a homeomorphism via Lipman's criterion~\cite[Theorem~1]{Lipman2014}.
    It requires that $c_t$ be nondegenerate, orientation preserving, and bijective on its boundary.

    \begin{claim}
        \label{claim:proof_deformation_nondegenerate}
        For every facet $\sigma$ of $\CFK_\prec(\Delta)$, the affine map $c_t|_\sigma\colon|\sigma|\to|\sigma|$ is nondegenerate and orientation~preserving.
    \end{claim}

    \begin{claimproof}
        Let $B_\sigma^t\in\mathbb{R}^{(d+1)\times (d+1)}$ be the matrix of barycentric coordinates of the vertices of $c_t(\sigma)$, as in the proof of \Cref{lem:characterization_affinely_independent_sets} (more precisely, as in \Cref{eq:matrix_barycentric_coordinates}).
        A column corresponding to an original vertex $c_t(v_{ii})=v_{ii}$ has only one nonzero entry, which is 1.
        For a midpoint $c_t(v_{ij})$ with $i\neq j$, the corresponding column has the form
        \[
            \begin{pNiceArray}{c}[first-row,first-col]
                & c_t(v_{ij}) \\
                \vdots~ & 0 \\
                    v_i & \alpha_{ij}(t) \\
                \vdots~ & 0 \\
                    v_j & \beta_{ij}(t) \\
                \vdots~ & 0
            \end{pNiceArray}
        \]
        where both coefficients $\alpha_{ij}(t),\beta_{ij}(t)$ are at least $(1-t)/2$.

        Moreover, $\det B_\sigma^t \neq 0$.
        To see this, recall from \Cref{lem:thrackles_facets} that the graph $\GG_\prec(\sigma)$ is either a star (corner facet) or an odd cycle with the remaining vertices attached (inner facet).
        As in the proof of \Cref{lem:reduced_CFK_volume}, we first expand the determinant along the rows of each leaf vertex.
        This preserves the determinant up to a nonzero factor.
        Either a vertex remains, or an odd cycle.
        In both cases, we obtain a nonzero determinant.

        Last, $\det B_\sigma^t \neq 0$ and continuity of $t\mapsto \det B_\sigma^t$ yields
        \[
            \frac{\det B_\sigma^t}{\det B_\sigma^0}>0.
        \]
        This is the Jacobian determinant of $c_t|_\sigma$.
        We deduce the claim.
    \end{claimproof}    

    We now prove that the map $c_t\colon|\Delta|\to|\Delta|$ is a homeomorphism.
    We prove the statement by induction.
    The case $d=0$ is obvious.
    Next, assume that the result holds in all dimensions smaller than $d$.
    In particular, it holds on all codimension-1 faces $\tau$ of $\Delta$.
    In other words,~each 
    \[
        c_t|_{\tau}\colon|\tau|\to|\tau|
    \]
    is a homeomorphism.
    We deduce that $c_t|_{\partial\Delta}\colon|\partial\Delta|\to|\partial\Delta|$ is surjective.

    To continue, we prove injectivity.
    Let $x,x'\in\partial\Delta$ satisfy $c_t(x)=c_t(x')=y$.
    Take faces $\tau,\tau'$  of $\Delta$ containing $x,x'$, respectively.
    Since $c_t(|\tau|)=|\tau|$ and $c_t(|\tau'|)=|\tau'|$, we get that
    \[
        y \in |\tau\cap \tau'|.
    \]
    Thus, there exists $z\in|\tau\cap \tau'|$ such that $c_t(z)=y$.
    By injectivity of $c_t|_\tau$, we get $z=x$.
    Similarly, injectivity of $c_t|_{\tau'}$ gives $z=x'$.
    We deduce that $x=x'$ and that $c_t|_{\partial\Delta}$ is injective.

    We have shown that $c_t|_{\partial\Delta}\colon|\partial\Delta|\to|\partial\Delta|$ is bijective.
    Moreover, by \Cref{claim:proof_deformation_nondegenerate},  $c_t\colon|\Delta|\to|\Delta|$ is nondegenerate and orientation~preserving.
    Thus, $c_t$ is a bijection by \cite[Theorem~1]{Lipman2014}.
    Since $|\Delta|$ is compact and Hausdorff, this continuous bijection is a homeomorphism.
    
    \proofsubparagraph{$c$ is surjective.}

    We have shown that all the maps $c_t\colon |\Delta| \to |\Delta|$, $t\in[0,1)$, are surjective.
    Moreover, they converge uniformly to $c$ as $t\to1$.
    We deduce that $c$ is surjective too.

    \proofsubparagraph{The fibers of $c$ are connected.}

    By contradiction, suppose that $c^{-1}(\{y\})$ is disconnected for some $y\in|\Delta|$.
    Cover it with two disjoint open sets $U,V\subset |\Delta|$ such that
    \[
        U \cap c^{-1}(\{y\}) \neq \emptyset
        \qquad\text{and}\qquad
        V \cap c^{-1}(\{y\}) \neq \emptyset.
    \]
    Next, consider the set
    \[
        K=|\Delta|\setminus(U\cup V)
    \]
    It is compact and contains no preimage of $y$.
    Thus, for $\epsilon$ small enough, we have
    \[
        K \cap c^{-1}(B(y,2\epsilon)) = \emptyset,
    \]
    In other words, every $z\in K$ satisfies
    \[
        \|c(z)-y\| \geq 2\epsilon.
    \]
    On the other hand, the uniform convergence $c_t\to c$ ensures that
    \[
        \sup_{z\in|\Delta|}\|c_t(z)-c(z)\|<\epsilon
    \]
    for $t$ sufficiently close to $1$.
    It follows that
    \begin{equation}
        \label{eq:proof_connected_fibers}
        c_t^{-1}(B(y,\epsilon))\subset U\cup V.
    \end{equation}
    Indeed, we have $c_t^{-1}(B(y,\epsilon))\subset|\Delta|$, $|\Delta| = K \sqcup (U\cup V)$, and every $z\in K$ satisfies
    \[
        \|c_t(z)-y\| 
        \geq \|c(z)-y\|-\|c_t(z)-c(z)\| 
        > 2\epsilon-\epsilon
        =\epsilon
    \]
    by the triangle inequality.
    We deduce from \Cref{eq:proof_connected_fibers} that $c_t^{-1}(B(y,\epsilon))$ is disconnected (it is included in two disjoint open sets, and intersects both of them).
    
    However, $c_t^{-1}(B(y,\epsilon))$ is connected, since $B(y,\epsilon)$ is connected and $c_t$ is a homeomorphism.
    This is a contradiction.
    We deduce that $c^{-1}(y)$ is connected.
\end{proof}

\begin{proof}[Proof of \Cref{th:admissibility_affine_criterion}]
    \phantomsection
    \label{proof:admissibility_affine_criterion}

    Suppose \ref{hyp:1} holds: for every facet $\sigma$ of $\CFK_\prec(\Delta)$, the (distinct) vertices of $c(\sigma)$ are affinely independent.
    We must prove \ref{hyp:2}.
    First, we show that points $x\in|\Delta|$ have well-defined barycentric coordinates with respect to $\CFK_\prec(\Delta,c)$.
    
    \begin{claim}
        \label{claim:proof_admissibility_affine_criterion}
        Let $x\in|\Delta|$.
        For each original facet $\sigma\in \CFK_\prec(\Delta)$ such that $x\in c(|\sigma|)$, consider the barycentric coordinates of $x$ in $c(\sigma)$ (which are uniquely defined by \ref{hyp:1}), and let $S_\sigma(x)\subset c(\sigma)$ be the vertices with positive coefficients.
        Then $S_\sigma(x)$ does not depend on $\sigma$.
    \end{claim}

    \begin{claimproof}    
        First, consider two facets $\sigma,\sigma'\in \CFK_\prec(\Delta)$ satisfying
        \[
            |\sigma| \cap |\sigma'| \cap c^{-1}(\{x\}) \neq \emptyset.
        \]
        In particular, we have
        \[
            x \in |c(\sigma\cap\sigma')|.
        \]
        This implies that $S_\sigma(x)=S_{\sigma'}(x)$ (by uniqueness of barycentric coordinates in a given~simplex).

        Next, for $\sigma,\sigma'\in \CFK_\prec(\Delta)$ intersecting $c^{-1}(\{x\})$, we show that there exists a~sequence
        \begin{equation}
            \label{eq:proof_admissibility_affine_criterion}
            \sigma_1\! =\! \sigma, \quad \sigma_2, \quad \sigma_3, \quad \dots, \quad \sigma_k\! =\! \sigma'
        \end{equation}
        such that, for all $1\leq i < k$,
        \[
            |\sigma_i| \cap |\sigma_{i+1}| \cap c^{-1}(\{x\}) \neq \emptyset
        \]
        By the argument above used $k-1$ times, this will imply that $S_\sigma(x)=S_{\sigma'}(x)$.

        By \Cref{lem:deformation}, the fiber $c^{-1}(\{x\})$ is connected.
        Moreover, it is covered by the convex~sets
        \[
            |\tau| \cap c^{-1}(\{x\})
            \text{ for all facets } \tau\in \CFK_\prec(\Delta).
        \]
        Therefore, the intersection graph of the nonempty sets $|\tau| \cap c^{-1}(\{x\})$ is connected.

        We deduce that the sequence in \Cref{eq:proof_admissibility_affine_criterion} exists.
        The claim follows.
    \end{claimproof}    

    Now let $\tau,\tau'\in\CFK_\prec(\Delta)$ be arbitrary simplices, and let
    \[
        x\in |c(\tau)| \cap |c(\tau')|.
    \]
    Choose facets $\sigma\supset\tau$ and $\sigma'\supset\tau'$, and let
    \[
        S(x) = S_\sigma(x) = S_{\sigma'}(x)
    \]
    be the vertices of $c(\sigma)\cap c(\sigma')$ with positive barycentric coordinates given by \Cref{claim:proof_admissibility_affine_criterion}.
    Uniqueness of barycentric coordinates implies that $S(x)\subset c(\tau)$ and $S(x)\subset c(\tau')$.
    We~deduce~that
    \[
        x\in |S(x)| \subset |c(\tau)\cap c(\tau')|.
    \]
    The reverse inclusion is immediate.
    We deduce \ref{hyp:2}, and therefore that $c$ is admissible.
\end{proof}

\begin{proof}[Proof of \Cref{lem:reduced_CFK_volume}]
    \phantomsection
    \label{proof:reduced_CFK_volume}

    Let us write the vertices of $\sigma$ as $\sigma=[w_0,\dots,w_d]$, where $w_a=v_{i_a j_a}$.
    As in the proof of \Cref{lem:characterization_affinely_independent_sets}, let $B$ be the matrix whose columns are the barycentric coordinates of $w_0,\dots,w_d$ with respect to $\Delta$ (see \Cref{eq:matrix_barycentric_coordinates}).
    The classical determinant formula for the volume (see for instance \cite[Property~BC1]{VegterYap1991}) reads
    \[
        \frac{\operatorname{vol}(\sigma)}{\operatorname{vol}(\Delta)}
        =|\det B|.
    \]
    Besides, since every vertex $w_a=v_{i_a j_a}$ has barycentric coordinates $v_{i_a}/2+ v_{j_a}/2$, we have
    \[
        B = \frac{1}{2}M
    \]
    where $M$ is the incidence matrix of the graph $\GG_\prec(\sigma)$.
    We deduce that
    \begin{equation}
        \label{eq:proof_reduced_CFK_volume}
        \frac{\operatorname{vol}(\sigma)}{\operatorname{vol}(\Delta)}
        =2^{-d-1}|\det M|.
    \end{equation}

    Next, we adapt the argument of \cite[Lemma~2.4]{de1995grobner} to graphs with loops.
    Since $w_0,\dots,w_d$ are affinely independent, \Cref{lem:characterization_affinely_independent_sets} ensures that every connected component of $\GG_\prec(\sigma)$ has at most one cycle, which must be odd.
    Moreover, $\GG_\prec(\sigma)$ has $d+1$ vertices (the original indices $0,\dots,d$) and $d+1$ edges (one for each vertex of $\sigma$).
    We deduce that each connected component of $\GG_\prec(\sigma)$ has exactly one odd cycle (otherwise one connected component would be a tree and there would be fewer edges than vertices).

    Now, after potentially permuting its rows and columns, $M$ is block diagonal, with one block for each connected component $C_1,\dots,C_{k(\sigma)}$.
    If some connected component $C_\ell$ has a leaf $w$, then we 
    can remove it from $C_\ell$ and expand the determinant along its row.
    This preserves the absolute value of the determinant.
    We repeat this operation until only odd cycles remain.
    Since incidence matrices of odd cycles have determinant $\pm2$, we deduce that
    \[
        |\det M| = 2^{k(\sigma)}.
    \]
    Combining this equality with \Cref{eq:proof_reduced_CFK_volume} yields the result.
\end{proof}

\begin{proof}[Proof of \Cref{cor:reduced_CFK_fatness}]
    \phantomsection
    \label{proof:reduced_CFK_fatness}

    Let $\sigma\in \CFK_\prec(\Delta,c)$ be a facet.
    Its maximal edge length satisfies
    \[
        \ell_{\max}(\sigma)\leq\ell_{\max}(\Delta).
    \]
    Moreover, \Cref{lem:reduced_CFK_volume} gives
    \[
        \operatorname{vol}(\sigma) = 2^{k(\sigma)-1-d} \operatorname{vol}(\Delta).
    \]
    The definition of fatness in \Cref{eq:standard_fatness} then yields the first inequality:
    \[
        f(\sigma) = C_d \frac{\mathrm{vol}(\sigma)}{(\ell_{\max}(\sigma))^{d}}
        \geq C_d \frac{2^{k(\sigma)-1-d} \mathrm{vol}(\Delta)}{(\ell_{\max}(\Delta))^{d}}
        = 2^{k(\sigma)-1-d} f(\Delta).
    \]

    We now turn to the second inequality.
    We prove a first relation between the RMS edge lengths (defined in \Cref{eq:rms_fatness}) of $\Delta$ and $\sigma$.

    \begin{claim}
        \label{claim:proof_reduced_CFK_fatness}
        $\ell_{\mathrm{rms}}(\sigma)^2 \leq\beta_d\,\ell_{\mathrm{rms}}(\Delta)^2$.
    \end{claim}

    \begin{claimproof}    
        Let us write $\Delta=[v_0,\dots,v_d]$ and $\sigma=[w_0,\dots,w_d]$.
        Without loss of generality, we assume that $\Delta$ is embedded in $\mathbb{R}^d$.
        We denote the barycenters of $\Delta$ and $\sigma$ (in $\mathbb{R}^d$) as $\overline{v}$ and~$\overline{w}$.
        
        We define the range of $\Delta$ along the $a$th coordinate, $a\in\{1,\dots,d\}$, by
        \[
            R_a = \max_{0\leq i \leq d} (v_i)_a - \min_{0\leq i \leq d} (v_i)_a.
        \]
        We use the two inequalities in \cite[Lemma~1]{KaiblingerSpangl2020}.
        First, the Gr\"uss--Popoviciu upper bound~gives
        \[
            \sum_{i=0}^{d} \big((w_i)_a - (\overline{w})_a\big)^2
            \leq
            \frac{\lfloor (d+1)^2/4\rfloor}{d+1}R_a^2.
        \]
        Second, the Sz\H{o}kefalvi-Nagy lower bound gives
        \[
            \frac{R_a^2}{2}
            \leq
            \sum_{i=0}^{d} \big((v_i)_a - (\overline{v})_a \big)^2.
        \]
        Combining these inequalities yields
        \begin{equation}
            \label{eq:inquality_length_1}
            \sum_{i=0}^{d} \big((w_i)_a - (\overline{w})_a\big)^2
            \leq
            \underbrace{2\frac{\lfloor (d+1)^2/4\rfloor}{d+1}}_{\beta_d}
            \sum_{i=0}^{d} \big((v_i)_a - (\overline{v})_a \big)^2.
        \end{equation}
        Summing over the coordinates $a=1,\dots,d$ gives
        \[
            \sum_{i=0}^{d} \| w_i - \overline{w} \|^2
            \leq
            \beta_d \sum_{i=0}^{d} \| v_i - \overline{v} \|^2.
        \]
        On the other, we have
        \begin{equation}
            \label{eq:inquality_length_2}
            \sum_{i=0}^{d} \| w_i - \overline{w} \|^2 = \frac{d}{2}\ell_{\mathrm{rms}}(\sigma)^2
            \qquad\text{and}\qquad
            \sum_{i=0}^{d} \| v_i - \overline{v} \|^2 = \frac{d}{2}\ell_{\mathrm{rms}}(\Delta)^2.
        \end{equation}
        Indeed, the following identity is valid for every $z_0,\dots z_d \in \mathbb{R}^d$:
        \[
            \sum_{0\leq i<j\leq d}\|z_i-z_j\|^2 = (d+1) \sum_{i=0}^{d}\|z_i- \overline{z}\|^2.
        \]
        Combining \Cref{eq:inquality_length_1,eq:inquality_length_2} proves the claim.
    \end{claimproof}
    
    Substituting the equality $\operatorname{vol}(\sigma) = 2^{k(\sigma)-1-d} \operatorname{vol}(\Delta)$ from \Cref{lem:reduced_CFK_volume} into \Cref{claim:proof_reduced_CFK_fatness} yields
    \[
        f_{\mathrm{rms}}(\sigma)
        = C_d \frac{\mathrm{vol}(\sigma)}{(\ell_{\mathrm{rms}}(\sigma))^d}
        \geq
        C_d \frac{2^{k(\sigma)-1-d} \operatorname{vol}(\Delta)}{(\beta_d^{1/2}\ell_{\mathrm{rms}}(\Delta))^d}
        = 
        2^{k(\sigma)-1-d} \beta_d^{-d/2} f_{\mathrm{rms}}(\Delta).
        \qedhere
    \]
\end{proof}

\subsection{Proofs for \texorpdfstring{\Cref*{sec:marked_edges_and_contraction_data}}{Section \ref*{sec:marked_edges_and_contraction_data}}}

\begin{proof}[Proof of \Cref{thm:fixed_order_2sat}]
    \phantomsection
    \label{proof:fixed_order_2sat}

    We prove the equivalence in two steps.

    \proofsubparagraph{Sufficiency.}

    Let $y$ be an assignment that satisfies $\Phi_{\prec,\MM}(x,y)$, and let $\sigma\in\CFK_\prec(K)$ be an inner facet.
    We denote the corresponding odd cycle of $\GG_\prec(\sigma)$ by $Z_\sigma$.
    
    Suppose first that one of the edges of $Z_\sigma$ is unmarked, i.e., it is contracted under $c$.
    As mentioned in \Cref{rem:admissibility_combinatorial_criterion}, its retained edges form disjoint paths (we include isolated vertices).

    \begin{claim}
        \label{claim:fixed_order_2sat_paths}
        After contraction, no path contains two distinct loops.
    \end{claim}

    \begin{claimproof}
        The clauses $C^{\mathrm{succ}}_{\sigma,i}$ make the labels $y$ nondecreasing along each path (\Cref{eq:clause_succ}).
        Whenever a contraction creates a loop at $a_\sigma^i$, the clause $C^{\mathrm{loop}}_{\sigma,ab,i}$ forces $y_\sigma^i=1$ (\Cref{eq:clause_lopp}).
        Unless this vertex is the first of its path, $C^{\mathrm{pred}}_{\sigma,ab,i}$ forces $y_\sigma^{i-1}=0$ (\Cref{eq:clause_prec}).
        Thus, every vertex receiving a loop is the first vertex labeled $1$ on its path.
        The claim follows.
    \end{claimproof}

    Suppose now that the entire cycle $Z_\sigma$ is marked.

    \begin{claim}
        \label{claim:fixed_order_2sat_cycle}
        After contraction, $Z_\sigma$ does not receive loops.
    \end{claim}

    \begin{claimproof}
        The proof is similar.
        The clauses $C^{\mathrm{succ}}_{\sigma,i}$ force all the labels of $Z_\sigma$ to agree.
        Suppose that it received a loop.
        Then the labels would have to be $1$ by $C^{\mathrm{loop}}_{\sigma,ab,i}$.
        But $C^{\mathrm{pred}}_{\sigma,ab,i}$ would force the label of a predecessor to be $0$.
        This is a contradiction.
    \end{claimproof}
    
    We deduce that every connected component of $\GG_\prec(c_x(\sigma))$ has at most one cycle, which is odd.
    It then follows from \Cref{cor:admissibility_combinatorial_criterion} that $c$ is admissible.

    \proofsubparagraph{Necessity.}

    We now assume that $c$ is admissible.
    We construct the labels $y$ for each inner facet $\sigma\in\CFK_\prec(K)$.
    Suppose first that $Z_\sigma$ contains an unmarked edge.
    Its retained edges form disjoint paths.
    By \Cref{cor:admissibility_combinatorial_criterion}, each path contains at most one vertex receiving a loop.
    On a path containing such a vertex, we assign $0$ to every vertex before it and $1$ to that vertex and every vertex after it.
    On a path receiving no loop, we assign $0$ only.

    Suppose now that the entire cycle $Z_\sigma$ is marked.
    Admissibility implies that no loop is attached to it.
    We assign $0$ to every vertex of the cycle.

    For the same reasons as Claims~\ref{claim:fixed_order_2sat_paths} and \ref{claim:fixed_order_2sat_cycle}, these labels satisfy the clauses.
    Collecting the labels over all inner facets gives an assignment satisfying $\Phi_{\prec,\MM}(x,y)$.
\end{proof}

\begin{proof}[Proof of \Cref{lem:free_order_odd_cycle_obstructions}]
    \phantomsection
    \label{proof:free_order_odd_cycle_obstructions}

    Let $\GG_\prec(\Delta)$ be the thrackle graph of $\Delta$, let $\MM\subset E(\Delta)$ be a set of marked edges, and let $G\subset \GG_\prec(\Delta)$ be the subgraph spanned by $\MM$ (we take all the vertices, and only edges in $\MM$).
    By contradiction, suppose that there exists compatible contraction data $c\colon \widetilde{V}\to \widetilde{V}$, i.e., such that $c$ is admissible (see \Cref{subsec:contraction_data}) and satisfies
    \[
    c(v_{ij})=
    \begin{cases}
        v_{ij}                    &\text{if } ij \in \MM,\\
        v_{ii} \text{ or } v_{jj} &\text{otherwise}.
    \end{cases}
    \]
    We study three cases successively: $G=C_{2k+1}\sqcup K_2$, $K_3\vee K_3$ and $C_{2k+1}\vee C_{2\ell+1}$.

    \proofsubparagraph{The graph $G=C_{2k+1}\sqcup K_2$.}

    Let $vw$ be the edge of $K_2$ and $ab$ an edge of $C_{2k+1}$.
    In particular, the set $\{a,b,v,w\}$ has exactly two marked edges.
    As we have seen in \Cref{subsec:marked_edges_fixed_order} (see also \Cref{fig:obstructions_fixed_order_dim3}), marked edges on $\Delta^3$ are not feasible when they consist of two non-intersecting edges.
    Thus, the edges $vw$ and $ab$ form a thrackle (they intersect in the drawing).

    Consequently, as we traverse the cycle $=C_{2k+1}$, its vertices $a_1, a_2,\dots,a_{2k+1}$ alternate between the two sides of the line through $v$ and $w$.
    This is impossible since the cycle is odd.

    \proofsubparagraph{The bow tie $G=K_3\vee K_3$.}

    Let us continue with the bow tie $G=K_3\vee K_3$, seen as a subgraph of $\GG_\prec(\Delta^4)$.
    We denote the common vertex by $0$.
    Without loss of generality, we can suppose that the triangles are $013$ and $024$.
    Seen in $\GG_\prec(\Delta^4)$, $G$ is the star of the vertex $0$:
    \[
        01, \; 02, \; 03, \; 04,
    \]
    with two edges added:
    \[
        13, \; 24.
    \]
    These two edges must cross.
    Indeed, if not, then removing $0$ would yield an unfeasible set in $\GG_\prec(\Delta^4)$ (as we argued for the case above).
    Thus we can suppose, without loss of generality, that the order is $v_0\prec v_1\prec v_2\prec v_3\prec v_4$.
    Consider the following thrackles~of~$\GG_\prec(\Delta^4)$:
    \[
        \{01, 02 , 03, 13, 14\}
        \qquad\text{and}\qquad
        \{02, 03, 04, 14, 24\}.
    \]
    They contain the triangles $013$ and $024$, respectively.
    Among all these edges, only $14$ is not marked.
    Moreover, these thrackles correspond to the following facets of $\CFK_\prec(\Delta)$:
    \[
        \sigma = [v_{01},v_{02},v_{03},v_{13},v_{14}]
        \qquad\text{and}\qquad
        \sigma' = [v_{02},v_{03},v_{04},v_{14},v_{24}].
    \]
    By the graph criterion (\Cref{cor:admissibility_combinatorial_criterion}), the edge $14$ cannot be contracted onto the vertex $1$, otherwise the image $c(\sigma)$ would be flat.
    Similarly, it cannot be contracted onto the vertex $4$, otherwise the image $c(\sigma')$ would be too.
    This is a contradiction.
    We deduce that $K_3\vee K_3$ does not admit compatible contraction data.

    \proofsubparagraph{The graph $G=C_{2k+1}\vee C_{2\ell+1}$.}

    To conclude, we consider the general case $G=C_{2k+1}\vee C_{2\ell+1}$.
    We still denote the common vertex by $0$.
    We may assume that at least one of the cycles is not a triangle, since otherwise $G$ is the bow tie graph considered above.
    Without loss of generality, suppose that $\ell\geq2$.
    We can then choose an edge $vw$ of $C_{2\ell+1}$ such that neither $v$ nor $w$ is adjacent to $0$.
    Removing all vertices of $C_{2\ell+1}$ except $0$, $v$, and $w$ leaves the graph
    \[
        C_{2k+1}\sqcup K_2,
    \]
    which admits no compatible contraction data by the first case of the proof.
\end{proof}

\begin{proof}[Proof of \Cref{lem:optimization_scheme_conformity}]
    \phantomsection
    \label{proof:optimization_scheme_conformity}

    By conformity of the full CFK decomposition (\Cref{subsec:cyclic_orders}), we have
    \[
        \CFK_\prec(\Delta) |_\sigma = \CFK_{\prec|_\sigma}(\sigma).
    \]
    Therefore, by construction, $\CFK_{\prec|_\sigma}(\sigma,c|_\sigma)$ is a subcomplex of $\CFK_\prec(\Delta,c)$.
    Using \Cref{th:admissibility_affine_criterion} and the fact that $c$ is admissible, we get that the restricted contraction data $c|_\sigma$ is admissible.

    To prove the second statement, we apply the sujectivity of \Cref{lem:deformation} to $\sigma$:
    \[
        \big|\CFK_{\prec|_\sigma}(\sigma,c|_\sigma)\big|
        = |\sigma|.
    \]
    Thus, the two complexes $\CFK_{\prec|_\sigma}(\sigma,c|_\sigma)\subset \CFK_\prec(\Delta,c)|_\sigma$ have the same underlying space.
    They must therefore coincide:
    \[
        \CFK_\prec(\Delta,c)|_\sigma
        =\CFK_{\prec|_\sigma}(\sigma,c|_\sigma).
        \qedhere
    \]
\end{proof}

\subsection{Proofs for \texorpdfstring{\Cref*{subsec:predetermined_strategies}}{Section \ref*{subsec:predetermined_strategies}}}

\begin{proof}[Proof of \Cref{lem:bicoloring_block_order}]
    \phantomsection
    \label{proof:bicoloring_block_order}

    We prove the equivalence in two steps.

    \proofsubparagraph{Necessity.}

    Suppose first that the sets $V^-$ and $V^+$ do not form consecutive blocks in the cyclic order $\prec$.
    In particular, we can find four vertices $v_i,v_{i'}\in V^-$ and $v_j,v_{j'}\in V^+$ such~that
    \[
        v_i \prec v_j \prec v_{i'} \prec v_{j'}.
    \]
    Moreover, by definition of marked edges $\MM$ here (\Cref{eq:isomanifold_marked_edges}) the midpoints $v_{ii'}$ and $v_{jj'}$ must be contracted.
    Denote the contraction data by $c$, and the image of the points by 
    \begin{align*}
        c(v_{ii'}) &= v_{i^*} \quad  i^*\in\{i,i'\},\\
        c(v_{jj'}) &= v_{j^*} \quad  j^*\in\{j,j'\}.
    \end{align*}
    Seen in the graph $\GG_\prec(\Delta)$, the edges
    \[
        ii',\; jj',\; i^*j^*
    \]
    intersect pairwise, hence form a thrackle.
    In particular, they form a simplex of $\CFK_\prec(\Delta)$:
    \[
        [v_{ii'},\; v_{jj'},\; v_{i^*j^*}].
    \]
    However, its image consists of the points
    \[
        v_{i^*}, 
        \quad v_{j^*},
        \quad v_{i^*j^*}=(v_{i^*}+v_{j^*})/2,
    \]
    which are not affinely independent.
    This contradicts admissibility of the contraction data $c$.

    \proofsubparagraph{Sufficiency.}

    We now suppose that the order $\prec$ places $V^-$ before $V^+$.
    As in \Cref{eq:bicoloring_block_order}, we consider contraction data that contracts every pair $v_{ii'}$ to its earlier endpoint $v_i$, where $v_i\prec v_{i'}$ and $\{v_i,v_{i'}\}\subset V^-$ or $V^+$.
    We verify the graph criterion of \Cref{cor:admissibility_combinatorial_criterion}.
    Corner facets require no verification.
    So, consider an inner facet $\sigma\in \CFK_\prec(\Delta)$.    

    Its associated graph $\GG_\prec(\sigma)$ contains a unique odd cycle by \Cref{lem:thrackles_facets}.
    We must show that the components of $\GG_\prec(c(\sigma))$ have one cycle at most, which must be odd.

    First, observe that the non-loop edges of $\GG_\prec(c(\sigma))$ form a bipartite subgraph $F \subset \GG_\prec(\sigma)$ (the vertices are clustered into $V^-$ and $V^+$).
    Since $\GG_\prec(\sigma)$ has only one odd cycle, we deduce that $F$ is a forest.

    Regarding the loops, note that an edge internal to $V^-$ and an edge internal to $V^+$ cannot belong to the same thrackle.
    This is because $\prec$ places $V^-$ before $V^+$.
    Thus, all loops created by contraction in $\GG_\prec(c(\sigma))$ land in either $V^-$ or $V^+$.
    Without loss of generality, say it is $V^-$.

    \begin{claim}
        Let $i^*$ be the highest index of $V^-$ that receives a loop in $\GG_\prec(c(\sigma))$.
        Then every other loop is isolated.
    \end{claim}

    \begin{claimproof}
        Denote by $i^*j$ an edge contracted to $i^*$.
        By definition of $\prec$ and $c$, we have $v_{i^*}\prec v_j$ and $v_j\in V^-$.
        Moreover, consider a non-contracted edge $ab$, hence with $v_a\in V^-$ and $v_b\in V^+$.
        By definition of the thrackle graph $\GG_\prec(\sigma)$, the edges $i^*j$ and $ab$ form a thrackle, hence intersect in the drawing.
        In particular, their indices must be interleaved (\Cref{eq:interleaved}):
        \[
            v_{i^*} \preceq v_a \preceq v_j \preceq v_b.
        \]
        The alternative $v_a \preceq v_{i^*} \preceq v_b \preceq v_j$ cannot happen since $v_{i^*}, v_a, v_j \in V^-$ and $v_b \in V^+$.
        In particular, the endpoint $v_a$ of $ab$ in $V^-$ lies between $v_{i^*}$ and $v_j$.
        Therefore, $a$ cannot be the index of loop other than $i^*$.
        This shows that $i^*$ is the only potentially non-isolated loop.
    \end{claimproof}

    This shows that every loop preceding $i^*$ is isolated.
    We deduce that each connected component of $\GG_\prec(c(\sigma))$ has at most one loop.
    We conclude with the graph criterion.
\end{proof}

\begin{proof}[Proof of \Cref{prop:isomanifold_grande}]
    \phantomsection
    \label{proof:isomanifold_grande}

    It is enough to prove the result on a single simplex $K=\Delta$.
    Consider the contraction data $c$ of \Cref{eq:bicoloring_block_order}, and write the vertices  of $\Delta$ as 
    \[
        \underbrace{a_1\prec\cdots\prec a_p}_{V^-} 
        \prec 
        \underbrace{b_1\prec\cdots\prec b_q}_{V^+}.
    \]
    All edges internal to $V^-$ or $V^+$ are contracted by $c$.
    We denote the retained midpoints as
    \[
        w_{ij}= (a_i+b_j)/2.
    \]
    Grande's placing triangulation, described in \cite[Section~3.3]{Grande2018}, first orders the points as
    \[
        w_{1q},\dots,w_{11},a_1,\quad
        w_{2q},\dots,w_{21},a_2,\quad
        \cdots,\quad
        w_{pq},\dots,w_{p1},a_p,\quad
        b_1,\dots,b_q.
    \]
    To describe the simplices of the corresponding triangulation, build the matrices
    \[
        A =
        \begin{pmatrix}
            a_1&w_{11}&\cdots&w_{1q}\\
            a_2&w_{21}&\cdots&w_{2q}\\
            \vdots&\vdots&\ddots&\vdots\\
            a_p&w_{p1}&\cdots&w_{pq}
        \end{pmatrix},
        \qquad
        B =
        \begin{pmatrix}
        b_1&b_2&\cdots&b_q\\
        w_{11}&w_{12}&\cdots&w_{1q}\\
        \vdots&\vdots&\ddots&\vdots\\
        w_{p1}&w_{p2}&\cdots&w_{pq}
        \end{pmatrix}.
    \]    
    A simplex in Grande's triangulation corresponds to a chain in $A$ or $B$, that is, an increasing sequence of entries $e_{i,j}$ for the \emph{coordinatewise order}: 
    \[
        (i,j)\leq(i',j') \iff i\leq i' \text{ and } j \leq j'.
    \]
    We show that these are precisely the simplices of $\CFK_\prec(\Delta,c)$.

    Consider a simplex $\sigma\in\CFK_\prec(\Delta)$ and its image $c(\sigma)$.
    The vertices of $\sigma$ correspond to the edges of a thrackle in $\GG_\prec(\Delta)$ (see \Cref{def:thrackle}).
    In the drawing of this graph, $V^-$ and $V^+$ form two consecutive blocks.
    An edge with both endpoints in $V^-$ cannot intersect an edge with both endpoints in $V^+$.
    Thus, all original vertices of $c(\sigma)$ belong either to $V^-$ or $V^+$:
    \[
        V(c(\sigma)) \cap V(\Delta) \;\subset\; V^- \text{ or } V^+.
    \]

    Let us start with the first alternative.
    In this case, the vertices of $c(\sigma)$ are entries of the matrix~$A$.
    We show that they form a chain in $A$, considering first the strict midpoints and then the original vertices.

    \proofsubparagraph{Comparing midpoints.}
    
    First, consider two midpoints 
    \[
        w_{ij},w_{i'j'}\in c(\sigma),
    \]
    corresponding to the edges $a_i b_j, a_{i'}b_{j'} \in E(\GG_\prec(\Delta))$.
    If $i=i'$, then the indices satisfy
    \[
        j \leq j'
        \quad\text{or}\quad
        j' \leq j,
    \]
    hence $(w_{ij},w_{i'j'})$ or $(w_{i'j'},w_{ij})$ is a chain in $A$. 
    Otherwise, $i\neq i'$, and we can suppose, without loss of generality, that $i<i'$.
    The interleaving condition for thrackles (\Cref{eq:interleaved})~gives
    \[
        j \leq j'.
    \]
    Again, the points $w_{ij},w_{i'j'}$, in coordinatewise order, form a chain in $A$.

    \proofsubparagraph{Comparing original vertices.}

    Second, we consider an original vertex $a_k$ of $c(\sigma)$.
    It comes from either an edge $a_k a_\ell$ of $\GG_\prec(\sigma)$, or from the loop $a_k a_k$.
    In both cases, it can be written as $a_k a_\ell$ with $k\leq\ell$.
    Suppose it intersects another edge $a_i b_j$ of the drawing of $\GG_\prec(\sigma)$.
    The interleaving condition for thrackles then reads
    \[
        k\leq i\leq \ell.
    \]
    In the matrix $A$, the entry $a_k$ lies in the first column, hence it precedes $w_{ij}$.

    Last, all original vertices $a_k$ of $c(\sigma)$ lie in the first column of $A$, hence are comparable.
    We deduce that the vertices of $c(\sigma)$ form a chain in $A$.

    The second alternative $V(c(\sigma)) \cap V(\Delta) \subset V^+$ is similar.
    We conclude that every simplex of $\CFK_\prec(\Delta,c)$ belongs to Grande's triangulation.
    Moreover, the two complexes have the same underlying space by \Cref{lem:deformation}. 
    We conclude that they coincide.
\end{proof}

\begin{proof}[Proof of \Cref{prop:blue_strategy}]
    \phantomsection
    \label{proof:blue_strategy}

    Choose any global vertex order $\prec$ in which the vertices in $V(K)\setminus\NN$ (unmarked vertices) precede the vertices in $\NN$ (marked vertices).
    Let $c$ be the contraction~data
    \[
        c(v_{ij})=
        \begin{cases}
            v_{ij}                &\text{if } [v_i,v_j] \in \MM,\\
            \min_\prec\{v_i,v_j\} &\text{otherwise}.
        \end{cases}
    \]
    Note that this is the same formula as the contraction data of \Cref{eq:bicoloring_block_order} used in the proof of \Cref{lem:bicoloring_block_order} (p.~\pageref{proof:bicoloring_block_order}).
    Let us denote it by $c'$.
    In particular, if we take $V^-=V(K)\setminus\NN$ and $V^+=\NN$, then $c$ and $c'$ only differ on midpoints $v_{ij}$ with $\{v_i,v_j\}\subset\NN$:
    \[
        c(v_{ij})=v_{ij},
        \qquad
        c'(v_{ij})=\min_\prec\{v_i,v_j\}.
    \]
    
    We verify the admissibility of $c$ using \Cref{cor:admissibility_combinatorial_criterion}.
    Choose a facet $\Delta\in K$.
    For the criterion, only inner facets $\sigma\in \CFK_\prec(\Delta)$ have to be checked.
    If none of the midpoints of $\sigma$ is contracted by $c$, then its image is unchanged.
    Otherwise, by definition of $\MM$ in \Cref{eq:blue_marked_edges}, $\sigma$ contains a midpoint $v_{ij}$ with both endpoints in $V(K)\setminus\NN$.
    Seeing $v_{ij}$ as an edge in the drawing of the thrackle graph $\GG_\prec(\sigma)$, we see that it cannot intersect an edge with both endpoints in $\NN$, since $V(K)\setminus\NN$ and $\NN$ form consecutive blocks for $\prec$.
    Thus, $\sigma$ contains no midpoint of an edge internal to~$\NN$.

    We deduce that $c$ and $c'$ agree on $\sigma$.
    Since $c'$ has been shown admissible in \Cref{lem:bicoloring_block_order}, we deduce that $c(\sigma)=c'(\sigma)$ has affinely independent vertices.
    This shows that $c$ is admissible on $\Delta$.
    The resulting subdivision of $K$ is conforming by \Cref{lem:optimization_scheme_conformity}.
    We deduce the result.
\end{proof}

\begin{proof}[Proof of \Cref{prop:orange_strategy}]
    \phantomsection
    \label{proof:orange_strategy}

    It is enough to prove the result on a single simplex $K=\Delta$.
    We choose any contraction data $c$ that maps every contracted edge $vw$ (with $v\in\NN$ or $w\in\NN$) to an endpoint that belongs to $\NN$.
    
    Now, let $\prec$ be any vertex order on $\Delta$ and consider the thrackle graph $\GG_\prec(\Delta)$.
    Observe that, after applying $c$, the image graph
    \[
        \GG_\prec(c(\Delta))
    \]
    consists of the complete graph on non-marked vertices $V(\Delta)\setminus\NN$ together with a loop at each marked vertex $v\in\NN$.
    In particular, if $\sigma\in \CFK_\prec(\Delta)$ is a facet and $\GG_\prec(\sigma)$ its induced graph, then the only new loops in $\GG_\prec(c(\sigma))$ lie at isolated vertices.
    By the graph criterion (\Cref{cor:admissibility_combinatorial_criterion}), $c$ is admissible.
\end{proof}

\section{Reduced CFK decompositions: tabulated}
\label{sec:tabulated}

We tabulate the blue (\Cref{tab:decomp_blue_d3,tab:decomp_blue_d4}) and orange (\Cref{tab:decomp_orange_d3,tab:decomp_orange_d4}) strategies introduced in \Cref{subsec:predetermined_strategies}.
For each set of marked vertices $\NN\subset\{0,\ldots,d\}$, we list the marked edges $\MM$ and the facets of an admissible reduced CFK subdivision $\CFK_{\prec}(\Delta^d,c)$.
For the orange strategy, we use the fixed vertex order $v_0\prec v_1\prec\cdots\prec v_d$, which is always compatible with $\MM$ (\Cref{prop:orange_strategy}).
For the blue strategy, however, the chosen order must depend on the marked vertices $\NN$ (\Cref{prop:blue_strategy}).
Thus, conformity may fail for \Cref{tab:decomp_blue_d3,tab:decomp_blue_d4}.
In this case, one should solve a global constraint satisfaction problem, as presented in \Cref{subsec:marked_edges_full_domain}.

In all tables below, a symbol ``$ij$'' (such as $01$) represents the midpoint of the edge $[i,j]$.

\par
\begingroup
\ifdefined\nolinenumbers
  \nolinenumbers
\fi
\small
\setlength{\tabcolsep}{4pt}
\renewcommand{\arraystretch}{1.25}
\setlength{\LTcapwidth}{\linewidth}

\begin{longtable}{@{}l@{\hspace{2pt}}|l|l@{}}
    \caption{Decompositions for the blue strategy in dimension $d=3$.}
    \label{tab:decomp_blue_d3}
    \\\hline
    Marked vertices & Marked edges & Facets of the decomposition \\
    \hline
    \endfirsthead

    \caption[]{Decompositions for the blue strategy in dimension $d=3$ (continued).}\\
    \hline
    Vertices & Marked edges & Facets of the decomposition \\
    \hline
    \endhead

    \multicolumn{3}{@{}l}{\textbf{Vertex-based decompositions}}\\*[6pt]
    $\emptyset$ &
    $\emptyset$ &
    $[0,1,2,3]$ \\[6pt]
    \hline

    $\{0\}$ &
    $[0,1], [0,2], [0,3]$ &
    $[0,01,02,03], [01,02,03,1], [02,03,1,2], [03,1,2,3]$ \\[6pt]
    \hline

    $\{1\}$ &
    $[0,1], [1,2], [1,3]$ &
    $[01,0,12,13], [01,1,12,13], [0,12,13,2], [0,13,2,3]$ \\[6pt]
    \hline

    $\{2\}$ &
    $[0,2], [1,2], [2,3]$ &
    $[02,0,1,23], [02,12,1,23], [02,12,2,23], [0,1,23,3]$ \\[6pt]
    \hline

    $\{3\}$ &
    $[0,3], [1,3], [2,3]$ &
    $[0,03,13,23], [0,1,13,23], [0,1,2,23], [03,13,23,3]$ \\[6pt]
    \hline

    \multicolumn{3}{@{}l}{\textbf{Edge-based decompositions}}\\*[6pt]
    $\{0,1\}$ &
    $\begin{aligned}[t]
        &[0,1], [0,2], [0,3],\\
        &[1,2], [1,3]
    \end{aligned}$ &
    $\begin{aligned}[t]
        &[0,01,02,03], [01,02,03,13], [01,02,12,13], [01,1,12,13],\\
        &[02,03,13,2], [02,12,13,2], [03,13,2,3]
    \end{aligned}$ \\[6pt]
    \hline

    $\{0,2\}$ &
    $\begin{aligned}[t]
        &[0,1], [0,2], [0,3],\\
        &[1,2], [2,3]
    \end{aligned}$ &
    $\begin{aligned}[t]
        &[0,02,01,03], [02,01,03,23], [02,01,12,23], [02,2,12,23],\\
        &[01,03,23,1], [01,12,23,1], [03,23,1,3]
    \end{aligned}$ \\[6pt]
    \hline

    $\{0,3\}$ &
    $\begin{aligned}[t]
        &[0,1], [0,2], [0,3],\\
        &[1,3], [2,3]
    \end{aligned}$ &
    $\begin{aligned}[t]
        &[0,01,02,03], [01,02,03,13], [01,02,1,13], [02,03,13,23],\\
        &[02,1,13,23], [02,1,2,23], [03,13,23,3]
    \end{aligned}$ \\[6pt]
    \hline

    $\{1,2\}$ &
    $\begin{aligned}[t]
        &[0,1], [0,2], [1,2],\\
        &[1,3], [2,3]
    \end{aligned}$ &
    $\begin{aligned}[t]
        &[01,02,0,13], [01,02,12,13], [01,1,12,13], [02,0,13,23],\\
        &[02,12,13,23], [02,12,2,23], [0,13,23,3]
    \end{aligned}$ \\[6pt]
    \hline

    $\{1,3\}$ &
    $\begin{aligned}[t]
        &[0,1], [0,3], [1,2],\\
        &[1,3], [2,3]
    \end{aligned}$ &
    $\begin{aligned}[t]
        &[0,01,03,23], [0,01,12,23], [0,2,12,23], [01,03,23,13],\\
        &[01,12,23,13], [01,12,1,13], [03,23,13,3]
    \end{aligned}$ \\[6pt]
    \hline

    $\{2,3\}$ &
    $\begin{aligned}[t]
        &[0,2], [0,3], [1,2],\\
        &[1,3], [2,3]
    \end{aligned}$ &
    $\begin{aligned}[t]
        &[0,02,03,13], [0,02,12,13], [0,1,12,13], [02,03,13,23],\\
        &[02,12,13,23], [02,12,2,23], [03,13,23,3]
    \end{aligned}$ \\[6pt]
    \hline

    \multicolumn{3}{@{}l}{\textbf{Face-based decompositions and all vertices}}\\*[6pt]
    $\begin{aligned}[t]
        &\{0,1,2\}\\
        &\{1,2,3\}\\
        &\{0,2,3\}\\
        &\{0,1,3\}\\
        &\{0,1,2,3\}
    \end{aligned}$ &
    $\begin{aligned}[t]
        &[0,1], [0,2], [0,3],\\
        &[1,2], [1,3], [2,3]
    \end{aligned}$ &
    $\begin{aligned}[t]
        &[0,01,02,03], [01,02,03,13], [01,02,12,13], [01,1,12,13],\\
        &[02,03,13,23], [02,12,13,23], [02,12,2,23], [03,13,23,3]
    \end{aligned}$ \\[6pt]
    \hline
\end{longtable}
    
\begin{longtable}{@{}l@{\hspace{2pt}}|l|l@{}}
    \caption{Decompositions for the blue strategy in dimension $d=4$.}
    \label{tab:decomp_blue_d4}
    \\\hline
    Marked vertices & Marked edges & Facets of the decomposition \\
    \hline
    \endfirsthead

    \caption[]{Decompositions for the blue strategy in dimension $d=4$ (continued).}\\
    \hline
    Marked vertices & Marked edges & Facets of the decomposition \\
    \hline
    \endhead

    \multicolumn{3}{@{}l}{\textbf{Vertex-based decompositions}}\\*[6pt]
    $\emptyset$ &
    $\emptyset$ &
    $[0,1,2,3,4]$ \\[6pt]
    \hline

    $\{0\}$ &
    $\begin{aligned}[t]
        &[0,1], [0,2], [0,3],\\
        &[0,4]
    \end{aligned}$ &
    $\begin{aligned}[t]
        &[0,01,02,03,04], [01,02,03,04,1], [02,03,04,1,2],\\
        &[03,04,1,2,3], [04,1,2,3,4]
    \end{aligned}$ \\[6pt]
    \hline

    $\{1\}$ &
    $\begin{aligned}[t]
        &[0,1], [1,2], [1,3],\\
        &[1,4]
    \end{aligned}$ &
    $\begin{aligned}[t]
        &[01,0,12,13,14], [01,1,12,13,14], [0,12,13,14,2],\\
        &[0,13,14,2,3], [0,14,2,3,4]
    \end{aligned}$ \\[6pt]
    \hline

    $\{2\}$ &
    $\begin{aligned}[t]
        &[0,2], [1,2], [2,3],\\
        &[2,4]
    \end{aligned}$ &
    $\begin{aligned}[t]
        &[02,0,1,23,24], [02,12,1,23,24], [02,12,2,23,24],\\
        &[0,1,23,24,3], [0,1,24,3,4]
    \end{aligned}$ \\[6pt]
    \hline

    $\{3\}$ &
    $\begin{aligned}[t]
        &[0,3], [1,3], [2,3],\\
        &[3,4]
    \end{aligned}$ &
    $\begin{aligned}[t]
        &[03,0,1,2,34], [03,13,1,2,34], [03,13,23,2,34],\\
        &[03,13,23,3,34], [0,1,2,34,4]
    \end{aligned}$ \\[6pt]
    \hline

    $\{4\}$ &
    $\begin{aligned}[t]
        &[0,4], [1,4], [2,4],\\
        &[3,4]
    \end{aligned}$ &
    $\begin{aligned}[t]
        &[0,04,14,24,34], [0,1,14,24,34], [0,1,2,24,34],\\
        &[0,1,2,3,34], [04,14,24,34,4]
    \end{aligned}$ \\[6pt]
    \hline

    \multicolumn{3}{@{}l}{\textbf{Edge-based decompositions}}\\*[6pt]
    $\{0,1\}$ &
    $\begin{aligned}[t]
        &[0,1], [0,2], [0,3],\\
        &[0,4], [1,2], [1,3],\\
        &[1,4]
    \end{aligned}$ &
    $\begin{aligned}[t]
        &[0,01,02,03,04], [01,02,03,04,14], [01,02,03,13,14],\\
        &[01,02,12,13,14], [01,1,12,13,14], [02,03,04,14,2],\\
        &[02,03,13,14,2], [02,12,13,14,2], [03,04,14,2,3],\\
        &[03,13,14,2,3], [04,14,2,3,4]
    \end{aligned}$ \\[6pt]
    \hline

    $\{0,2\}$ &
    $\begin{aligned}[t]
        &[0,1], [0,2], [0,3],\\
        &[0,4], [1,2], [2,3],\\
        &[2,4]
    \end{aligned}$ &
    $\begin{aligned}[t]
        &[1,01,12,23,24], [1,01,03,23,24], [1,01,03,04,24],\\
        &[1,3,03,23,24], [1,3,03,04,24], [1,3,4,04,24],\\
        &[01,12,23,24,02], [01,03,23,24,02], [01,03,04,24,02],\\
        &[01,03,04,0,02], [12,23,24,02,2]
    \end{aligned}$ \\[6pt]
    \hline

    $\{0,3\}$ &
    $\begin{aligned}[t]
        &[0,1], [0,2], [0,3],\\
        &[0,4], [1,3], [2,3],\\
        &[3,4]
    \end{aligned}$ &
    $\begin{aligned}[t]
        &[1,01,13,23,34], [1,01,02,23,34], [1,01,02,04,34],\\
        &[1,2,02,23,34], [1,2,02,04,34], [1,2,4,04,34],\\
        &[01,13,23,34,03], [01,02,23,34,03], [01,02,04,34,03],\\
        &[01,02,04,0,03], [13,23,34,03,3]
    \end{aligned}$ \\[6pt]
    \hline

    $\{0,4\}$ &
    $\begin{aligned}[t]
        &[0,1], [0,2], [0,3],\\
        &[0,4], [1,4], [2,4],\\
        &[3,4]
    \end{aligned}$ &
    $\begin{aligned}[t]
        &[0,01,02,03,04], [01,02,03,04,14], [01,02,03,1,14],\\
        &[02,03,04,14,24], [02,03,1,14,24], [02,03,1,2,24],\\
        &[03,04,14,24,34], [03,1,14,24,34], [03,1,2,24,34],\\
        &[03,1,2,3,34], [04,14,24,34,4]
    \end{aligned}$ \\[6pt]
    \hline

    $\{1,2\}$ &
    $\begin{aligned}[t]
        &[0,1], [0,2], [1,2],\\
        &[1,3], [1,4], [2,3],\\
        &[2,4]
    \end{aligned}$ &
    $\begin{aligned}[t]
        &[01,02,0,13,14], [01,02,12,13,14], [01,1,12,13,14],\\
        &[02,0,13,14,24], [02,0,13,23,24], [02,12,13,14,24],\\
        &[02,12,13,23,24], [02,12,2,23,24], [0,13,14,24,3],\\
        &[0,13,23,24,3], [0,14,24,3,4]
    \end{aligned}$ \\[6pt]
    \hline

    $\{1,3\}$ &
    $\begin{aligned}[t]
        &[0,1], [0,3], [1,2],\\
        &[1,3], [1,4], [2,3],\\
        &[3,4]
    \end{aligned}$ &
    $\begin{aligned}[t]
        &[0,01,03,23,34], [0,01,12,23,34], [0,01,12,14,34],\\
        &[0,2,12,23,34], [0,2,12,14,34], [0,2,4,14,34],\\
        &[01,03,23,34,13], [01,12,23,34,13], [01,12,14,34,13],\\
        &[01,12,14,1,13], [03,23,34,13,3]
    \end{aligned}$ \\[6pt]
    \hline

    $\{1,4\}$ &
    $\begin{aligned}[t]
        &[0,1], [0,4], [1,2],\\
        &[1,3], [1,4], [2,4],\\
        &[3,4]
    \end{aligned}$ &
    $\begin{aligned}[t]
        &[0,01,04,24,34], [0,01,12,24,34], [0,01,12,13,34],\\
        &[0,2,12,24,34], [0,2,12,13,34], [0,2,3,13,34],\\
        &[01,04,24,34,14], [01,12,24,34,14], [01,12,13,34,14],\\
        &[01,12,13,1,14], [04,24,34,14,4]
    \end{aligned}$ \\[6pt]
    \hline

    $\{2,3\}$ &
    $\begin{aligned}[t]
        &[0,2], [0,3], [1,2],\\
        &[1,3], [2,3], [2,4],\\
        &[3,4]
    \end{aligned}$ &
    $\begin{aligned}[t]
        &[02,03,0,1,24], [02,03,13,1,24], [02,03,13,23,24],\\
        &[02,12,13,1,24], [02,12,13,23,24], [02,12,2,23,24],\\
        &[03,0,1,24,34], [03,13,1,24,34], [03,13,23,24,34],\\
        &[03,13,23,3,34], [0,1,24,34,4]
    \end{aligned}$ \\[6pt]
    \hline

    $\{2,4\}$ &
    $\begin{aligned}[t]
        &[0,2], [0,4], [1,2],\\
        &[1,4], [2,3], [2,4],\\
        &[3,4]
    \end{aligned}$ &
    $\begin{aligned}[t]
        &[0,02,04,14,34], [0,02,12,14,34], [0,02,12,23,34],\\
        &[0,1,12,14,34], [0,1,12,23,34], [0,1,3,23,34],\\
        &[02,04,14,34,24], [02,12,14,34,24], [02,12,23,34,24],\\
        &[02,12,23,2,24], [04,14,34,24,4]
    \end{aligned}$ \\[6pt]
    \hline

    $\{3,4\}$ &
    $\begin{aligned}[t]
        &[0,3], [0,4], [1,3],\\
        &[1,4], [2,3], [2,4],\\
        &[3,4]
    \end{aligned}$ &
    $\begin{aligned}[t]
        &[0,03,04,14,24], [0,03,13,14,24], [0,03,13,23,24],\\
        &[0,1,13,14,24], [0,1,13,23,24], [0,1,2,23,24],\\
        &[03,04,14,24,34], [03,13,14,24,34], [03,13,23,24,34],\\
        &[03,13,23,3,34], [04,14,24,34,4]
    \end{aligned}$ \\[6pt]
    \hline

    \multicolumn{3}{@{}l}{\textbf{Face-based decompositions}}\\*[6pt]
    $\{0,1,2\}$ &
    $\begin{aligned}[t]
        &[0,1], [0,2], [0,3],\\
        &[0,4], [1,2], [1,3],\\
        &[1,4], [2,3], [2,4]
    \end{aligned}$ &
    $\begin{aligned}[t]
        &[0,01,02,03,04], [01,02,03,04,14], [01,02,03,13,14],\\
        &[01,02,12,13,14], [01,1,12,13,14], [02,03,04,14,24],\\
        &[02,03,13,14,24], [02,03,13,23,24], [02,12,13,14,24],\\
        &[02,12,13,23,24], [02,12,2,23,24], [03,04,14,24,3],\\
        &[03,13,14,24,3], [03,13,23,24,3], [04,14,24,3,4]
    \end{aligned}$ \\[6pt]
    \hline

    $\{0,1,3\}$ &
    $\begin{aligned}[t]
        &[0,1], [0,2], [0,3],\\
        &[0,4], [1,2], [1,3],\\
        &[1,4], [2,3], [3,4]
    \end{aligned}$ &
    $\begin{aligned}[t]
        &[2,02,12,23,34], [2,02,12,14,34], [2,02,04,14,34],\\
        &[2,4,04,14,34], [02,12,23,34,03], [02,12,14,34,03],\\
        &[02,12,14,01,03], [02,04,14,34,03], [02,04,14,01,03],\\
        &[02,04,0,01,03], [12,23,34,03,13], [12,14,34,03,13],\\
        &[12,14,01,03,13], [12,14,01,1,13], [23,34,03,13,3]
    \end{aligned}$ \\[6pt]
    \hline

    $\{0,1,4\}$ &
    $\begin{aligned}[t]
        &[0,1], [0,2], [0,3],\\
        &[0,4], [1,2], [1,3],\\
        &[1,4], [2,4], [3,4]
    \end{aligned}$ &
    $\begin{aligned}[t]
        &[0,01,02,03,04], [01,02,03,04,14], [01,02,03,13,14],\\
        &[01,02,12,13,14], [01,1,12,13,14], [02,03,04,14,24],\\
        &[02,03,13,14,24], [02,03,13,2,24], [02,12,13,14,24],\\
        &[02,12,13,2,24], [03,04,14,24,34], [03,13,14,24,34],\\
        &[03,13,2,24,34], [03,13,2,3,34], [04,14,24,34,4]
    \end{aligned}$ \\[6pt]
    \hline

    $\{0,2,3\}$ &
    $\begin{aligned}[t]
        &[0,1], [0,2], [0,3],\\
        &[0,4], [1,2], [1,3],\\
        &[2,3], [2,4], [3,4]
    \end{aligned}$ &
    $\begin{aligned}[t]
        &[1,01,12,13,34], [1,01,12,24,34], [1,01,04,24,34],\\
        &[1,4,04,24,34], [01,12,13,34,03], [01,12,24,34,03],\\
        &[01,12,24,02,03], [01,04,24,34,03], [01,04,24,02,03],\\
        &[01,04,0,02,03], [12,13,34,03,23], [12,24,34,03,23],\\
        &[12,24,02,03,23], [12,24,02,2,23], [13,34,03,23,3]
    \end{aligned}$ \\[6pt]
    \hline

    $\{0,2,4\}$ &
    $\begin{aligned}[t]
        &[0,1], [0,2], [0,3],\\
        &[0,4], [1,2], [1,4],\\
        &[2,3], [2,4], [3,4]
    \end{aligned}$ &
    $\begin{aligned}[t]
        &[1,01,12,14,34], [1,01,12,23,34], [1,01,03,23,34],\\
        &[1,3,03,23,34], [01,12,14,34,04], [01,12,23,34,04],\\
        &[01,12,23,02,04], [01,03,23,34,04], [01,03,23,02,04],\\
        &[01,03,0,02,04], [12,14,34,04,24], [12,23,34,04,24],\\
        &[12,23,02,04,24], [12,23,02,2,24], [14,34,04,24,4]
    \end{aligned}$ \\[6pt]
    \hline

    $\{0,3,4\}$ &
    $\begin{aligned}[t]
        &[0,1], [0,2], [0,3],\\
        &[0,4], [1,3], [1,4],\\
        &[2,3], [2,4], [3,4]
    \end{aligned}$ &
    $\begin{aligned}[t]
        &[0,01,02,03,04], [01,02,03,04,14], [01,02,03,13,14],\\
        &[01,02,1,13,14], [02,03,04,14,24], [02,03,13,14,24],\\
        &[02,03,13,23,24], [02,1,13,14,24], [02,1,13,23,24],\\
        &[02,1,2,23,24], [03,04,14,24,34], [03,13,14,24,34],\\
        &[03,13,23,24,34], [03,13,23,3,34], [04,14,24,34,4]
    \end{aligned}$ \\[6pt]
    \hline

    $\{1,2,3\}$ &
    $\begin{aligned}[t]
        &[0,1], [0,2], [0,3],\\
        &[1,2], [1,3], [1,4],\\
        &[2,3], [2,4], [3,4]
    \end{aligned}$ &
    $\begin{aligned}[t]
        &[01,02,03,0,14], [01,02,03,13,14], [01,02,12,13,14],\\
        &[01,1,12,13,14], [02,03,0,14,24], [02,03,13,14,24],\\
        &[02,03,13,23,24], [02,12,13,14,24], [02,12,13,23,24],\\
        &[02,12,2,23,24], [03,0,14,24,34], [03,13,14,24,34],\\
        &[03,13,23,24,34], [03,13,23,3,34], [0,14,24,34,4]
    \end{aligned}$ \\[6pt]
    \hline

    $\{1,2,4\}$ &
    $\begin{aligned}[t]
        &[0,1], [0,2], [0,4],\\
        &[1,2], [1,3], [1,4],\\
        &[2,3], [2,4], [3,4]
    \end{aligned}$ &
    $\begin{aligned}[t]
        &[0,01,02,04,34], [0,01,02,23,34], [0,01,13,23,34],\\
        &[0,3,13,23,34], [01,02,04,34,14], [01,02,23,34,14],\\
        &[01,02,23,12,14], [01,13,23,34,14], [01,13,23,12,14],\\
        &[01,13,1,12,14], [02,04,34,14,24], [02,23,34,14,24],\\
        &[02,23,12,14,24], [02,23,12,2,24], [04,34,14,24,4]
    \end{aligned}$ \\[6pt]
    \hline

    $\{1,3,4\}$ &
    $\begin{aligned}[t]
        &[0,1], [0,3], [0,4],\\
        &[1,2], [1,3], [1,4],\\
        &[2,3], [2,4], [3,4]
    \end{aligned}$ &
    $\begin{aligned}[t]
        &[0,01,03,04,24], [0,01,03,23,24], [0,01,12,23,24],\\
        &[0,2,12,23,24], [01,03,04,24,14], [01,03,23,24,14],\\
        &[01,03,23,13,14], [01,12,23,24,14], [01,12,23,13,14],\\
        &[01,12,1,13,14], [03,04,24,14,34], [03,23,24,14,34],\\
        &[03,23,13,14,34], [03,23,13,3,34], [04,24,14,34,4]
    \end{aligned}$ \\[6pt]
    \hline

    $\{2,3,4\}$ &
    $\begin{aligned}[t]
        &[0,2], [0,3], [0,4],\\
        &[1,2], [1,3], [1,4],\\
        &[2,3], [2,4], [3,4]
    \end{aligned}$ &
    $\begin{aligned}[t]
        &[0,02,03,04,14], [0,02,03,13,14], [0,02,12,13,14],\\
        &[0,1,12,13,14], [02,03,04,14,24], [02,03,13,14,24],\\
        &[02,03,13,23,24], [02,12,13,14,24], [02,12,13,23,24],\\
        &[02,12,2,23,24], [03,04,14,24,34], [03,13,14,24,34],\\
        &[03,13,23,24,34], [03,13,23,3,34], [04,14,24,34,4]
    \end{aligned}$ \\[6pt]
    \hline

    \multicolumn{3}{@{}l}{\textbf{Volume-based decompositions and all vertices}}\\*[6pt]
    $\begin{aligned}[t]
        &\{0,1,2,3\}\\
        &\{1,2,3,4\}\\
        &\{0,2,3,4\}\\
        &\{0,1,3,4\}\\
        &\{0,1,2,4\}\\
        &\{0,1,2,3,4\}
    \end{aligned}$ &
    $\begin{aligned}[t]
        &[0,1], [0,2], [0,3],\\
        &[0,4], [1,2], [1,3],\\
        &[1,4], [2,3], [2,4],\\
        &[3,4]
    \end{aligned}$ &
    $\begin{aligned}[t]
        &[0,01,02,03,04], [01,02,03,04,14], [01,02,03,13,14],\\
        &[01,02,12,13,14], [01,1,12,13,14], [02,03,04,14,24],\\
        &[02,03,13,14,24], [02,03,13,23,24], [02,12,13,14,24],\\
        &[02,12,13,23,24], [02,12,2,23,24], [03,04,14,24,34],\\
        &[03,13,14,24,34], [03,13,23,24,34], [03,13,23,3,34],\\
        &[04,14,24,34,4]
    \end{aligned}$ \\[6pt]
    \hline
\end{longtable}

\begin{longtable}{@{}l@{\hspace{2pt}}|l|l@{}}
    \caption{Decompositions for the orange strategy in dimension $d=3$.}
    \label{tab:decomp_orange_d3}
    \\\hline
    Marked vertices & Marked edges & Facets of the decomposition \\
    \hline
    \endfirsthead

    \caption[]{Decompositions for the orange strategy in dimension $d=3$ (continued).}\\
    \hline
    Marked vertices & Marked edges & Facets of the decomposition \\
    \hline
    \endhead

    \multicolumn{3}{@{}l}{\textbf{Vertex-based decompositions}}\\*[6pt]
    $\emptyset$ &
    $\begin{aligned}[t]
        &[0,1], [0,2], [0,3],\\
        &[1,2], [1,3], [2,3]
    \end{aligned}$ &
    $\begin{aligned}[t]
        &[0,01,02,03], [01,02,03,13], [01,02,12,13], [01,1,12,13],\\
        &[02,03,13,23], [02,12,13,23], [02,12,2,23], [03,13,23,3]
    \end{aligned}$ \\[6pt]
    \hline

    $\{0\}$ &
    $[1,2], [1,3], [2,3]$ &
    $[0,1,12,13], [0,12,13,23], [0,12,2,23], [0,13,23,3]$ \\[6pt]
    \hline

    $\{1\}$ &
    $[0,2], [0,3], [2,3]$ &
    $[0,1,02,03], [02,03,1,23], [02,1,2,23], [03,1,23,3]$ \\[6pt]
    \hline

    $\{2\}$ &
    $[0,1], [0,3], [1,3]$ &
    $[0,01,2,03], [01,2,03,13], [01,1,2,13], [03,13,2,3]$ \\[6pt]
    \hline

    $\{3\}$ &
    $[0,1], [0,2], [1,2]$ &
    $[0,01,02,3], [01,02,12,3], [01,1,12,3], [02,12,2,3]$ \\[6pt]
    \hline

    \multicolumn{3}{@{}l}{\textbf{Edge-based decompositions}}\\*[6pt]
    $\{0,1\}$ &
    $[2,3]$ &
    $[0,1,2,23], [0,1,23,3]$ \\[6pt]
    \hline

    $\{0,2\}$ &
    $[1,3]$ &
    $[0,1,2,13], [0,13,2,3]$ \\[6pt]
    \hline

    $\{0,3\}$ &
    $[1,2]$ &
    $[0,1,12,3], [0,12,2,3]$ \\[6pt]
    \hline

    $\{1,2\}$ &
    $[0,3]$ &
    $[0,1,2,03], [03,1,2,3]$ \\[6pt]
    \hline

    $\{1,3\}$ &
    $[0,2]$ &
    $[0,1,02,3], [02,1,2,3]$ \\[6pt]
    \hline

    $\{2,3\}$ &
    $[0,1]$ &
    $[0,01,2,3], [01,1,2,3]$ \\[6pt]
    \hline

    \multicolumn{3}{@{}l}{\textbf{Face-based decompositions and all vertices}}\\*[6pt]
    $\begin{aligned}[t]
        & \{0,1,2\}\\ 
        & \{0,1,3\}\\
        & \{0,2,3\}\\ 
        & \{1,2,3\}\\ 
        & \{0,1,2,3\}\\
    \end{aligned}$ &
    $\emptyset$ &
    $[0,1,2,3]$ \\[6pt]
    \hline
\end{longtable}

\begin{longtable}{@{}l@{\hspace{2pt}}|l|l@{}}
    \caption{Decompositions for the orange strategy in dimension $d=4$.}
    \label{tab:decomp_orange_d4}
    \\\hline
    Vertices & Marked edges & Facets of the decomposition \\
    \hline
    \endfirsthead

    \caption[]{Decompositions for the orange strategy in dimension $d=4$ (continued).}\\
    \hline
    Vertices & Marked edges & Facets of the decomposition \\
    \hline
    \endhead

    \multicolumn{3}{@{}l}{\textbf{Vertex-based decompositions}}\\*[6pt]
    $\emptyset$ &
    $\begin{aligned}[t]
        &[0,1], [0,2], [0,3],\\
        &[0,4], [1,2], [1,3],\\
        &[1,4], [2,3], [2,4],\\
        &[3,4]
    \end{aligned}$ &
    $\begin{aligned}[t]
        &[0,01,02,03,04], [01,02,03,04,14], [01,02,03,13,14], \\
        &[01,02,12,13,14], [01,1,12,13,14], [02,03,04,14,24], \\
        &[02,03,13,14,24], [02,03,13,23,24], [02,12,13,14,24], \\
        &[02,12,13,23,24], [02,12,2,23,24], [03,04,14,24,34],\\
        &[03,13,14,24,34], [03,13,23,24,34], [03,13,23,3,34],\\
        &[04,14,24,34,4]
    \end{aligned}$ \\[6pt]
    \hline

    $\{0\}$ &
    $\begin{aligned}[t]
        &[1,2], [1,3], [1,4],\\
        &[2,3], [2,4], [3,4]
    \end{aligned}$ &
    $\begin{aligned}[t]
        &[0,1,12,13,14], [0,12,13,14,24], [0,12,13,23,24], [0,12,2,23,24],\\
        &[0,13,14,24,34], [0,13,23,24,34], [0,13,23,3,34], [0,14,24,34,4]
    \end{aligned}$ \\[6pt]
    \hline

    $\{1\}$ &
    $\begin{aligned}[t]
        &[0,2], [0,3], [0,4],\\
        &[2,3], [2,4], [3,4]
    \end{aligned}$ &
    $\begin{aligned}[t]
        &[0,1,02,03,04], [02,03,04,1,24], [02,03,1,23,24], [02,1,2,23,24],\\
        &[03,04,1,24,34], [03,1,23,24,34], [03,1,23,3,34], [04,1,24,34,4]
    \end{aligned}$ \\[6pt]
    \hline

    $\{2\}$ &
    $\begin{aligned}[t]
        &[0,1], [0,3], [0,4],\\
        &[1,3], [1,4], [3,4]
    \end{aligned}$ &
    $\begin{aligned}[t]
        &[0,01,2,03,04], [01,2,03,04,14], [01,2,03,13,14], [01,1,2,13,14],\\
        &[03,04,14,2,34], [03,13,14,2,34], [03,13,2,3,34], [04,14,2,34,4]
    \end{aligned}$ \\[6pt]
    \hline

    $\{3\}$ &
    $\begin{aligned}[t]
        &[0,1], [0,2], [0,4],\\
        &[1,2], [1,4], [2,4]
    \end{aligned}$ &
    $\begin{aligned}[t]
        &[0,01,02,3,04], [01,02,3,04,14], [01,02,12,3,14], [01,1,12,3,14],\\
        &[02,3,04,14,24], [02,12,3,14,24], [02,12,2,3,24], [04,14,24,3,4]
    \end{aligned}$ \\[6pt]
    \hline

    $\{4\}$ &
    $\begin{aligned}[t]
        &[0,1], [0,2], [0,3],\\
        &[1,2], [1,3], [2,3]
    \end{aligned}$ &
    $\begin{aligned}[t]
        &[0,01,02,03,4], [01,02,03,13,4], [01,02,12,13,4], [01,1,12,13,4],\\
        &[02,03,13,23,4], [02,12,13,23,4], [02,12,2,23,4], [03,13,23,3,4]
    \end{aligned}$ \\[6pt]
    \hline

    \multicolumn{3}{@{}l}{\textbf{Edge-based decompositions}}\\*[6pt]
    $\{0,1\}$ &
    $[2,3], [2,4], [3,4]$ &
    $\begin{aligned}[t]
        &[0,1,2,23,24], [0,1,23,24,34], [0,1,23,3,34], [0,1,24,34,4]
    \end{aligned}$ \\[6pt]
    \hline

    $\{0,2\}$ &
    $[1,3], [1,4], [3,4]$ &
    $\begin{aligned}[t]
        &[0,1,2,13,14], [0,13,14,2,34], [0,13,2,3,34], [0,14,2,34,4]
    \end{aligned}$ \\[6pt]
    \hline

    $\{0,3\}$ &
    $[1,2], [1,4], [2,4]$ &
    $\begin{aligned}[t]
        &[0,1,12,3,14], [0,12,3,14,24], [0,12,2,3,24], [0,14,24,3,4]
    \end{aligned}$ \\[6pt]
    \hline

    $\{0,4\}$ &
    $[1,2], [1,3], [2,3]$ &
    $\begin{aligned}[t]
        &[0,1,12,13,4], [0,12,13,23,4], [0,12,2,23,4], [0,13,23,3,4]
    \end{aligned}$ \\[6pt]
    \hline

    $\{1,2\}$ &
    $[0,3], [0,4], [3,4]$ &
    $\begin{aligned}[t]
        &[0,1,2,03,04], [03,04,1,2,34], [03,1,2,3,34], [04,1,2,34,4]
    \end{aligned}$ \\[6pt]
    \hline

    $\{1,3\}$ &
    $[0,2], [0,4], [2,4]$ &
    $\begin{aligned}[t]
        &[0,1,02,3,04], [02,3,04,1,24], [02,1,2,3,24], [04,1,24,3,4]
    \end{aligned}$ \\[6pt]
    \hline

    $\{1,4\}$ &
    $[0,2], [0,3], [2,3]$ &
    $\begin{aligned}[t]
        &[0,1,02,03,4], [02,03,1,23,4], [02,1,2,23,4], [03,1,23,3,4]
    \end{aligned}$ \\[6pt]
    \hline

    $\{2,3\}$ &
    $[0,1], [0,4], [1,4]$ &
    $\begin{aligned}[t]
        &[0,01,2,3,04], [01,2,3,04,14], [01,1,2,3,14], [04,14,2,3,4]
    \end{aligned}$ \\[6pt]
    \hline

    $\{2,4\}$ &
    $[0,1], [0,3], [1,3]$ &
    $\begin{aligned}[t]
        &[0,01,2,03,4], [01,2,03,13,4], [01,1,2,13,4], [03,13,2,3,4]
    \end{aligned}$ \\[6pt]
    \hline

    $\{3,4\}$ &
    $[0,1], [0,2], [1,2]$ &
    $\begin{aligned}[t]
        &[0,01,02,3,4], [01,02,12,3,4], [01,1,12,3,4], [02,12,2,3,4]
    \end{aligned}$ \\[6pt]
    \hline

    \multicolumn{3}{@{}l}{\textbf{Face-based decompositions}}\\*[6pt]
    $\{0,1,2\}$ &
    $[3,4]$ &
    $[0,1,2,3,34], [0,1,2,34,4]$ \\[6pt]
    \hline

    $\{0,1,3\}$ &
    $[2,4]$ &
    $[0,1,2,3,24], [0,1,24,3,4]$ \\[6pt]
    \hline

    $\{0,1,4\}$ &
    $[2,3]$ &
    $[0,1,2,23,4], [0,1,23,3,4]$ \\[6pt]
    \hline

    $\{0,2,3\}$ &
    $[1,4]$ &
    $[0,1,2,3,14], [0,14,2,3,4]$ \\[6pt]
    \hline

    $\{0,2,4\}$ &
    $[1,3]$ &
    $[0,1,2,13,4], [0,13,2,3,4]$ \\[6pt]
    \hline

    $\{0,3,4\}$ &
    $[1,2]$ &
    $[0,1,12,3,4], [0,12,2,3,4]$ \\[6pt]
    \hline

    $\{1,2,3\}$ &
    $[0,4]$ &
    $[0,1,2,3,04], [04,1,2,3,4]$ \\[6pt]
    \hline

    $\{1,2,4\}$ &
    $[0,3]$ &
    $[0,1,2,03,4], [03,1,2,3,4]$ \\[6pt]
    \hline

    $\{1,3,4\}$ &
    $[0,2]$ &
    $[0,1,02,3,4], [02,1,2,3,4]$ \\[6pt]
    \hline

    $\{2,3,4\}$ &
    $[0,1]$ &
    $[0,01,2,3,4], [01,1,2,3,4]$ \\[6pt]
    \hline

    \multicolumn{3}{@{}l}{\textbf{Volume-based decompositions and all vertices}}\\*[6pt]
    $\begin{aligned}[t]
        &\{0,1,2,3\}\\ 
        &\{0,1,2,4\}\\
        &\{0,1,3,4\}\\ 
        &\{0,2,3,4\}\\ 
        &\{1,2,3,4\}\\ 
        &\{0,1,2,3,4\} 
    \end{aligned}$ &
    $\emptyset$ &
    $[0,1,2,3,4]$ \\[6pt]
    \hline
\end{longtable}

\endgroup

\end{document}